%% file: main.tex
\documentclass{article} %
\usepackage{iclr2027_conference,times}

\input{math_commands.tex}

\usepackage{hyperref}

\usepackage{amsmath, amssymb}
\usepackage{amsthm}
\usepackage{thmtools}

\usepackage{graphicx}
\usepackage{aliascnt}
\usepackage{cleveref}
\usepackage{mleftright}
\usepackage{cases}
\usepackage{empheq}
\usepackage{nicefrac}
\usepackage{stmaryrd}
\usepackage{bm}
\usepackage{bbm}
\usepackage{mathtools}
\usepackage{listings}
\usepackage[colorinlistoftodos]{todonotes}
\usepackage{caption}
\usepackage{subcaption}
\usepackage{tabularx}
\usepackage{booktabs}
\usepackage{scrextend}
\usepackage{threeparttable}
\usepackage{xspace}
\usepackage{siunitx}
\usepackage{multirow}

\usepackage{enumitem}
\usepackage{xspace}
\usepackage{microtype}

\usepackage{tikz} %
\usepackage{pgfplots} %
\usetikzlibrary{pgfplots.groupplots}
\usepgfplotslibrary{external,fillbetween,colorbrewer}
\DeclareUnicodeCharacter{2212}{−}

\usetikzlibrary{%
    external, %
    arrows, %
    automata, %
    backgrounds, %
    calc, %
    fit, %
    petri, %
    positioning, %
    shapes, %
    shapes.gates.logic.US, %
    shapes.arrows,
    patterns,
    patterns.meta,
    arrows.meta,
    shadows,
    hobby,
    decorations,
    decorations.markings,
    angles,
    quotes,
}

\pgfplotsset{compat=newest}

\theoremstyle{definition}
\newtheorem{definition}{Definition}
\newtheorem{theorem}{Theorem}
\newtheorem{lemma}{Lemma}

\newtheorem{corollary}{Corollary}

\newtheorem{problem}{Problem}

\theoremstyle{remark}
\newtheorem{remark}{Remark}

\pgfplotsset{compat=1.11, width=10.5cm, height=7cm,
/pgfplots/ybar legend/.style={
    /pgfplots/legend image code/.code={%
        \draw[##1,/tikz/.cd,yshift=-0.25em]
        (0cm,0cm) rectangle (3pt,0.8em);},},
}

\definecolor{red}{rgb}{0.745,0.192,0.102}
\definecolor{darkgreen}{RGB}{34,161,55}
\definecolor{ruhuisstijlrood}{rgb}{0.745,0.192,0.102}
\definecolor{ruhuisstijlzwart}{rgb}{0,0,0}
\definecolor{ruhuisstijlwit}{rgb}{0.98,0.98,0.98}

\definecolor{plotblue}{rgb}{0.1,0.498039215686275,0.9549019607843137}

\input{ancillary/include}

\title{Learning-Guided Formal Abstractions for \\ Policy Synthesis in Stochastic Systems}

\author{Mahdi Nazeri\textsuperscript{1,2,*},
Thom Badings\textsuperscript{3,*},
Joost-Pieter Katoen\textsuperscript{3},
Sebastian Trimpe\textsuperscript{3}, \\
\textbf{Sadegh Soudjani\textsuperscript{4,2},
Anne-Kathrin Schmuck\textsuperscript{2},
Alessandro Abate\textsuperscript{1}} \\[4pt]
\textsuperscript{1}University of Oxford, UK \quad
\textsuperscript{2}Max Planck Institute for Software Systems, Germany \\
\textsuperscript{3}RWTH Aachen University, Germany \quad
\textsuperscript{4}University of Birmingham, UK \quad
\textsuperscript{*}Equal contribution
}

\iclrfinalcopy %
\begin{document}

\maketitle

\begin{abstract}
We study nonlinear stochastic control problems with reach-avoid objectives, modeled as Markov decision processes (MDPs) over continuous state-action spaces. Our goal is to compute a policy with a certified lower bound on its probability of satisfying a given reach-avoid objective. Formal abstraction methods provide such guarantees but often scale poorly, as discretizing the state-action space leads to prohibitively large abstract models. By contrast, reinforcement learning (RL) scales better but provides no such guarantees. We introduce \emph{learning-guided abstractions}, which combine the learning abilities of RL with the guarantees of formal abstractions. Specifically, we use an RL policy to identify a small region of promising state-action pairs and construct a sound abstraction only over this region. This abstraction is represented as a set-valued MDP, on which we synthesize an optimal policy that can be refined to the continuous MDP with a certified lower bound on its reach-avoid probability. Crucially, RL \emph{guides} where abstraction effort is spent, while formal abstraction \emph{guarantees correctness} of the synthesized policy. Across benchmarks with up to 8-dimensional states, learning-guided abstractions reduce the number of abstract state-action pairs by up to three orders of magnitude while retaining tight probabilistic guarantees, enabling policy synthesis at resolutions and problem sizes for which standard exhaustive abstractions are~prohibitive.
\end{abstract}

\section{Introduction}
A typical control problem is to find a \emph{control policy} that selects inputs (i.e., actions) to a dynamical system so that it satisfies a desired objective.
In safety-critical applications, objectives are often expressed as logical \emph{specifications}~\citep{BaierKatoen08}, such as requiring a quadcopter to safely reach its destination~\citep{DBLP:journals/trob/HanoverLBRPSCKS24}, or an autonomous car to park without collisions~\citep{DBLP:journals/arcras/SchwartingAR18}.
Such systems have nonlinear, often stochastic dynamics \citep{DBLP:books/daglib/0014221} and are naturally modeled as \emph{Markov decision processes} (MDPs) with continuous state and action spaces~\citep{DBLP:books/wi/Puterman94}.
Due to stochasticity, a policy generally satisfies a specification only with some probability, so the goal is to compute (or \emph{synthesize}) a policy that certifiably satisfies it with a prescribed~probability.

Synthesizing such \emph{certified control policies} is challenging.
Reinforcement learning (RL), particularly deep RL, can find policies in challenging and high-dimensional control problems with strong empirical performance~\citep {DBLP:journals/nature/KaufmannBL0K023,DBLP:journals/nature/WurmanBKMS0CDE022,DBLP:journals/corr/LillicrapHPHETS15}.
However, RL policies generally do not come with a certificate for the probability of satisfying the specification, preventing their use in safety-critical applications~\citep{DBLP:journals/arcras/BrunkeGHYZPS22,DBLP:journals/jmlr/GarciaF15}.

This lack of guarantees has motivated formal approaches to policy synthesis in continuous MDPs.
First, \emph{certificate synthesis} jointly learns a policy with a certificate that proves a desired probability of satisfying the specification, e.g., a barrier function proving probabilistic safety~\citep{DBLP:journals/trob/DawsonGF23}.
Second, \emph{formal abstractions} discretize the continuous MDP into a sound, finite abstraction, on which a certified policy can then be synthesized using dynamic programming~\citep{LSAZ21}.
However, these formal approaches are computationally expensive.
For abstractions in particular, the abstract model grows exponentially with the state and action dimensions, making fine-grained discretization prohibitive even in moderate dimensions.
Thus, a substantial gap remains between problems where RL finds empirically strong policies and those for which formal guarantees can be obtained.

\begin{figure}[t]
    \centering
    \input{figures/overview.tex}
    \caption{Our \emph{learning-guided abstraction} framework: We guide the abstraction process using rollouts from an untrusted RL policy to reduce the size of the abstract model while retaining soundness.}
    \label{fig:framework}
\end{figure}
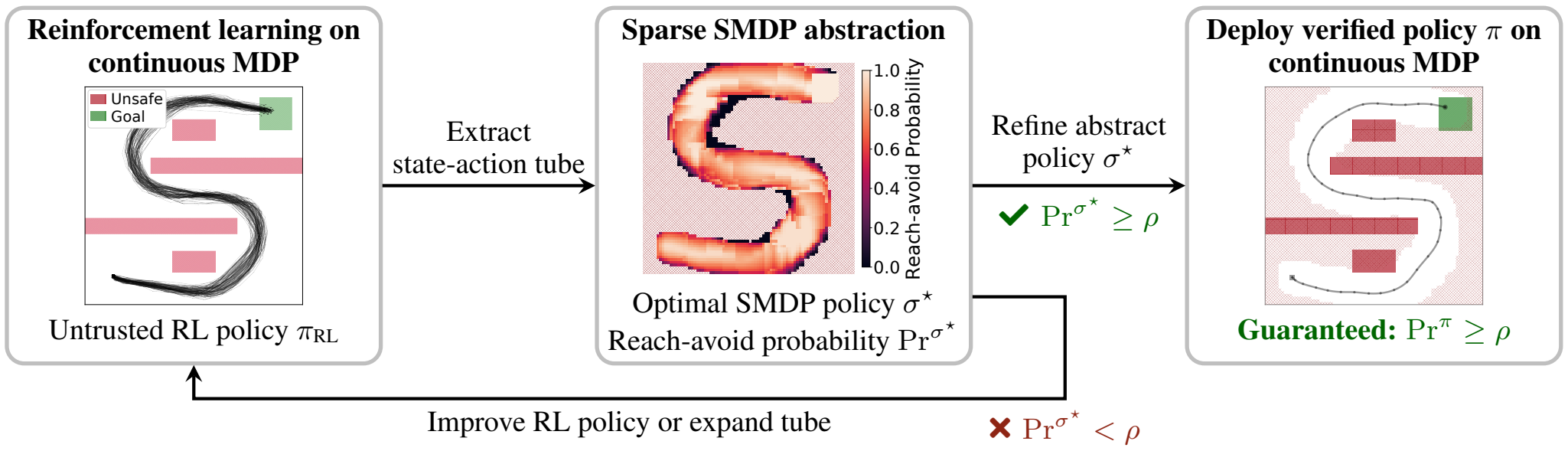

\textbf{Learning-guided abstractions\enskip}
We combine the ability of RL to quickly find empirically useful policies with the guarantees of formal abstractions.
Our key insight is that synthesizing a certified policy does not require abstracting the \emph{entire} state-action space.
Instead, we use RL to learn a policy that lets us restrict the abstraction to a small region of the state-action space.
We leverage this idea in a \emph{learning-guided abstraction} framework for MDPs with continuous state-action spaces.
While we focus on \emph{reach-avoid specifications}, our approach provides a basis for richer objectives, e.g., in linear temporal logic~\citep{BaierKatoen08}.
As shown in \cref{fig:framework}, our approach consists of three steps:
\begin{enumerate}[leftmargin=*, itemsep=0pt, topsep=0pt]
    \item We train an initial policy $\policy_\RL$ on the continuous MDP using off-the-shelf RL and use rollouts of the MDP under that policy to identify a small and sparse tube of relevant state-action pairs.
    \item We construct a finite abstraction only over this \emph{state-action tube}, while conservatively accounting for the dynamics outside the tube.
    We represent the abstract model as a \emph{set-valued MDP} (SMDP), a type of MDP suited to capture abstraction errors~\citep{DBLP:journals/corr/abs-2507-02213,DBLP:conf/icra/YuLPK25,DBLP:conf/ijcai/TrevizanCB07}.
    Using robust dynamic programming, we then compute an optimal policy~$\policyFin^\star$ on the SMDP along with its probability $\satprob^{\policyFin^\star}$ of satisfying the reach-avoid specification.
    \item If this \emph{reach-avoid probability} $\satprob^{\policyFin^\star}$ exceeds a prescribed threshold $\threshold$, we refine the SMDP policy into a policy $\policy$ for the continuous MDP that, by construction, also satisfies the specification with probability at least~$\threshold$.
    Otherwise, we improve the initial RL policy or expand the state-action tube.
\end{enumerate}
Crucially, RL is used only as an \emph{untrusted heuristic} to guide the abstraction, whereas the SMDP abstraction \emph{guarantees correctness} of the synthesized policy.
At worst, a poor RL policy restricts the abstraction to unhelpful regions, but the bound on the reach-avoid probability remains~sound. 

\textbf{Evaluation\enskip}
We compare our approach against conventional SMDP abstractions of the full state-action space \citep{DBLP:journals/corr/abs-2507-02213}.
Across our benchmarks, learning-guided abstractions reduce the number of abstract state-actions by up to three orders of magnitude while retaining tight probabilistic guarantees on specification satisfaction.
Our approach enables formal policy synthesis in up to 8-dimensional state spaces, where exhaustive abstractions are computationally prohibitive.
Additionally, we evaluate the tube expansion in the improvement loop in \cref{fig:framework} and show our approach outperforms policy synthesis using neural certificates~\citep{DBLP:conf/aaai/ZikelicLHC23,DBLP:conf/cav/BadingsKJJ25}.

\textbf{Contributions\enskip}
Our contributions are threefold:
\textit{(i)}~We introduce a learning-guided abstraction framework that uses an untrusted RL policy to identify a sparse subset of relevant state-action~pairs.
\textit{(ii)}~We prove that the resulting sparse abstraction is sound: the SMDP value lower-bounds the probability with which the refined policy satisfies the specification on the continuous MDP, \emph{independent of the quality of the guiding RL policy}.
\textit{(iii)}~We show empirically that learning-guided abstractions reduce abstract model sizes significantly while retaining strong probabilistic guarantees.

\textbf{Further related work\enskip}
Formal abstractions are well-studied using various abstract models, including MDPs \citep{DBLP:journals/tac/HaesaertS21,DBLP:journals/automatica/ZamaniAG15,Abate2008probabilisticSystems}, interval MDPs \citep{DBLP:journals/tac/LahijanianAB15,DBLP:conf/aaai/BadingsRA023}, and, most recently, SMDPs~\citep{DBLP:journals/corr/abs-2507-02213}.
Iterative refinement has been proposed to improve scalability~\citep{DBLP:journals/tac/LahijanianAB15,DBLP:journals/siamads/SoudjaniA13,DBLP:journals/tac/DutreixC21} but still abstracts the \emph{full} state-action space.
In contrast, we use learning to construct an abstraction only over a sparse state-action tube.
Related ideas appear in \cite{DBLP:conf/cdc/SunS22}, which restricts actions but not the state space based on a learned policy, and in~\cite{DBLP:conf/iccps/MajumdarMSSZ21}, which uses open-loop trajectories to guide abstraction of non-stochastic systems.

An alternative to formal abstraction is to find a \emph{certificate function} that implies the satisfaction of a specification~\citep{DBLP:journals/tac/PrajnaJP07,DBLP:journals/jmlr/PerkinsB02}. 
Recent approaches represent certificates as neural networks, often trained in counterexample-guided frameworks~\citep{DBLP:conf/nips/ChangRG19,DBLP:conf/corl/RichardsB018,DBLP:conf/nips/ZhouQSL22,DBLP:conf/nips/00010KV23,DBLP:conf/aaai/NeustroevGL25,DBLP:journals/trob/DawsonGF23,DBLP:journals/csysl/MathiesenCL23,DBLP:conf/aaai/ZikelicLHC23}.
Closest to our setting is the neural certificate synthesis method for stochastic reach-avoid control by~\cite{DBLP:conf/cav/BadingsKJJ25}, to which we empirically compare in \cref{sec:experiments}.

Finally, \emph{shields} block unsafe actions~\citep{DBLP:journals/cacm/KonighoferBJJP25,DBLP:conf/aaai/AlshiekhBEKNT18} but, for continuous state-action MDPs, rely on finite abstractions and inherit their scalability limitations. 
Complementary work verifies a \emph{given} learned policy~\citep{DBLP:conf/uai/CorsiMF21,DBLP:conf/aaai/VinzentHH26} or its distillation on a latent space abstraction~\citep{DBLP:conf/iclr/DelgrangeN023,DBLP:conf/aaai/DelgrangeN022}.
In contrast, we use learning only to guide abstraction and synthesize a new policy with formal guarantees on the satisfaction probability.

\section{Problem Formulation}
\label{sec:problem}
We consider continuous-state and continuous-action Markov decision processes (MDPs), represented by discrete-time stochastic systems (DTSS) to make the underlying nonlinear dynamics explicit:

\begin{definition}[DTSS]
    \label{def:DTSS}
    A \emph{discrete-time stochastic system (DTSS)} is a tuple $\dtss \coloneqq \DTSS$, where $\X \subseteq \R^d$ is the (continuous) \emph{state space}, $\U \subseteq \R^m$ is the (continuous) \emph{action space}, $\Noise \subseteq \R^p$ is the \emph{noise space}, $\noisedist \colon \mathcal{B}_{\Noise} \to [0,1]$ is a \emph{probability measure} on the Borel $\sigma$-algebra $\mathcal{B}_\Noise$ on $\Noise$, and $f \colon \X \times \U \times \Noise \to \X$ is a measurable (nonlinear) \emph{transition function}.
\end{definition}

For simplicity, we defer all relevant measurability assumptions on spaces and functions to \cref{app:measurability}.
The state $\x_t$ of a DTSS evolves recursively over the discrete time steps $t \in \Nzero$ according to
\begin{equation}
    \state_{t+1} = \dynamics(\state_t, \control_t, \noise_t), 
\label{eq:dynamical_system}
\end{equation}
where the disturbances $(\noise_t)_{t \in \Nzero}$ are i.i.d. and distributed according to $\noisedist$.
An \emph{execution} of $\dtss$ is an infinite sequence $(\state_t,\control_t,\noise_t)_{t \in \Nzero}$ satisfying \cref{eq:dynamical_system} for all $t \in \Nzero$.
The actions $\control_t$ are selected by a \emph{Markov policy}
$\policy = (\policy_0,\policy_1,\policy_2,\ldots)$ with $\policy_t \colon \X \to \U$, such that $\control_t \coloneqq \policy_t(\state_t)$ for all $t \in \Nzero$. 
We focus on reach-avoid objectives, which require reaching a target set while avoiding an unsafe set.
Formally, this objective is defined as a \emph{reach-avoid specification}.

\begin{definition}[Reach-avoid specification]
    \label{def:reachavoid}
    A \emph{reach-avoid specification} is a tuple
    $\tuple{\X_0, \XTarget, \XUnsafe, \horizon}$, where $\X_0 \subseteq \X$ is the set of \emph{initial states},
    $\XTarget \subseteq \X$ is the set of \emph{target states},
    $\XUnsafe \subseteq \X$ is the set of \emph{unsafe states}, 
    and where $\horizon \in \N \cup \{\infty\}$ is the (possibly unbounded) \emph{time horizon}.
\end{definition}

Fixing a policy $\policy$ and any initial state $\state_0 \in \X$ induces a Markov process over the space of executions, whose probability measure we denote by
$\Prob^\policy_{\state_0}$~\citep{Bertsekas.Shreve78,DBLP:books/wi/Puterman94}.
This probability measure defines the \emph{reach-avoid probability} of a policy $\policy$ and an initial state $\state_0 \in \X$ as
\begin{equation}
    \label{eq:reachavoid_prob}
    \satprob^\policy_{\x_0}(\XTarget, \XUnsafe, \horizon) \coloneqq
    \Prob^\policy_{\x_0} 
    \left\{ 
        \exists t \leq \horizon \mid
        \x_t \in \XTarget 
        \wedge
        ( \forall t' \leq t : \x_{t'} \notin \XUnsafe )
    \right\}.
\end{equation}
Intuitively, $\satprob^\policy_{\x_0}(\XTarget, \XUnsafe, \horizon)$ is the probability that, starting in $\state_0$, the system reaches $\XTarget$ within $\horizon$ steps without first reaching $\XUnsafe$.
Our objective is to synthesize a policy with a formally guaranteed reach-avoid probability.
For a desired threshold $\threshold \in (0,1)$, we consider the following problem.

\begin{problem}[Policy synthesis]
    \label{problem:synthesis}
    For a known DTSS $\dtss$, a reach-avoid specification
    $\tuple{\X_0, \XTarget,\XUnsafe,\horizon}$,
    and a threshold $\threshold \in (0,1)$,
    compute a Markov policy
    $\policy = (\policy_0,\policy_1,\policy_2,\ldots)$
    such that
    \begin{equation*}
        \satprob^\policy_{\state_0}
        (\XTarget,\XUnsafe,\horizon)
        \geq
        \threshold
        \qquad
        \text{for all } \state_0 \in \X_0.
    \end{equation*}
\end{problem}

Solving \cref{problem:synthesis} requires dynamic programming over the continuous, nonlinear, and stochastic dynamics of $\dtss$, which is computationally intractable in general~\citep{Bertsekas.Shreve78}.
Standard RL methods optimize the objective empirically but do not provide the formal bound required in \cref{problem:synthesis}.
Instead, we construct a sound, finite abstraction of the DTSS, on which we can synthesize a policy. 
As the abstract model is conservative, this approach is \emph{sound but not complete}: any policy returned solves \cref{problem:synthesis}, but failure to find one does not prove the absence of a solution.

\section{Abstraction-Based Policy Synthesis}

In this section, we present our approach to solving \cref{problem:synthesis} using an abstraction as a finite \emph{set-valued Markov decision process} (SMDP), a generalization of MDPs~\citep{DBLP:conf/ijcai/TrevizanCB07}.
While the transition function of a standard MDP maps every state-action pair to a distribution over next states, the transition function of an SMDP maps to a distribution over \emph{sets of next states}.

\begin{definition}[SMDP]
    A \emph{set-valued Markov decision process} (SMDP) is a tuple $\smdp = \SMDP$, where
    $\S$ is a finite set of states, 
    $\A$ is a finite set of actions, with $\A(s) \neq \emptyset$ a nonempty subset of actions enabled in state $s$, and
    $\transfun \colon \{ (s,a) : s \in \S, \, a \in \A(s) \} \to \distr{2^\S \setminus \{\emptyset\}}$
    is a transition function.
\end{definition}

An SMDP defines a game between a policy\footnote{For clarity, we write $\policy$ for a policy of a DTSS $\dtss$ and $\policyFin$ for a policy of an SMDP $\smdp$.}
$\policyFin = (\policyFin_0,\policyFin_1,\policyFin_2,\ldots)$,
where each $\policyFin_t \colon \S \to \A$ satisfies $\policyFin_t(s) \in \A(s)$,
and an \emph{adversary}.
At state $s \in \S$, the policy selects an action $a \in \A(s)$, and a set $S' \sim \transfun(s,a)$ of successor states is sampled.
The adversary then selects the successor state from~$S'$.

\begin{definition}[Adversary]
    A \emph{Markov adversary} for $\smdp$ is a sequence
    $\adversary = (\adversary_0,\adversary_1,\adversary_2,\ldots)$ of functions
    $
        \adversary_t \colon \S \times \A \times \bigl(2^\S \setminus \{\emptyset\}\bigr) \to \S
    $
    satisfying
    $\adversary_t(s,a,S') \in S'$
    for all $s \in \S$, $a \in \A(s)$,
    $S' \in 2^\S \setminus \{\emptyset\}$.
\end{definition}

Fixing an adversary $\adversary$ induces, for every $s \in \S$, $a \in \A(s)$, and $t \in \Nzero$, a probability distribution $\transfun^{\adversary_t}(s,a) \in \distr{\S}$ over next states, defined as $\transfun^{\tau_t}(s,a)(s') \coloneqq \sum_{S' : \tau_t(s,a,S') = s'} \transfun(s,a)(S')$ for all $s' \in \S$.
Thus, each transition probability $\transfun^{\adversary_t}(s,a)(s')$ is the sum of the probabilities $P(s,a)(S')$ for all sets $S' \in 2^\S \setminus \{\emptyset\}$ for which the adversary selects $s' = \adversary_t(s,a,S') \in S'$ as the successor state.

A reach-avoid specification for an SMDP is a tuple $\tuple{\S_0, \STarget, \SUnsafe, \horizon}$, where $\S_0, \STarget, \SUnsafe \subseteq \S$ are the initial, target, and unsafe states, respectively, and $\horizon \in \N \cup \{\infty\}$ is the horizon.
Fixing an initial state $s_0 \in \S$, a policy $\policyFin$, and an adversary $\adversary$ for an SMDP induces a (finite-state) Markov process over the space of executions with probability measure $\Prob^{\policyFin,\adversary}_{s_0}$.
On this Markov process, we naturally define the robust reach-avoid probability of a policy $\policyFin$ over the set $\Adversaries$ of all Markov adversaries as
\begin{equation}
    \label{eq:robust_satprob}
    \satprob^{\policyFin}_{s_0}(\STarget, \SUnsafe, \horizon) \coloneqq
    \min_{\adversary \in \Adversaries}
    \Prob^{\policyFin,\adversary}_{s_0}
    \left\{
        \exists t \leq \horizon \mid
        s_t \in \STarget
        \wedge
        ( \forall t' \leq t : s_{t'} \notin \SUnsafe )
    \right\}.
\end{equation}
The \emph{optimal reach-avoid probability} is defined by maximizing over the set $\Sigma$ of Markov policies:
\begin{equation}
    \label{eq:optimal_robust_satprob}
    \satprob^\star_{s_0}(\STarget, \SUnsafe, \horizon) \coloneqq \max_{\policyFin \in \Sigma} \satprob^{\policyFin}_{s_0}(\STarget, \SUnsafe, \horizon).
\end{equation}
As described in \cref{app:SMDP_DP}, this optimal probability and a corresponding optimal SMDP policy $\policyFin^\star$ can be computed by dynamic programming over value functions $V_t\colon\S\to[0,1]$ for all $t \in \Nzero$.

\subsection{Abstraction procedure}
\label{sec:abstraction_procedure}

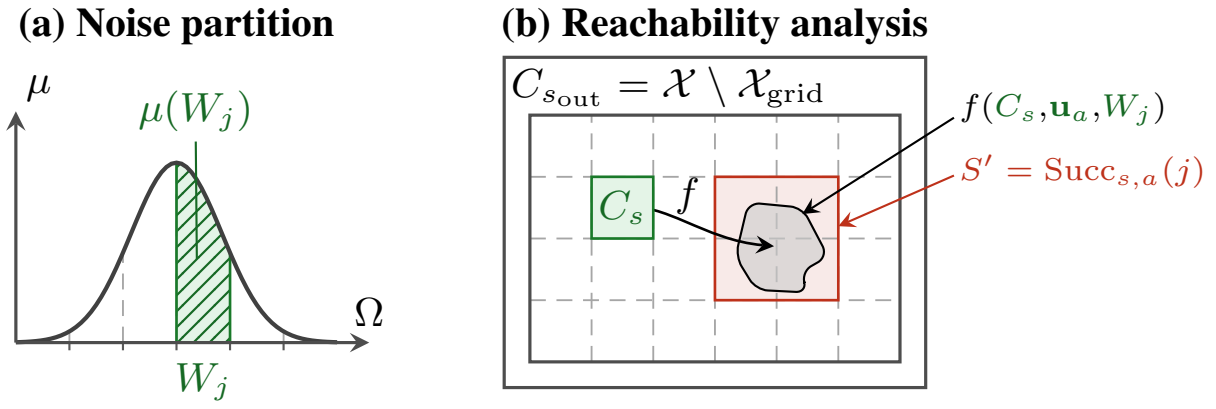
\begin{figure}[t]
    \centering
    \input{figures/abstraction_sub}
    \caption{
        The noise partition (a), reachability analysis (b), and a fragment of the SMDP~(c).
        For all $\cell_s$, $a$, and $W_j$, we compute the reachable set $\dynamics(\cell_s,\control_a,W_j)$ and the intersecting abstract states $S'$.
    }
    \label{fig:abstraction-procedure}
\end{figure}

We describe our abstraction of a given DTSS $\dtss = \DTSS$ and specification $\tuple{\X_0, \XTarget, \XUnsafe, \horizon}$ into a finite SMDP $\smdp = \SMDP$ with a specification $\tuple{\S_0, \STarget, \SUnsafe, \horizon}$. 
This abstraction builds on the work by~\cite{DBLP:journals/corr/abs-2507-02213}, adapted to our synthesis problem.
As shown in \Cref{fig:abstraction-procedure}, we discretize the state, action, and noise space, and define the transition function by reachability analysis.

\textbf{State partition\enskip}
Since $\X$ may be unbounded, we select a compact subset $\Xgrid \subseteq \X$ that we partition into $n_\state \in \N$ nonempty, disjoint cells.
Moreover, we define one additional cell to represent $\X \setminus \Xgrid$.
We define the abstract states $\S \coloneqq \{s_1, \ldots, s_{n_\state}\} \cup \{s_\out\}$, where each state $s_i$ corresponds to a cell $\cell_{s_i} \subseteq \Xgrid$, and $\cell_{s_\out} = \X \setminus \Xgrid$.
We associate the state partition with an \emph{abstraction function} $\AbsF \colon \X \to \S$ that maps every continuous state to an abstract state, such that $\AbsF(\x)=s$ if $\x\in\cell_s$.

\textbf{Action grid\enskip}
We define $n_\control \in \N$ abstract actions $\A \coloneqq \{a_1, \ldots, a_{n_\control}\}$, each associated with a continuous action $\control_a \in \U$.
Every abstract action is enabled in all states, i.e., $\A(s) = \A$ for all $s \in \S$.

\textbf{Noise partition\enskip}
Similar to the states, we partition a compact subset $\NoiseGrid \subseteq \Noise$ of the noise space into $n_\noise \in \N$ nonempty, disjoint cells. We index these cells and the remainder by $\J \coloneqq \{j_1, \ldots, j_{n_\noise}\} \cup \{j_\out\}$, where each $j_i$ corresponds to a cell $W_{j_i} \subseteq \NoiseGrid$, and $W_{j_\out} = \Noise \setminus \NoiseGrid$.

\textbf{Reachability analysis\enskip}
For every state $s \in \S$, action $a \in \A(s)$, and noise element $j \in \J \setminus \{ j_\out \}$, we define $\Succ_{s,a}(j) \subseteq \S$ as any \emph{overapproximation} of the set of possible abstract successor states:
\begin{equation}
    \label{eq:successors}
    \Succ_{s,a}(j)
    \supseteq
    \left\{
        \AbsF\left(
            \dynamics(\x, \control_a, \noise)
        \right)
        \mid \x \in \cell_s ,\ \noise \in W_j
    \right\}.
\end{equation}
For the remainder cell $j_\out$, we let $\Succ_{s,a}(j_\out) \coloneqq \S$, i.e., any transition can happen.
If $\cell_{s_\out}=\emptyset$, we also set $\Succ_{s_\out,a}(j)\coloneqq\S$ for all $a\in\A(s_\out)$, $j\in\J$.
The transition probability of a nonempty successor set $S'\subseteq\S$ is the sum of the noise probability mass $\noisedist(W_j)$ of noise cells $W_j$ inducing it:
\begin{equation}
    \label{eq:dense-smdp-transition}
    \transfun(s,a)(S')
    \coloneqq
    \sum_{j \in \J : \,\Succ_{s,a}(j)=S'}
    \noisedist(W_j).
\end{equation}
Importantly, while the number of sets $S' \in 2^\S$ is combinatorial, at most $|\J|$, but often even fewer, sets $S'$ have a nonzero probability $P(s,a)(S')$, leading to a highly sparse transition function.

\begin{remark}
    Satisfying \cref{eq:successors} with equality leads to the tightest abstraction but requires expensive \emph{exact} nonlinear reachability computations under $f$.
    Thus, we use interval arithmetic to \emph{overapproximate} $\dynamics(\cell_s, \control_a, W_j)$ and $\Succ_{s,a}(j)$, which preserves soundness of the SMDP; see~\cref{app:IBP} for details.
\end{remark}

\textbf{Reach-avoid specification\enskip}
Finally, we conservatively underapproximate the target states $\XTarget$ and overapproximate the initial states $\X_0$ and unsafe states $\XUnsafe$ of the reach-avoid specification for $\dtss$:
\[
    \S_0 \coloneqq \AbsF(\X_0),    
    \quad
    \STarget \coloneqq \{s \in \S \mid \cell_s \subseteq \XTarget\},
    \quad
    \text{and}
    \quad
    \SUnsafe \coloneqq \AbsF(\XUnsafe) \cup \{ s_\out \}.
\]

\subsection{Soundness of the abstraction}
\label{sec:abstraction_soundness}

We now show how to use the SMDP abstraction procedure from \cref{sec:abstraction_procedure} to solve \cref{problem:synthesis}.

\begin{definition}[Refined policy]
    \label{def:refined_policy}
    Let $\dtss = \DTSS$ be a DTSS. 
    Follow the procedure from \cref{sec:abstraction_procedure} to construct the abstract SMDP $\smdp = \SMDP$.
    Let $\policyFin = (\policyFin_0, \policyFin_1, \ldots)$ be a Markov policy for $\smdp$.
    The \emph{refinement} of $\policyFin$ for the DTSS $\dtss$ is the Markov policy $\policy = (\policy_0, \policy_1, \ldots)$ defined by
    \[
        \policy_t(\x) \coloneqq \control_{\policyFin_t(\AbsF(\x))}
        \qquad \text{for all } \x \in \X, \, t \in \Nzero.
    \]
\end{definition}

In other words, the refined policy $\policy$ selects the continuous action $\control_a$ associated with the abstract action $a = \policyFin_t(s)$ selected in the abstract state $s = \AbsF(\x)$ corresponding to the continuous state $\x$.
The following theorem establishes the soundness of our abstraction procedure by showing that the reach-avoid probability of the refined policy $\policy$ is lower-bounded by that of the abstract policy $\policyFin$.

\begin{restatable}[Abstraction soundness]{theorem}{soundnessthm}
    \label{thm:soundness}
    Let $\dtss = \DTSS$ be a DTSS, and let $\tuple{\X_0, \XTarget,\XUnsafe,\horizon}$ be a reach-avoid specification.
    Follow the procedure from \cref{sec:abstraction_procedure} to construct the abstract SMDP $\smdp = \SMDP$ with the specification $\tuple{\S_0, \STarget, \SUnsafe, \horizon}$.
    Then, for every Markov policy $\policyFin$ for $\smdp$, its refined Markov policy $\policy$ for $\dtss$, as given in \cref{def:refined_policy}, satisfies
    \begin{equation}
        \label{eq:soundness}
        \satprob^{\policy}_{\x_0}(\XTarget, \XUnsafe, \horizon)
        \;\geq\;
        \satprob^{\policyFin}_{\AbsF(\x_0)}(\STarget, \SUnsafe, \horizon)
        \qquad \text{for all } \x_0 \in \X.
    \end{equation}
\end{restatable}
We provide the proof of \cref{thm:soundness} in \cref{app:soundness-proof}.
Since $\S_0$ contains $\AbsF(\state_0)$ for all $\state_0 \in \X_0 \subseteq \X$ by construction, \cref{thm:soundness} directly leads to the following solution to \cref{problem:synthesis}.

\begin{corollary}
    \label{cor:synthesis}
    If $\satprob^{\policyFin}_{s_0}(\STarget, \SUnsafe, \horizon) \geq \threshold$ for all $s_0 \in \S_0$, then the refined policy $\policy$ solves \cref{problem:synthesis}.
\end{corollary}

In practice, we thus construct the SMDP abstraction as described in \cref{sec:abstraction_procedure} and check whether $\min_{s_0 \in \S_0} \satprob^\star_{s_0}(\STarget, \SUnsafe, \horizon) \geq \threshold$, i.e., the optimal reach-avoid probability is at least $\threshold$ in all initial SMDP states.
If so, the corresponding refined policy $\policy$ solves \cref{problem:synthesis}.
Otherwise, the outcome is inconclusive: either the abstraction is too conservative, or \cref{problem:synthesis} has no solution at all.

\subsection{The exponential size of abstractions}
\label{sec:abstraction_size}
Although \cref{thm:soundness} holds for arbitrary state partitions, the standard construction (also depicted in \cref{fig:abstraction-procedure}) is to uniformly partition a hyperrectangle $\Xgrid\subseteq\X$ into $N$ cells per state dimension, and to grid $\U$ into $M$ actions per action dimension, enabling every action in every state.
However, using this standard uniform discretization, the abstract states, $|\S| = N^d + 1$, and enabled actions, $|\A(s)| = M^m$, grow \emph{exponentially} with the state dimension $d$ and action dimension $m$, respectively, where $N$ and $M$ are the numbers of discrete states and actions per dimension.
Consequently, the number of unique state-action pairs in the abstract SMDP is $(N^d +1) \cdot M^m$ in the worst case.
This exponential growth of the abstraction size generally makes fine-grained discretizations computationally prohibitive.

\section{Learning-Guided Abstractions}
\label{sec:learning-guided-abstractions}

Learning-guided abstractions target precisely the prohibitive exponential growth of conventional finite-state abstractions.
Our key idea is simple: we retain the rectangular structure of the state partition and uniform action grid but explicitly represent only a small region (i.e., a \emph{tube}) of the corresponding state-action space, while robustly reasoning about all transitions outside this portion.
This construction yields a sparse SMDP with substantially fewer state-action pairs.

\textbf{Reinforcement learning\enskip}
We first train a continuous-action policy using off-the-shelf RL (we use PPO~\citep{DBLP:journals/corr/SchulmanWDRK17} and SAC \citep{DBLP:conf/icml/HaarnojaZAL18} in our experiments), with a cost function encouraging reaching~$\XTarget$ while avoiding~$\XUnsafe$.
Since these RL algorithms generally learn stochastic policies, we let $\policy_\RL \colon \X \to \U$ denote the deterministic policy obtained by taking the mean action.
We generate $Z \in \N$ finite-horizon rollouts of the DTSS under $\policy_\RL$, generating the dataset
\[
\mathfrak{D}_\RL \coloneqq \left\{ \left(\x_0^i, \x_1^i, \ldots, \x_{T_i}^i \right) \,\middle|\, i = 1,\ldots,Z \right\},
\]
where each initial state $\x_0^i$ is sampled uniformly from $\X_0$.
Each rollout has maximum length $T$ and is terminated early upon reaching $\XTarget$ or $\XUnsafe$, so that $T_i \leq T$.
Importantly, $\policy_\RL$ is only used as a heuristic to find promising parts of the state-action space but does not need to be optimal or certified.

\textbf{Tube extraction\enskip}
The sparse abstraction starts from the same dense partition $\{ \cell_s : s \in \S \setminus \{s_\out\}\}$ and abstraction function $\AbsF \colon \X \to \S$ as in \cref{sec:abstraction_procedure}.
But instead of fully representing this dense abstraction, we use $\mathfrak{D}_\RL$ to select a small subset of its abstract states and retain only those states in the sparse SMDP.
First, define the set of abstract states $\emptyset \neq \S_\mathrm{vis} \subset \S$ with cells visited in $\mathfrak{D}_\RL$ as
\[
\Svis \coloneqq \left\{
    \AbsF(\x_t^i) \;\middle|\; t = 0, \ldots, T_i \text{ and } i = 1, \ldots, Z
\right\} \setminus \{ s_\out \}.
\]
To account for the conservative reachability analysis in the SMDP construction, we inflate $\Svis$ to a larger set of active states.
Let $\text{idx}(s) \in \mathbb{Z}^d$ denote the grid index of cell $\cell_s$, and let parameter $\beta \in \mathbb{N}_0^d$ specify the number of cells by which to inflate the visited region in each state dimension.
We define
\[
\Sact \coloneqq
\big\{
    s' \in \S \setminus \{s_\out\}
    \;\big|\;
    \exists s \in \Svis :
    \left| \text{idx}_\ell(s') - \text{idx}_\ell(s) \right|
    \leq \beta_\ell
    \quad
    \forall \ell = 1,\ldots,d
\big\} 
\]
as the set of \emph{active} states within $\beta$ grid cells of at least one cell visited by $\policy_\RL$.
Importantly, these cells can be generated directly from the visited grid indices without computing the full partition.
We provide an example of expanding the visited states $\Svis$ into the active states $\Sact$ in \cref{fig:tube_expansion} in \cref{app:tube_extraction}.

We similarly retain only the $\kappa \leq |\A|$ actions closest to those selected by $\policy_\RL$.
Let $\operatorname{center}(\cell_s) \in \X$ be the center of cell $\cell_s$.
For every $s \in \Sact$, we define $\Aact(s) \subseteq \A$ as the $\kappa$ abstract actions whose associated controls $\control_a$ are closest to $\policy_\RL(\operatorname{center}(\cell_s))$, with distances computed after normalizing $\{\control_a : a \in \A\}$ to a unit cube.
Thus, every active state has exactly $\kappa$ enabled actions, $|\Aact(s)| = \kappa$.

The state-action tube retained in the SMDP abstraction is thus 
$
\tube
\coloneqq
\bigcup\nolimits_{s \in \Sact}
\{s\} \times \Aact(s)
\subseteq
\S \times \A.
$

\subsection{Sparse SMDP abstractions}
\label{sec:sparse-smdp}
We next define a sparse abstract SMDP $\widehat\smdp = \tuple{\widehat\S, \widehat\A, \widehat\transfun}$ over only the state-action tube $\tube$, while merging all other states into $s_\out$.
The set of abstract states is $\widehat{\S}\coloneqq\Sact\cup\{s_\out\}$, where the remainder state $s_\out$ now conservatively represents all states outside $\Sact$, including both inactive grid cells and states outside $\Xgrid$.
The abstraction function of the sparse SMDP is therefore $\widehat{\AbsF}\coloneqq R_{\mathrm{act}}\circ\AbsF$, where
\[
    R_{\mathrm{act}}(s')
    \coloneqq
    \begin{cases}
        s' \enskip& \text{if } s' \in \Sact,\\
        s_\out & \text{otherwise},
    \end{cases}
    \quad\text{for all }s' \in \S.
\]
While the set of abstract actions $\widehat\A \coloneqq \A$ remains unchanged, the enabled actions are $\widehat\A(s) \coloneqq \Aact(s)$ for all $s \in \Sact$, and $\widehat\A(s_\out) = \A$.
For all $s \in \Sact$, $a \in \widehat \A(s)$, and $j \in \J$, define the set of successor states as
$
    \widehat\Succ_{s,a}(j)
    \coloneqq
    \bigl\{R_{\mathrm{act}}(q) : q\in\Succ_{s,a}(j)\bigr\},
$
with $\Succ_{s,a}(j)$ as defined in \cref{eq:successors}.
The sparse transition function $\widehat\transfun$ is defined for every $s\in\Sact$, $a\in\widehat{\A}(s)$, and nonempty $S'\subseteq\widehat{\S}$ as
\begin{equation}
    \label{eq:sparse-smdp-transition}
    \widehat{\transfun}(s,a)(S')
    \coloneqq
    \sum\nolimits_{j\in\J:\,\widehat\Succ_{s,a}(j)=S'}
    \noisedist(W_j),
\end{equation}
and, for all $a \in \A$, define $\widehat{\transfun}(s_\out,a)(\{s_\out\}) = 1$ and $\widehat{\transfun}(s_\out,a)(S') = 0$ for all $S' \neq \{s_\out\}$, so that $s_\out$ is a sink state.
Finally, the initial, target, and unsafe states of the sparse SMDP are
\[
    \widehat{\S}_0 \coloneqq \widehat{\AbsF}(\X_0),
    \qquad
    \widehat{\S}_T \coloneqq \{s \in \Sact \mid \cell_s \subseteq \XTarget\},
    \qquad
    \widehat{\S}_U \coloneqq \widehat\AbsF(\XUnsafe) \cup \{ s_\out \}.
\]

Importantly, \emph{enlarging} the state-action tube $\tube$ can only \emph{reduce} the conservatism.
\cref{thm:sparse-monotonicity} (proven in \cref{app:sparse-soundness-proof}) formalizes this monotonicity by comparing the abstractions for any two nested tubes.

\begin{restatable}[Monotonicity]{theorem}{sparsesoundnessthm}
    \label{thm:sparse-monotonicity}
    Let $\dtss = \DTSS$ be a DTSS, and let
    $\tuple{\X_0, \XTarget, \XUnsafe, \horizon}$ be a reach-avoid specification.
    Let $\tube_1, \tube_2 \subseteq \S \times \A$ be state-action tubes such that $\tube_1 \subseteq \tube_2$.
    Follow~\cref{sec:sparse-smdp} to construct both sparse SMDPs
    $\widehat\smdp_i
    = \tuple{\widehat\S_i,\widehat\A_i,\widehat\transfun_i}$, $i \in \{1,2\}$
    with abstraction function $\widehat\AbsF_i$ and specification
    $\tuple{\widehat\S_{0,i},\widehat\S_{T,i},
    \widehat\S_{U,i},\horizon}$.
    Then, for every $\widehat{\policyFin}_1$ for
    $\widehat\smdp_1$, there exists
    $\widehat{\policyFin}_2$ for $\widehat\smdp_2$ such that
    \begin{equation}
        \label{eq:sparse-monotonicity}
        \satprob^{\widehat{\policyFin}_1}_{\widehat\AbsF_1(\x_0)}
        (\widehat\S_{T,1},\widehat\S_{U,1},\horizon)
        \;\leq\;
        \satprob^{\widehat{\policyFin}_2}_{\widehat\AbsF_2(\x_0)}
        (\widehat\S_{T,2},\widehat\S_{U,2},\horizon)
        \qquad
        \text{for all } \x_0\in\X_0.
    \end{equation}
\end{restatable}
Intuitively, the smaller abstraction $\widehat\smdp_1$ merges more states into the sink state $s_\out$, so the optimal reach-avoid probability cannot exceed that for the larger abstraction $\widehat\smdp_2$.
When $\tube_2 = (\S \setminus \{s_\out\}) \times \A$, we recover the dense abstraction from \cref{sec:abstraction_procedure}, which yields the following corollary.
\begin{corollary}
    \label{cor:synthesis-sparse}
    If $\satprob^{\widehat\policyFin}_{\widehat{s}_0}(\widehat\STarget, \widehat\SUnsafe, \horizon) \geq \threshold$ for all $\widehat{s}_0 \in \widehat\S_0$, then the refined policy $\policy$ solves \cref{problem:synthesis}.
\end{corollary}

\begin{algorithm}[b!]
    \caption{Learning-guided abstraction-based policy synthesis.}
    \label{algo}
    \begin{algorithmic}[1]
        \Require DTSS $\dtss$; specification
        $\tuple{\X_0,\XTarget,\XUnsafe,\horizon}$; threshold $\threshold$;
        parameters $Z,T,\beta,\kappa$; max. iters. $\gamma$
        \Ensure Certified policy $\policy$ for $\dtss$, or \textsc{Inconclusive}

        \State Train RL policy $\policy_\RL$ on DTSS $\dtss$
        \Comment{Policy learning}
        \label{alg:line:train}

        \For{$i = 0,\ldots,\gamma-1$}
            \State Generate $Z$ rollouts under $\policy_\RL$ and collect $\mathfrak{D}_\RL$
            \label{alg:line:rollouts}
            
            \State Given $\beta$ and $\kappa$, compute $\Sact$
            and $\Aact(s)$ for all $s \in \Sact$
            \Comment{State-action tube $\tube$}
            \label{alg:line:tube}
            
            \State Compute $\widehat\smdp = \tuple{\widehat\S,\widehat\A,\widehat\transfun}$ and $\tuple{\widehat\S_0,\widehat\S_T,\widehat\S_U,\horizon}$
            \Comment{Abstraction}
            \label{alg:line:abstract}

            \State Synthesize optimal policy
            $\widehat{\policyFin}^{\star}$ for $\widehat\smdp$
            \Comment{Synthesis}
            \label{alg:line:synthesis}

            \If{$\min_{s_0\in\widehat\S_0} \satprob^{\widehat{\policyFin}^{\star}}_{s_0}
                (\widehat\S_T,\widehat\S_U,\horizon)
                \geq \threshold$}
                \label{alg:line:threshold}

                \State \Return refinement $\policy$ of $\widehat{\policyFin}^{\star}$
                \label{alg:line:return}
            \EndIf
            
            \State Improve $\policy_\RL$ and/or increase $\beta$ or $\kappa$
            \label{alg:line:improve}
        \EndFor

        \State \Return \textsc{Inconclusive}
    \end{algorithmic}
\end{algorithm}

\begin{remark}[Generalizing specifications]
    While our paper is tailored to reach-avoid specifications, abstractions can also handle richer specifications, e.g., in linear temporal logic (LTL)~\citep{DBLP:conf/focs/Pnueli77}.
    The standard approach is to translate the specification into an \emph{automaton} and synthesize a policy on the product between the abstract SMDP and this automaton~\citep{BaierKatoen08}.
    A guiding policy can then be learned using logically constrained RL~\citep{DBLP:journals/corr/abs-1801-08099} or reward machines~\citep{DBLP:journals/jair/IcarteKVM22}.
    Extending our learning-guided construction to this setting is left for future work.
\end{remark}

\subsection{Learning-guided abstraction algorithm}
\Cref{algo} summarizes our learning-guided abstraction procedure.
We train an RL policy $\policy_\RL$ (Line~\ref{alg:line:train}) and run up to $\gamma \in \N$ abstraction iterations, in which we first generate rollouts under $\policy_\RL$ and extract the tube $\tube$ (Lines~\ref{alg:line:rollouts}--\ref{alg:line:tube}).
We then compute the sparse SMDP (Line~\ref{alg:line:abstract}) and an optimal policy $\widehat\policyFin^\star$ (Line~\ref{alg:line:synthesis}).
If the reach-avoid probability is at least $\threshold$ for all $s_0 \in \widehat\S_0$ (Line~\ref{alg:line:threshold}), its refinement $\policy$ for the original DTSS solves \cref{problem:synthesis} by \cref{cor:synthesis-sparse}.
Otherwise, the result is inconclusive, and we improve the abstraction in the next iteration using one of the following refinement mechanisms:
\begin{enumerate}[leftmargin=*, itemsep=0pt, topsep=0pt]
    \item \textbf{Improve RL policy.} 
    A poor $\policy_\RL$ may identify an unhelpful tube $\tube$.
    In practice, we thus continue training $\policy_\RL$ as long as the empirical satisfaction of the specification on $\mathfrak{D}_\RL$ is unsatisfactory.
    \item \textbf{Tube expansion.}
    Even for a good RL policy, the tube $\tube$ may be too restrictive to compensate for the conservatism in the abstraction.
    We thus increase the state-inflation parameter $\beta$ or the number $\kappa$ of active actions to enlarge the set of state-action pairs explicitly modeled in the sparse SMDP.
    \item \textbf{Finer discretizations.}
    Finally, refining the discretization of the state, action, or noise space may reduce the conservatism in the abstraction and, therefore, improve the reach-avoid probability.
\end{enumerate}
In our experiments, we test different tube expansion parameters $\beta$ and $\kappa$.
The third is complementary to our learning-guided construction and can be combined with existing refinements, e.g.,~\cite{DBLP:journals/tac/LahijanianAB15, DBLP:journals/siamads/SoudjaniA13, DBLP:journals/tac/DutreixC21}, so we do not evaluate it separately.

\section{Experimental Evaluation}
\label{sec:experiments}
We perform numerical experiments to answer the following questions about our approach:
\begin{enumerate}[label=\textbf{Q\arabic*:}, leftmargin=*, itemsep=-0pt, topsep=-0pt]
    \item Can learning-guided abstractions effectively reduce the size of abstractions (in number of abstract state-action pairs) while retaining tight probabilistic guarantees on synthesized policies?
    \item Within the abstraction improvement loop, how do the tube inflation parameter $\beta$ and the number of active actions $\kappa$ influence the size of abstractions and the resulting certified policies?
    \item Can learning-guided abstractions outperform neural certificates for reach-avoid specifications?
    \item How does the size of the initial state set $\X_0$ affect performance of learning-guided abstractions?
\end{enumerate}

\textbf{Setup\enskip}
We implement our approach in Python, using JAX~\citep{jax2018github} for accelerated computation, and interval bound propagation to soundly overapproximate reachable sets in \cref{eq:successors}; see~\cref{app:IBP}.
We synthesize optimal SMDP policies by robust policy iteration (RPI), converging from below to the optimal reach-avoid probability.
We report all hyperparameters (such as $\beta$, $\kappa$, and state space partitions) in \cref{app:hyperparameters,app:model_specifications}.
The experiments are run on a laptop with an Apple M5 CPU and \SI{24}{\giga\byte} of RAM.
The code is available at \url{https://github.com/tbadings/LGA}.

\textbf{Benchmarks\enskip}
We run experiments on a diverse benchmark set, adapted from the formal abstractions literature~\citep{DBLP:journals/jair/BadingsRAPPSJ23} and Gymnasium Classic Control environments~\citep{DBLP:conf/nips/TowersKBCDGKKKP25}; see~\cref{app:experiments} for details.
For each benchmark, we compute an optimal policy on the resulting abstraction and, for a given initial state $\x_0$, report the reach-avoid probability $\satprob^\star_{s_0}$ in the corresponding SMDP state $s_0$.
By \cref{thm:soundness,thm:sparse-monotonicity}, this probability $\satprob^\star_{s_0}$ is a valid threshold $\threshold$ that solves \cref{problem:synthesis}.    

\begin{table*}[t!]
\setlength{\tabcolsep}{5pt}
\renewcommand{\arraystretch}{0.6}
\setlength{\aboverulesep}{0.3ex} %
\setlength{\belowrulesep}{0.4ex} %
\centering
\providecommand{\mytimes}{\mkern1mu{\times}\mkern1mu} %
\caption{State-action dimensions $(d,m)$, average abstraction sizes and runtimes (split into RL training, abstraction construction, and robust policy iteration; RPI), and reach-avoid probabilities over 5 seeds.
The dense baseline is deterministic and thus run on a single seed, only reporting the median.}
\label{tab:main_results}
\resizebox{\textwidth}{!}{%
\begin{tabular}{llll rrr rrrr rrr}
\toprule
\multirow{2}{*}{\textbf{Benchmark}} & \multirow{2}{*}{$d$} & \multirow{2}{*}{$m$} & \multirow{2}{*}{\textbf{Method}} & \multicolumn{3}{c}{\textbf{Abstraction size}} & \multicolumn{4}{c}{\textbf{Runtime} (seconds)} & \multicolumn{3}{c}{\textbf{Reach-avoid prob.} $\satprob^\star_{s_0}$} \\
\cmidrule(lr){5-7} \cmidrule(lr){8-11} \cmidrule(lr){12-14}
& & & & $|\S|$ & $|\A(s)|$ & $|\S| \cdot |\A(s)|$ & RL & Abstraction & RPI & Total & Min & Median & Max \\
\midrule
\textbf{MountainCar} & 2 & 1 & Dense & $5.0 \mytimes 10^4$ & 3 & $1.5 \mytimes 10^5$ & \text{--} & $0.9$ & $10.0$ & $10.8$ & \text{--} & $0.977$ & \text{--} \\
 & & & Ours (PPO) & $3.6 \mytimes 10^4$ & 3 & $1.1 \mytimes 10^5$ & $6.6$ & $0.6$ & $12.2$ & $19.4$ & $0.962$ & $0.963$ & $0.964$ \\
 & & & Ours (SAC) & $3.6 \mytimes 10^4$ & 3 & $1.1 \mytimes 10^5$ & $14.2$ & $0.6$ & $11.9$ & $26.8$ & $0.962$ & $0.963$ & $0.963$ \\
\midrule
\textbf{Pendulum} & 2 & 1 & Dense & $9.0 \mytimes 10^4$ & 11 & $9.9 \mytimes 10^5$ & \text{--} & $1.1$ & $40.4$ & $41.5$ & \text{--} & $0.991$ & \text{--} \\
 & & & Ours (PPO) & $6.4 \mytimes 10^4$ & 5 & $3.2 \mytimes 10^5$ & $7.3$ & $0.7$ & $81.7$ & $89.8$ & $0.968$ & $0.979$ & $0.986$ \\
 & & & Ours (SAC) & $6.1 \mytimes 10^4$ & 5 & $3.0 \mytimes 10^5$ & $14.9$ & $0.7$ & $24.2$ & $39.8$ & $0.987$ & $0.988$ & $0.989$ \\
\midrule
\textbf{Dubins3D} & 3 & 2 & Dense & $1.0 \mytimes 10^6$ & 25 & $2.5 \mytimes 10^7$ & \text{--} & $3.0$ & $173.2$ & $176.1$ & \text{--} & $0.994$ & \text{--} \\
 & & & Ours (PPO) & $2.9 \mytimes 10^5$ & 9 & $2.6 \mytimes 10^6$ & $29.1$ & $1.0$ & $54.5$ & $84.7$ & $0.992$ & $0.993$ & $0.993$ \\
 & & & Ours (SAC) & $2.6 \mytimes 10^5$ & 9 & $2.3 \mytimes 10^6$ & $74.1$ & $1.0$ & $71.3$ & $146.4$ & $0.991$ & $0.991$ & $0.992$ \\
\midrule
\textbf{CartPole} & 4 & 1 & Dense & $6.4 \mytimes 10^9$ & 41 & $2.6 \mytimes 10^{11}$ & \text{--} & \multicolumn{3}{c}{\texttt{out of memory}} & \text{--} & \text{--} & \text{--} \\
 & & & Ours (PPO) & $1.6 \mytimes 10^7$ & 21 & $3.3 \mytimes 10^8$ & $62.6$ & $67.5$ & $105.5$ & $235.5$ & $0.998$ & $0.998$ & $0.998$ \\
 & & & Ours (SAC) & $1.4 \mytimes 10^7$ & 21 & $2.9 \mytimes 10^8$ & $135.2$ & $58.1$ & $150.0$ & $343.3$ & $0.998$ & $0.998$ & $0.998$ \\
\midrule
\textbf{Dubins4D} & 4 & 2 & Dense & $5.0 \mytimes 10^7$ & 25 & $1.3 \mytimes 10^9$ & \text{--} & \multicolumn{3}{c}{\texttt{out of memory}} & \text{--} & \text{--} & \text{--} \\
 & & & Ours (PPO) & $2.3 \mytimes 10^6$ & 9 & $2.1 \mytimes 10^7$ & $111.3$ & $5.8$ & $195.4$ & $312.5$ & $0.904$ & $0.987$ & $0.992$ \\
 & & & Ours (SAC) & $1.7 \mytimes 10^6$ & 9 & $1.5 \mytimes 10^7$ & $290.5$ & $4.4$ & $104.3$ & $399.2$ & $0.986$ & $0.993$ & $0.994$ \\
\midrule
\textbf{Quadcopter4D} & 4 & 2 & Dense & $6.4 \mytimes 10^5$ & 25 & $1.6 \mytimes 10^7$ & \text{--} & $2.6$ & $62.9$ & $65.5$ & \text{--} & $0.993$ & \text{--} \\
 & & & Ours (PPO) & $9.4 \mytimes 10^4$ & 9 & $8.5 \mytimes 10^5$ & $18.9$ & $0.8$ & $4.4$ & $24.1$ & $0.963$ & $0.990$ & $0.991$ \\
 & & & Ours (SAC) & $8.7 \mytimes 10^4$ & 9 & $7.8 \mytimes 10^5$ & $45.8$ & $0.8$ & $4.6$ & $51.2$ & $0.976$ & $0.981$ & $0.991$ \\
\midrule
\textbf{Quadcopter4D} & 5 & 2 & Dense & $3.2 \mytimes 10^6$ & 25 & $8.0 \mytimes 10^7$ & \text{--} & $10.8$ & $219.6$ & $230.4$ & \text{--} & $0.996$ & \text{--} \\
(+batt.+damp.) & & & Ours (PPO) & $5.0 \mytimes 10^5$ & 25 & $1.2 \mytimes 10^7$ & $9.1$ & $2.4$ & $34.3$ & $45.8$ & $0.977$ & $0.987$ & $0.987$ \\
 & & & Ours (SAC) & $4.9 \mytimes 10^5$ & 25 & $1.2 \mytimes 10^7$ & $17.5$ & $2.4$ & $30.7$ & $50.6$ & $0.981$ & $0.988$ & $0.992$ \\
\midrule
\textbf{Quadcopter6D} & 6 & 3 & Dense & $3.5 \mytimes 10^7$ & 125 & $4.4 \mytimes 10^9$ & \text{--} & \multicolumn{3}{c}{\texttt{out of memory}} & \text{--} & \text{--} & \text{--} \\
 & & & Ours (PPO) & $3.2 \mytimes 10^6$ & 27 & $8.6 \mytimes 10^7$ & $65.0$ & $13.5$ & $225.2$ & $303.7$ & $0.995$ & $0.995$ & $0.995$ \\
 & & & Ours (SAC) & $2.0 \mytimes 10^6$ & 27 & $5.3 \mytimes 10^7$ & $158.8$ & $8.5$ & $139.4$ & $306.8$ & $0.777$ & $0.995$ & $0.995$ \\
\midrule
\textbf{Quadcopter6D} & 7 & 3 & Dense & $7.0 \mytimes 10^8$ & 125 & $8.8 \mytimes 10^{10}$ & \text{--} & \multicolumn{3}{c}{\texttt{out of memory}} & \text{--} & \text{--} & \text{--} \\
(+battery) & & & Ours (PPO) & $3.7 \mytimes 10^7$ & 27 & $1.0 \mytimes 10^9$ & $193.5$ & $338.2$ & $866.1$ & $1\,397.9$ & $0.995$ & $0.996$ & $0.996$ \\
 & & & Ours (SAC) & $1.7 \mytimes 10^7$ & 27 & $4.7 \mytimes 10^8$ & $415.1$ & $161.7$ & $436.7$ & $1\,013.6$ & $0.736$ & $0.996$ & $0.996$ \\
\midrule
\textbf{Crossroads} & 8 & 4 & Dense & $1.0 \mytimes 10^{10}$ & 625 & $6.6 \mytimes 10^{12}$ & \text{--} & \multicolumn{3}{c}{\texttt{out of memory}} & \text{--} & \text{--} & \text{--} \\
 & & & Ours (PPO) & $3.6 \mytimes 10^7$ & 81 & $2.9 \mytimes 10^9$ & $445.5$ & $1\,040.7$ & $3\,272.7$ & $4\,758.9$ & $0.998$ & $0.998$ & $0.998$ \\
 & & & Ours (SAC) & $1.2 \mytimes 10^7$ & 81 & $9.9 \mytimes 10^8$ & $607.8$ & $366.6$ & $891.4$ & $1\,865.8$ & $0.998$ & $0.998$ & $0.998$ \\
\bottomrule
\end{tabular}%
}
\end{table*}

\textbf{Q1: Effectiveness of learning-guided abstractions\enskip}
We compare our learning-guided abstractions versus the \emph{dense} SMDP abstraction from~\cite{DBLP:journals/corr/abs-2507-02213} and described in \cref{sec:abstraction_procedure}.
This dense baseline represents the full (exponential) abstract state-action space.
To show our framework is independent of the RL algorithm used to train $\policy_\RL$, we use both an on-policy (PPO) and an off-policy method (SAC).
For each instance, we run a single iteration of \cref{algo} across $5$ random seeds.

\cref{tab:main_results} shows that learning-guided abstractions have substantially smaller state and action spaces (up to three orders of magnitude, e.g., for Crossroads) while only marginally reducing the median reach-avoid probability (at most $1.4\%$).
RL randomness may occasionally yield a less suitable tube and thus a lower, yet sound, reach-avoid probability (e.g., for Quadcopter6D, SAC).
Although these benefits do not outweigh the RL training on smaller benchmarks, our approach substantially reduces the total runtime for larger benchmarks and solves all benchmarks where the dense baseline runs out of memory.
Neither PPO nor SAC consistently dominates, which shows that these benefits are robust to the choice of RL algorithm.
The bounds in \cref{tab:main_results} hold not only for the singleton initial state $\X_0 = \{\x_0\}$, but for the entire cell $\cell_s$ containing $\x_0$, as the right-hand sides in \cref{thm:soundness,thm:sparse-monotonicity} are constant within each cell.
Across $1000$ simulations on the DTSS under the synthesized policy, all empirical reach-avoid probabilities exceed the bound $\satprob^\star_{s_0}$ (thus omitted from \cref{tab:main_results}).

\begin{figure}[t!]
\centering

\begin{minipage}{0.28\textwidth}
    \centering
    \mbox{\footnotesize\textbf{Quadcopter6D+batt.} (22 steps)}\\
    \includegraphics[height=2.9cm]{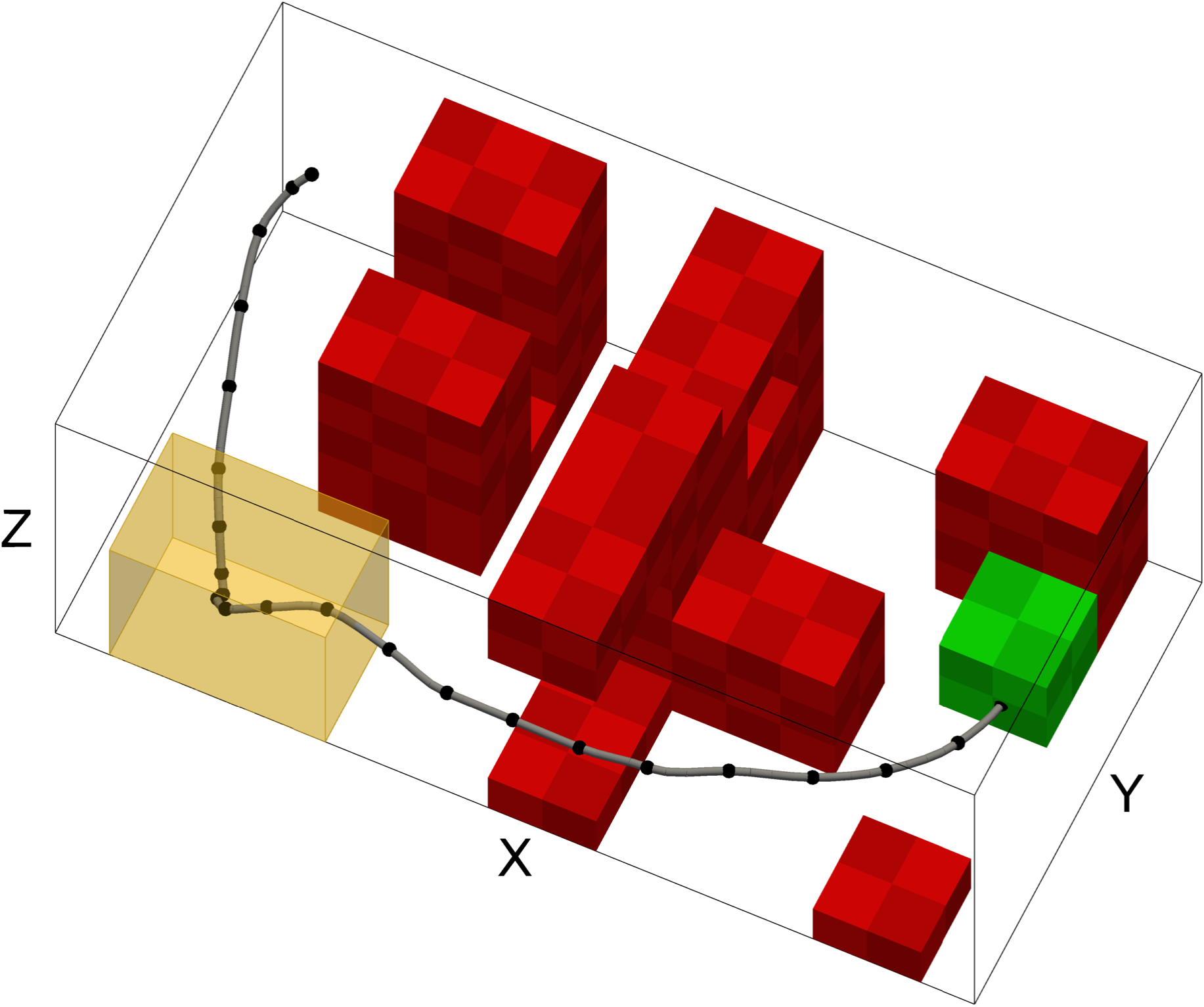}
\end{minipage}
\hfill
\begin{minipage}{0.23\textwidth}
    \centering
    \footnotesize\textbf{\,\,\,\,\,CartPole} (17 steps)\\
    \includegraphics[height=2.9cm]{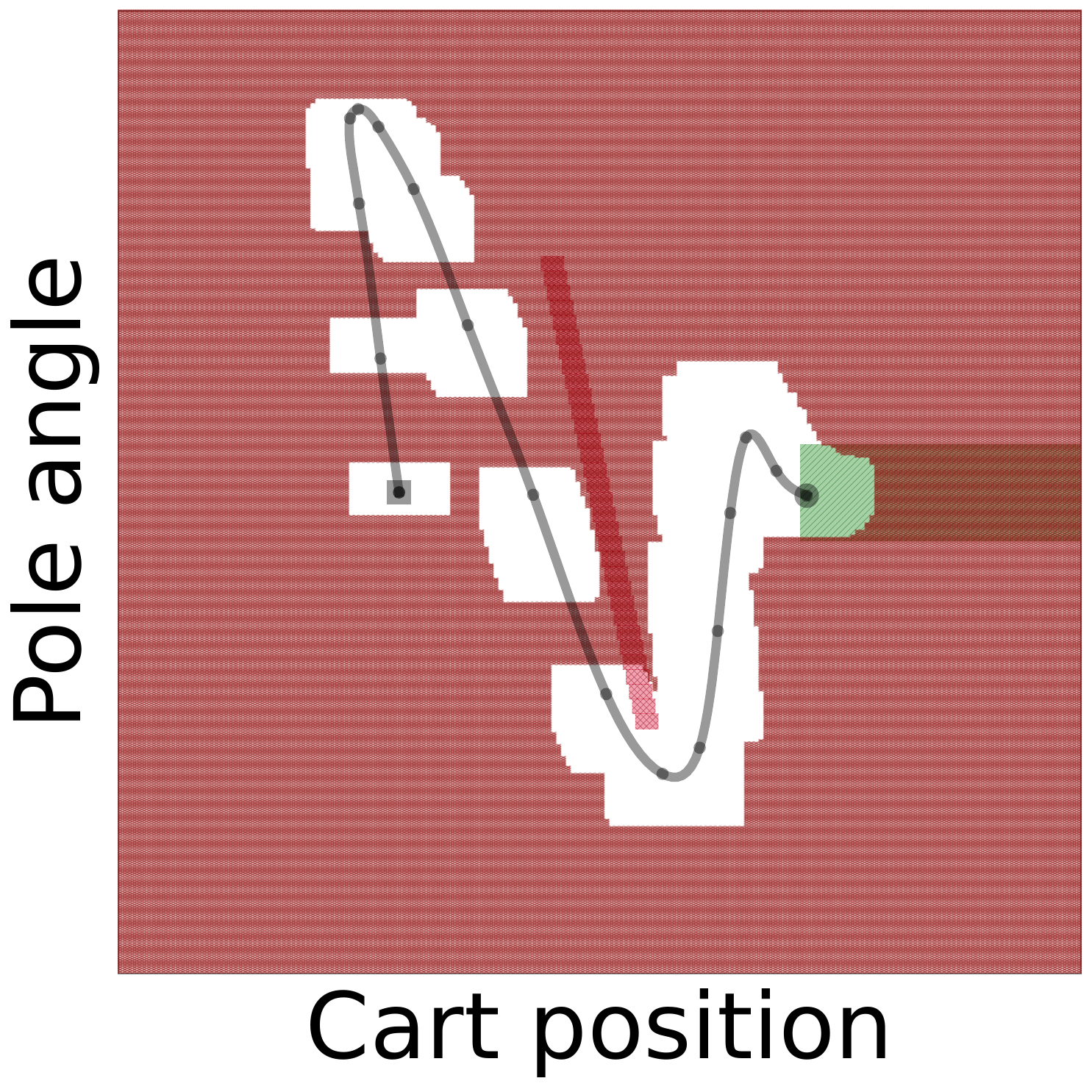}
\end{minipage}
\hfill
\begin{minipage}{0.23\textwidth}
    \centering
    \footnotesize\textbf{\,\,\,\,\,Dubins4D} (47 steps)\\
    \includegraphics[height=2.9cm]{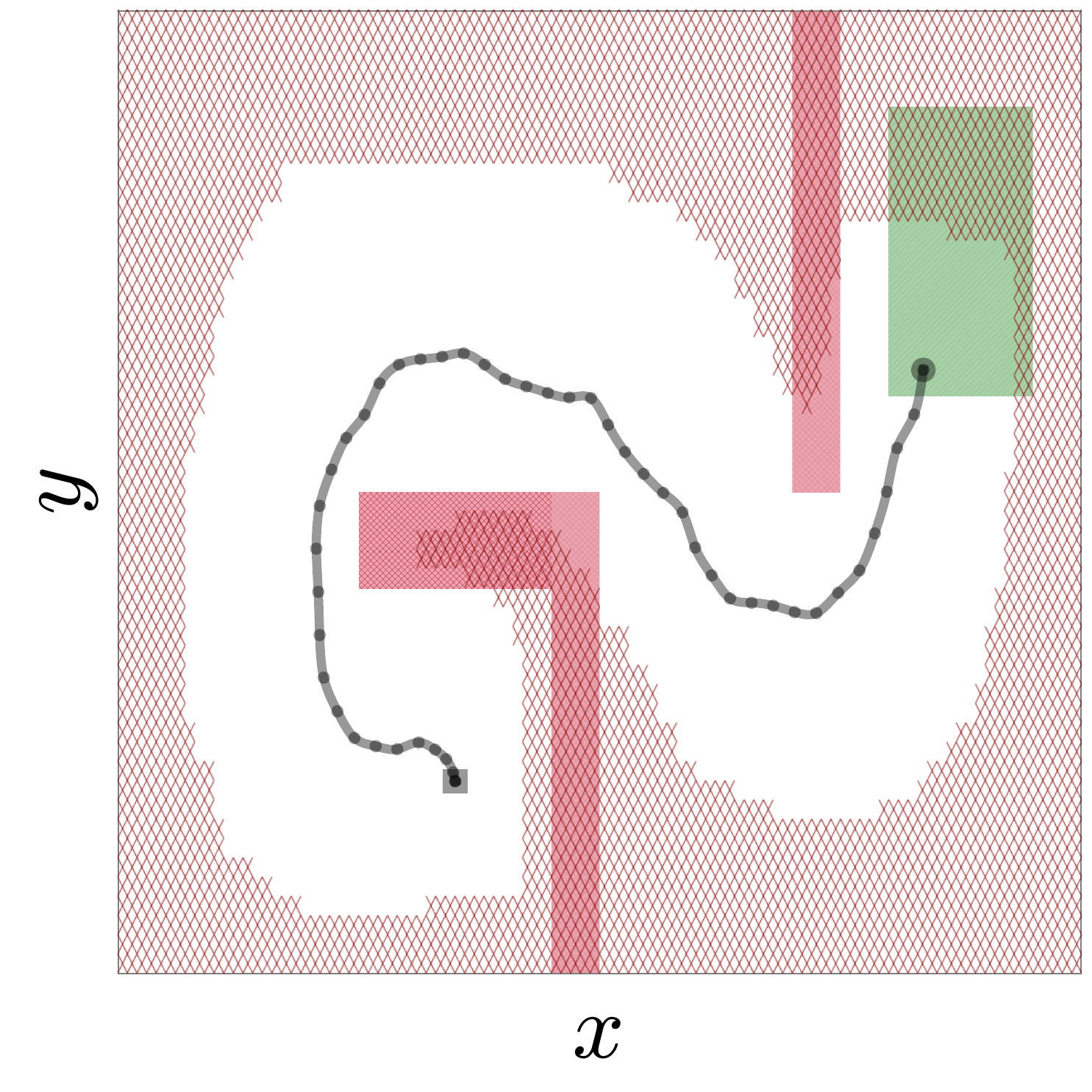}
\end{minipage}
\hfill
\begin{minipage}{0.23\textwidth}
    \centering
    \footnotesize\textbf{\,\,\,\,\,Crossroads} (12 steps)\\
    \includegraphics[height=2.9cm]{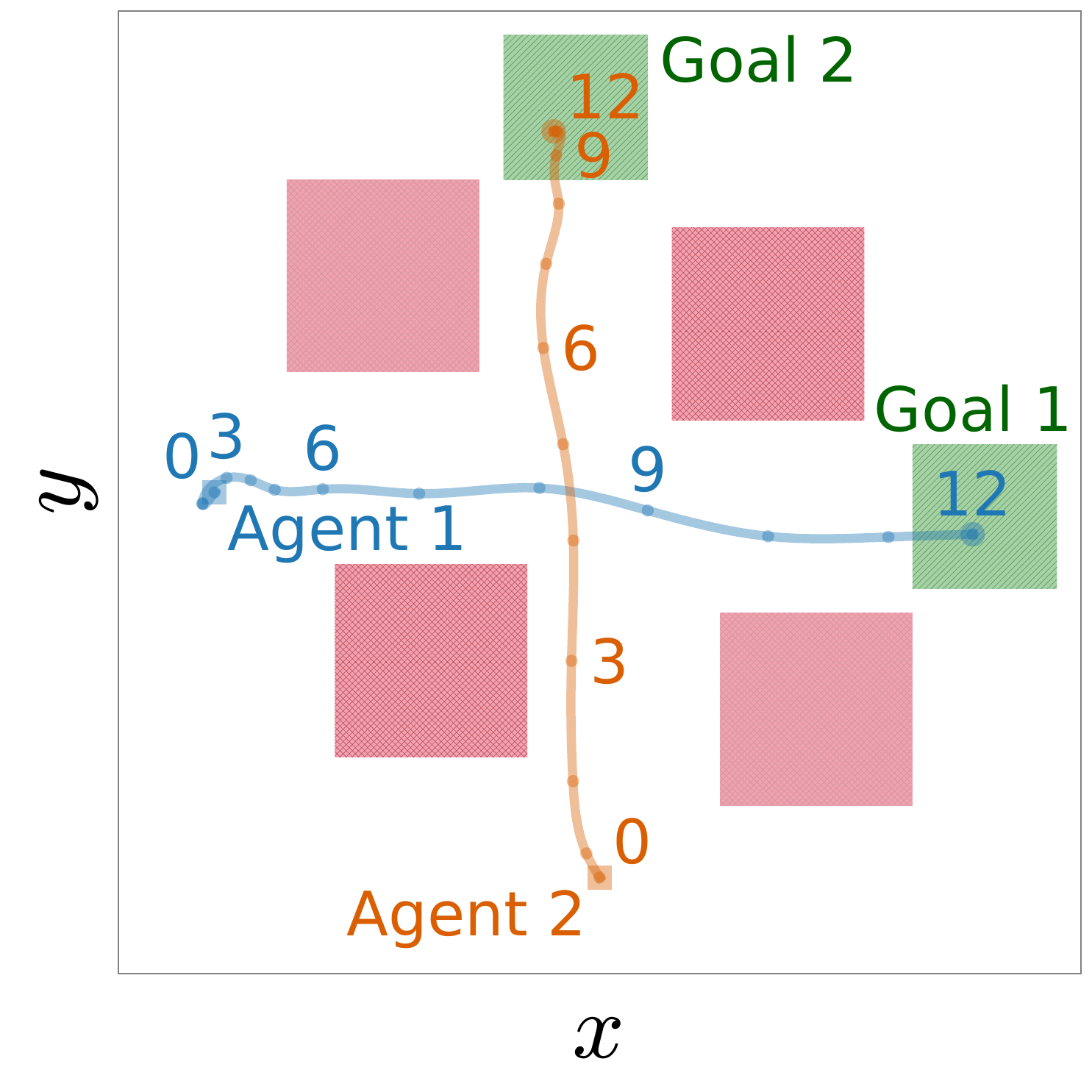}
\end{minipage}

\caption{Simulations under the synthesized control policies and number of steps to reach the goal.}
\label{fig:trajectories}
\end{figure}

Furthermore, \cref{fig:trajectories} shows simulations of several benchmarks under the synthesized policies.
For some benchmarks, such as Dubins4D, reaching the target can require many time steps, in which case discretizations must be fine-grained to obtain precise abstractions.
Such fine-grained discretizations are infeasible with dense abstractions, whereas our learning-guided abstractions remain tractable.
In \cref{app:experiments_results} we confirm experimentally that using a coarser dense abstraction with the same number of state-action pairs as our sparse abstraction indeed fails to achieve tight reach-avoid guarantees.

\textbf{Q2: Abstraction improvement loop \enskip}
To evaluate the role of the state-inflation $\beta$ and number of enabled actions per state $\kappa$ in the abstraction improvement loop, we run the Dubins3D and Quadcopter4D benchmarks for a range of $\beta$ and $\kappa$, reporting results in \cref{tab:ablation_stacked} in \cref{app:experiments_results}.
As expected by the monotonicity result in \cref{thm:sparse-monotonicity}, the reach-avoid probabilities increase monotonically with $\beta$ and~$\kappa$.
Furthermore, using values of $\beta$ and $\kappa$ that are too low yields a vacuous reach-avoid probability, whereas increasing these values beyond a certain level yields only marginal improvements.

\begin{table}[t]

\setlength{\tabcolsep}{5.5pt}
\renewcommand{\arraystretch}{0.8}
\setlength{\aboverulesep}{0.3ex} %
\setlength{\belowrulesep}{0.4ex} %

\centering
\caption{Total runtimes and reach-avoid probabilities of our approach vs. neural certificate synthesis.}
\label{tab:neural_certificates}

\resizebox{\textwidth}{!}{%

\begin{tabular}{
    lll
    S[table-format=2.1(1), separate-uncertainty=true, table-number-alignment=right, retain-zero-uncertainty=true]
    r
    S[table-format=3.0(3), separate-uncertainty=true, table-number-alignment=right]
    r
}
\toprule
\multirow{2}{*}{\textbf{Benchmark}}
& \multirow{2}{*}{$d$}
& \multirow{2}{*}{$m$}
& \multicolumn{2}{c}{\textbf{Ours (PPO)}}
& \multicolumn{2}{c}{\textbf{Certificates}~\citep{DBLP:conf/cav/BadingsKJJ25}} \\
\cmidrule(lr){4-5} \cmidrule(lr){6-7}
& & &
{\text{Runtime $\pm$ st.dev. (s)}}
& Bound $\min_{s_0 \in \widehat\AbsF(\X_0)} \satprob^\star_{s_0}$
& {\text{Runtime $\pm$ st.dev. (s)}}
& Certified threshold $\rho$ \\
\midrule
\textbf{CollisionAvoidance} & 2 & 2 &  4.2(0) & $0.999$ & 94(5)    & $0.990$ \\
\textbf{TripleIntegrator}   & 3 & 1 &  7.7(3) & $0.996$ & 630(114) & $0.990$ \\
\textbf{PlanarRobot}        & 3 & 2 & 14.3(1) & $0.994$ & 341(58)  & $0.990$ \\
\textbf{Drone4D}            & 4 & 2 & 10.3(1) & $0.999$ & 765(276) & $0.990$ \\
\bottomrule
\end{tabular}%
}

\end{table}

\textbf{Q3: Comparison to neural certificates \enskip}
We benchmark against the state-of-the-art neural certificate method in~\citet{DBLP:conf/cav/BadingsKJJ25} on their four hardest benchmarks, which jointly trains a neural policy and a neural certificate to solve \cref{problem:synthesis} for a fixed threshold (we compare against $\threshold = 0.99$) and a set of initial states $\X_0 \subseteq \X$ (defined in \cref{app:benchmark_neural_certificates}).
To construct the tube for our method, we thus sample the initial rollout states $\x_0 \in \X_0$ uniformly from $\X_0$.
Since the implementation from~\cite{DBLP:conf/cav/BadingsKJJ25} requires CUDA and is thus incompatible with our setup, we use their reported results on a (more powerful) workstation (AMD Ryzen Threadripper Pro 5965WX, \SI{512}{\giga\byte} RAM, NVIDIA RTX 4090).
We report the average runtimes and the minimum bound on the reach-avoid probability over all initial states $s_0 \in \smash{\widehat\AbsF}(\X_0)$ and all 5 seeds in \cref{tab:neural_certificates}.
The results show that our approach reaches the $\threshold = 0.99$ threshold with wall-clock times $22$--$82\times$ lower than the neural certificate method from \cite{DBLP:conf/cav/BadingsKJJ25}, despite our approach running on a substantially less powerful machine.

\begin{figure}[t!]
\centering

\begin{minipage}[b]{0.25\textwidth}
    \footnotesize\hspace{0.9cm}\textbf{Quadcopter4D}\\[-0.0cm]
    \input{figures/results/Q4/Quadcopter2D_x0set_bound_invlog}
\end{minipage}
\hfill
\begin{minipage}[b]{0.242\textwidth}
    \centering
    \input{figures/results/Q4/Quadcopter2D_x0set_runtime}
\end{minipage}
\hfill
\begin{minipage}[b]{0.242\textwidth}
    \centering
    \input{figures/results/Q4/Quadcopter2D_x0set_states_log}
\end{minipage}
\hfill
\raisebox{-0.65cm}{\begin{minipage}[b]{0.245\textwidth}
    \centering
    \includegraphics[height=2.73cm]{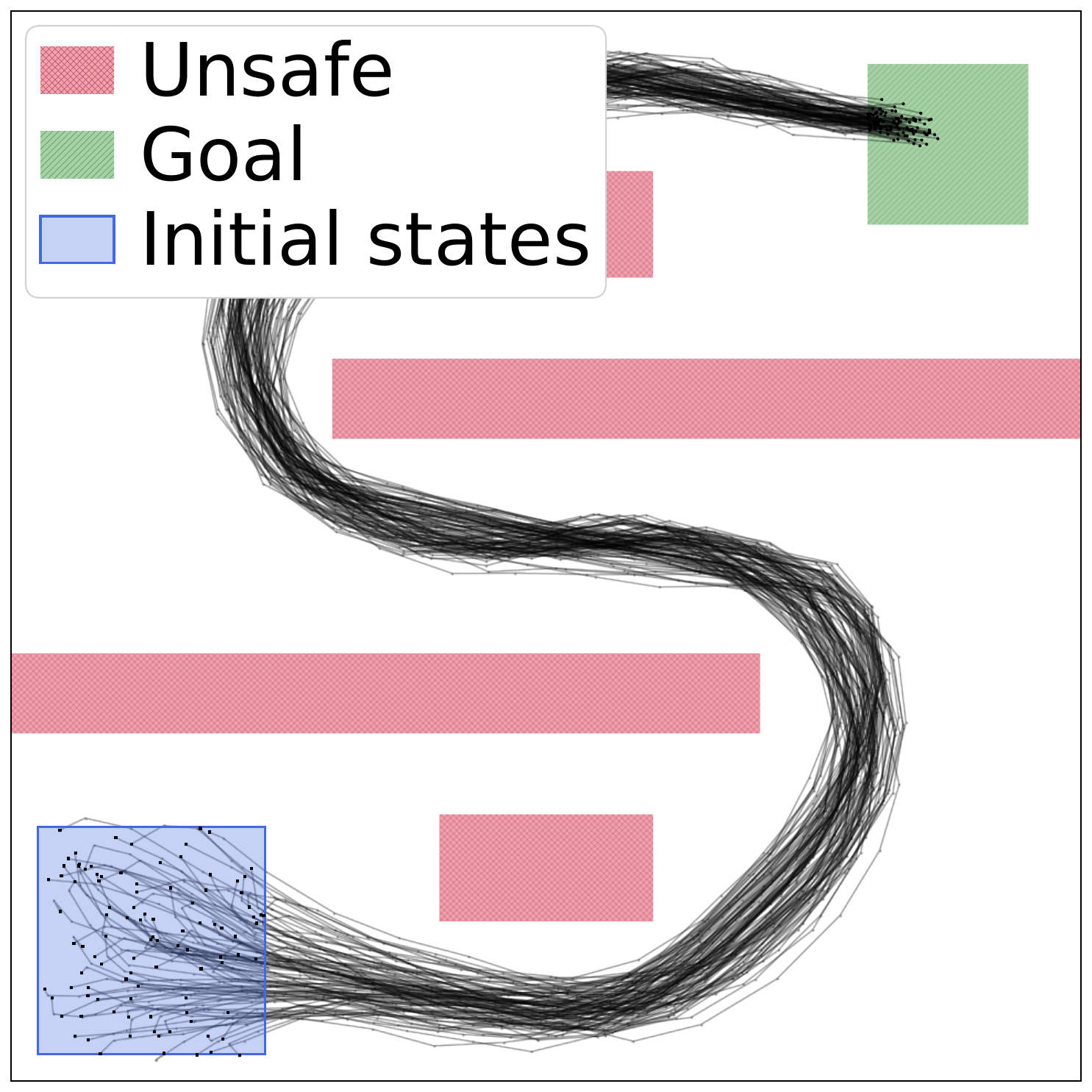}\\[0.0cm]
    \footnotesize{Rollouts (PPO, $w=8.5$)}
\end{minipage}}
\begin{minipage}[b]{0.25\textwidth}
    \vspace{0.05cm}
    \footnotesize\hspace{0.9cm}\textbf{Dubins4D}\\[-0.0cm]
    \input{figures/results/Q4/Dubins4D_x0set_bound_invlog}
\end{minipage}
\hfill
\begin{minipage}[b]{0.242\textwidth}
    \centering
    \input{figures/results/Q4/Dubins4D_x0set_runtime}
\end{minipage}
\hfill
\begin{minipage}[b]{0.242\textwidth}
    \centering
    \input{figures/results/Q4/Dubins4D_x0set_states_log}
\end{minipage}
\hfill
\raisebox{-0.65cm}{\begin{minipage}[b]{0.245\textwidth}
    \centering
    \includegraphics[height=2.73cm]{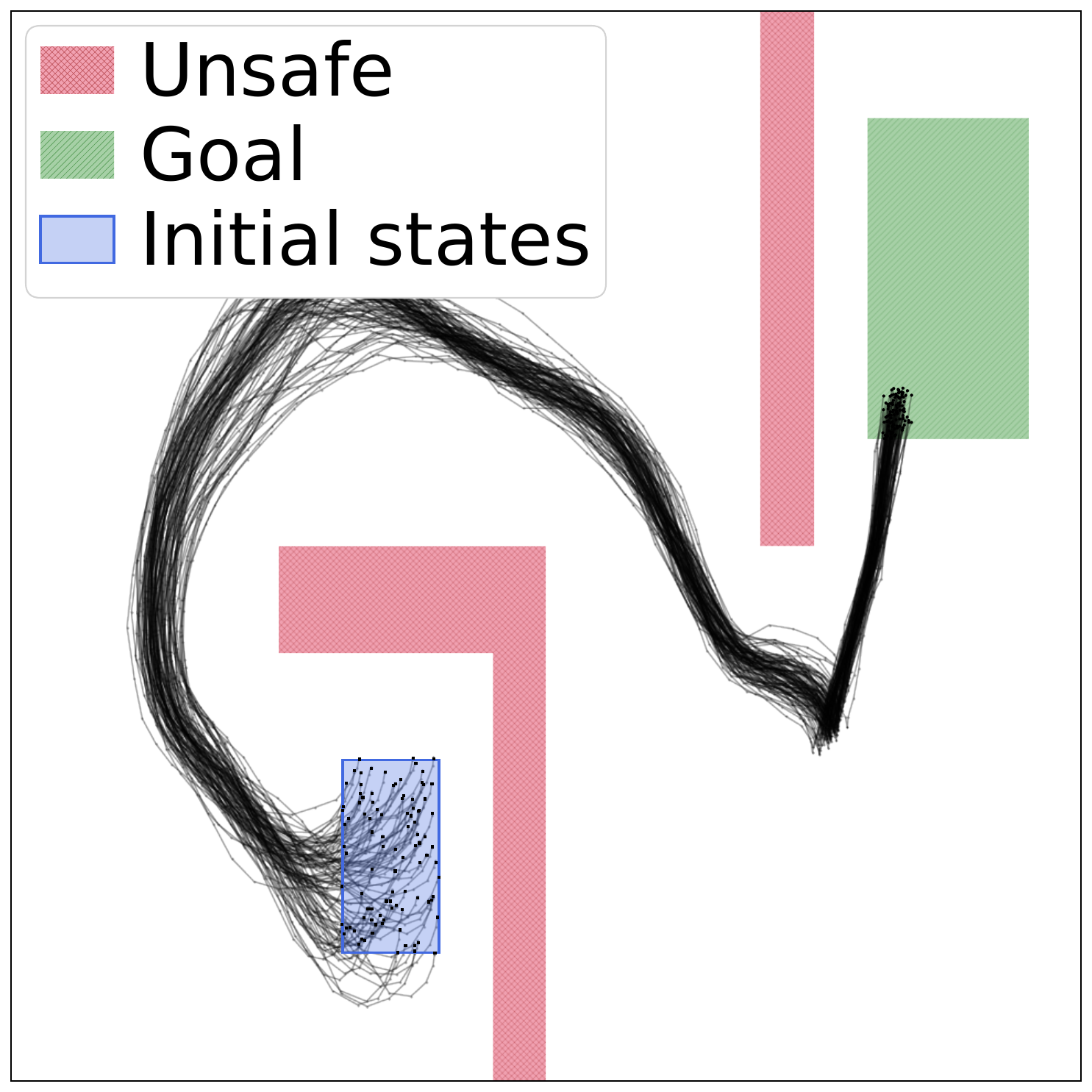}\\[0.0cm]
    \footnotesize{Rollouts (SAC, $w=1.8$)}
\end{minipage}}%
\caption{Results for Q4 with different sizes of $\X_0$ (the reach-avoid probability and abstract states panels use logarithmic y-axes). Markers show median values and shaded areas the min/max over 5 seeds. The right panels show RL rollouts with $\x_0$ sampled uniformly from the larger $\X_0$ (blue box).}
\label{fig:Q4}
\end{figure}

\textbf{Q4: Size of initial state set \enskip}
The reach-avoid probabilities in \cref{tab:main_results} hold for all states in the partition cell containing the singleton initial state $\X_0 = \{\x_0\}$, which is often small.
We therefore evaluate Quadcopter4D and Dubins4D with larger sets $\X_0(w)$ of width $w$ in the position coordinates, and fixed in the other dimensions (see \cref{app:experiments_Q4} for details).
The results in \cref{fig:Q4} confirm that the benefits of learning-guided abstractions are largely retained.
The left panels show the minimum reach-avoid probability $\min_{s_0 \in \widehat\AbsF(\X_0(w))} \satprob^\star_{s_0}$, which holds for all $\x_0 \in \X_0(w)$ by \cref{cor:synthesis-sparse}.
For Quadcopter4D, the median probabilities for our approach stay close to the dense baseline, while runtimes stay lower and abstractions have $4.3$--$6.4\times$ fewer states.
The drop at $w = 9.5$ also occurs for the baseline and thus stems from bad initial states in $\X_0$ itself (and not our learning-guided approach).
For Dubins4D, the probabilities degrade faster as $\X_0$ grows (mainly for PPO), but since the baseline runs out of memory, we cannot separate the effect of our sparse abstraction from that of inherently harder initial states.
A larger $\X_0$ also increases differences between seeds, because the RL rollouts vary more.
The RL rollouts (right panels in \cref{fig:Q4}) show that trajectories from different initial states quickly converge to a narrow tube, even though the reward function does not encourage this.

\textbf{Discussion \enskip}
In summary, our experiments show the scalability benefits of learning-guided abstractions, enabling policy synthesis in more complex, higher-dimensional problems.
These benefits are retained for moderately sized initial state sets $\X_0$ but naturally diminish as $\X_0$ grows, since the abstraction must cover all of $\X_0$ to obtain a nonzero bound on the reach-avoid probability.
Thus, learning-guided abstractions are particularly beneficial for problems with targeted initial state sets, whereas dense abstractions can be better if $\X_0$ covers a very large portion of the state space.
Moreover, we kept our RL reward function (see~\cref{tab:hyperparameters}) deliberately simple, and integrating RL training more tightly with the abstraction (e.g., rewarding a narrow tube) may further improve performance.

\section{Conclusion}
We presented a novel learning-guided abstraction framework for synthesizing certified control policies in continuous-state and -action MDPs.
Rather than discretizing the entire state-action space, we~use an untrusted RL policy to restrict the abstraction to a small, relevant region, while retaining soundness regardless of the quality of the guiding RL policy.
We focus our approach on reach-avoid~specifications and represent abstractions as set-valued MDPs (SMDPs).
Our experiments show that learning-guided abstractions have up to three orders of magnitude fewer state-action pairs than conventional SMDP abstractions and outperform a state-of-the-art neural certificate approach~\citep{DBLP:conf/cav/BadingsKJJ25}.

In the future, we will generalize our approach to richer specifications expressed in linear temporal logic, by learning RL policies with logically constrained RL~\citep{DBLP:journals/corr/abs-1801-08099} or using reward machines~\citep{DBLP:journals/jair/IcarteKVM22}.
Moreover, we plan to account for abstraction errors already when learning the RL policy to better align the behavior of the RL policy with the dynamics of the SMDP abstraction.
Finally, we aim to replace our fixed tube extraction parameters ($\beta$ and $\kappa$) with an adaptive scheme to avoid unnecessarily wide tubes and further reduce the size of the sparse abstractions.

\newpage
\subsection*{AI use statement}

In this work, we used generative AI tools to interpret results, implement methods, and assist in the writing of proofs.
We have not used generative AI tools to
generate synthetic data sets,
help develop theoretical models or conceptual frameworks,
formulate mathematical claims,
provide critical ingredients for proving mathematical claims,
propose or refine hypotheses,
design or provide feedback on research methodology or experiments,
assist with translation,
clean and reformat datasets, and
support qualitative and thematic data analysis.
Additionally, we used generative AI tools for generating feedback on a draft of our paper.

We have reviewed all AI-assisted work.
For example, we used AI to implement methods only on small parts and functionalities, while the main backbone of our implementation is not implemented with AI, and we carefully checked and tested the AI-assisted code.
For assisting in the writing of proofs, we only used AI to double-check whether our proofs were consistent.
Finally, for interpreting results, we only used AI to write a script that extracts results from individual output files per instance into the main results table for the paper.
We take responsibility for the final content of this work, including text, claims, or artifacts produced with the aid of generative AI.

\subsection*{Reproducibility statement}
All code necessary to reproduce our experiments is provided in the supplementary material.
In addition, the full details on all benchmarks (including the dynamics and reach-avoid specifications) and the hyperparameters are reported in \cref{app:experiments}.

\subsubsection*{Acknowledgments}
This research is funded by the EPSRC grant EP/Y028872/1, Mathematical Foundations of Intelligence: An ``Erlangen Programme'' for AI, by the DFG grant 389792660 as part of TRR 248 – CPEC, and by the Emmy Noether Grant SCHM 3541/1-1. 
Thom Badings is supported by the RWTH ``Port to Europe'' Postdoc Programme, as part of the Excellence Initiative of the German Research Foundation DFG.
The research of Sadegh Soudjani is supported by the following grants: EIC 101070802, ERC 101089047, and EIC 101306368.

\bibliography{references}
\bibliographystyle{iclr2026_conference}

\newpage
\appendix
\crefalias{section}{appendix}
\crefalias{subsection}{appendix}
\crefalias{subsubsection}{appendix}

\section{Notation and Measurability Assumptions}
\label{app:measurability}

For a space $E$, we write $\mathcal{B}_E$ for the Borel $\sigma$-algebra generated by its open sets.
For finite $E$, we use the discrete $\sigma$-algebra $2^E$ (the power set), and $\distr{E}$ denotes the set of probability distributions on $E$.
We write $\mathbf{1}_B$ for the indicator function of a set $B$.

We require the continuous state space $\X$, action space $\U$, and noise space $\Noise$ of any DTSS to be Borel subsets of their ambient Euclidean spaces, and $\X_0$, $\XTarget$, and $\XUnsafe$ to be Borel subsets of $\X$.
The dynamics $f$, every policy component $\policy_t\colon\X\to\U$, and every abstraction function $\AbsF\colon\X\to\S$ are assumed Borel measurable.
The state and noise partitions in \cref{sec:abstraction_procedure} consist of Borel cells. 
Hence, the resulting abstraction function and refined policies in \cref{def:refined_policy} are measurable.

\section{Robust Policy Synthesis for SMDPs}
\label{app:SMDP_DP}

Initialize $V_0(s)=\mathbf{1}_{\STarget\setminus\SUnsafe}(s)$ and, for all $t \in \N$, define the Bellman update 
\[
    V_t(s)
    =
    \max_{a\in\A(s)}Q_t(s,a),
\]
where the robust state-action value $Q_t(s,a)$ is defined as
\[
    Q_t(s,a)
    \coloneqq
    \mathbf{1}_{\STarget \setminus \SUnsafe}(s)
    +
    \mathbf{1}_{\S\setminus(\STarget\cup\SUnsafe)}(s) \cdot
    \sum_{S'\in 2^\S\setminus\{\emptyset\}}
    \transfun(s,a)(S')
    \min_{s'\in S'}V_{t-1}(s').
\]
Thus, $Q_t(s,a)$ equals $1$ on safe target states and $0$ on unsafe states, independently of $a$.
On all other states, $Q_t(s,a)$ is the expected value according to $V_{t-1}$ under the worst-case selection of the successor states by the adversary.
For $\horizon < \infty$, the value $V_\horizon(s)$ is the optimal robust probability of satisfying the reach-avoid specification from $s$ within $\horizon$ transitions, i.e.,
\[
    V_\horizon(s) = \max_{\policyFin}
    \satprob^{\policyFin}_{s}(\STarget,\SUnsafe,\horizon).
\]
An optimal Markov policy $\policyFin^\star=(\policyFin_0^\star,\ldots,\policyFin_{\horizon-1}^\star)$ that attains this maximum is given by
$\policyFin^{\star}_t(s) \in \argmax_{a\in\A(s)}Q_{\horizon-t}(s,a)$ for all $s \in \S$ and $t=0,\ldots,\horizon-1$.
Moreover, for the unbounded horizon $\horizon = \infty$, the value functions $(V_t)_{t \in \Nzero}$ and $(Q_t)_{t \in \N}$ converge to the least fixed points
\[
    V_\infty(s)
    \coloneqq
    \lim_{t\to\infty}V_t(s)
    =
    \max_{\policyFin}
    \satprob^{\policyFin}_{s}(\STarget,\SUnsafe,\infty),
    \qquad\text{and}\qquad
    Q_\infty(s,a)
    \coloneqq
    \lim_{t\to\infty}Q_t(s,a).
\]
An optimal stationary policy $\policyFin^\star$ exists and, if the maximizing action is unique in every non-terminal state, is given by $\policyFin^\star(s) \in \argmax_{a\in\A(s)} Q_\infty(s,a)$ for all $s \in \S$.\footnote{If this maximum is attained by multiple actions, arbitrary tie-breaking need not yield an optimal policy. In such a case, we additionally need to ensure progress towards the goal, e.g., through an appropriate strategy-extraction procedure for stochastic reachability games; see~\cite{DBLP:journals/jcss/ChatterjeeH12} for further details.}

\paragraph{Upper bounds and stopping criterion}
For $\horizon = \infty$, the values $V_t$ approach $V_\infty$ from below, but $V_t$ alone does not reveal how far it still is from $V_\infty$.
We therefore also iterate from above.
Initialize $\overline{V}_0(s) = \mathbf{1}_{\S \setminus \SUnsafe}(s)$, i.e., $1$ on all states except the unsafe ones, and define, for all $t \in \N$,
\[
\overline{V}_t(s) = \max_{a\in\A(s)} \overline{Q}_t(s,a),
\]
where $\overline{Q}_t(s,a)$ is defined as $Q_t(s,a)$ with $V_{t-1}$ replaced by $\overline{V}_{t-1}$.
The Bellman update is monotone, and $V_\infty$ is a fixed point of it.
Since $V_0 \leq V_\infty \leq \overline{V}_0$, induction over $t$ yields
\[
    V_t(s) \leq V_\infty(s) \leq \overline{V}_t(s)
    \qquad \text{for all } s \in \S \text{ and } t \in \Nzero,
\]
where $V_t$ is non-decreasing and $\overline{V}_t$ is non-increasing in $t$.
Since the reach-avoid probability for a set of initial states is the minimum over these states, $\min_{s_0 \in \S_0} V_t(s_0)$ and $\min_{s_0 \in \S_0} \overline{V}_t(s_0)$ are lower and upper bounds on $\min_{s_0 \in \S_0} V_\infty(s_0)$.
We stop at the first $t$ for which the gap satisfies
\[
    \min_{s_0 \in \S_0} \overline{V}_t(s_0) - \min_{s_0 \in \S_0} V_t(s_0) < \varepsilon
\]
for a given tolerance $\varepsilon > 0$, and report the lower bound $\min_{s_0 \in \S_0} V_t(s_0)$, which is then sound and at most $\varepsilon$ below the optimal value $\min_{s_0 \in \S_0} V_\infty(s_0)$.
The upper values $\overline{V}_t$ converge to the greatest fixed point of the Bellman update, which can exceed $V_\infty$ on states from which the system can remain among the non-terminal states forever (e.g., a state with an action that leads back to itself with probability one).
In that case, the gap need not fall below $\varepsilon$, and we stop at an iteration or time limit instead; the reported lower bound is then still sound, but possibly loose.

\paragraph{Robust policy iteration}
In our implementation, we compute both bounds with robust policy iteration (RPI), which alternates between policy improvement and policy evaluation.
Policy improvement applies the Bellman update above to both $V_t$ and $\overline{V}_t$ and selects the actions $\policyFin(s) \in \argmax_{a\in\A(s)} Q_t(s,a)$; policy evaluation then applies the update for this fixed policy (without the maximum over actions) to the lower bound $V_t$ only, which keeps it non-decreasing and below $V_\infty$.
Importantly, policy evaluation leaves $\overline{V}_t$ unchanged, since evaluating a suboptimal policy could take $\overline{V}_t$ below $V_\infty$; thus, $\overline{V}_t$ follows value iteration from above.
Updating the values in place preserves both bounds by monotonicity, and we check the gap after every improvement step.

\section{Reachability Computations Using Interval Bound Propagation}
\label{app:IBP}

A key step in constructing the SMDP abstraction is to compute the set of possible abstract successor states in \cref{eq:successors}.
Specifically, recall that for every SMDP state $s \in \S$, action $a \in \A(s)$, and noise element $j \in \J \setminus \{ j_\out \}$, this set is defined as 
\[
    \Succ_{s,a}(j)
    \supseteq
    \left\{
        \AbsF\left(
            \dynamics(\x, \control_a, \noise)
        \right)
        \mid \x \in \cell_s ,\ \noise \in W_j
    \right\}.
\]
Similarly, for the sparse SMDP in \cref{sec:sparse-smdp}, we compute
\[
    \widehat\Succ_{s,a}(j)
    \coloneqq
    \bigl\{R_{\mathrm{act}}(q) : q\in\Succ_{s,a}(j)\bigr\}.
\]
In both cases, we thus need to compute the \emph{forward reachable set} 
$\{ \dynamics(\x, \control_a, \noise) \mid \x \in \cell_s ,\ \noise \in W_j \}$ or, more compactly, $\dynamics(\cell_s, \control_a, W_j)$.
Computing this reachable set is computationally expensive for general nonlinear dynamics~\citep{DBLP:journals/arcras/AlthoffFG21}.
Nevertheless, observe that soundness is preserved for any (preferably tight) \emph{overapproximation} of the reachable sets.
As such, we use \emph{interval bound propagation} (IBP) to overapproximate the sets $\dynamics(\cell_s, \control_a, W_j)$.
IBP is a computationally cheap method to propagate `\emph{boxes}' through nonlinear functions, and has been used for the verification of neural networks~\citep{gowal2018effectiveness}.
We apply IBP to the nonlinear dynamics $\dynamics$ in the same way as described in~\cite{gowal2018effectiveness}; thus, we omit further details and refer the reader to that paper.

\section{Proof of \cref{thm:soundness}}
\label{app:soundness-proof}

We prove \cref{thm:soundness} by giving sufficient conditions for an SMDP to preserve reach-avoid lower bounds (\cref{thm:generic_soundness}), and then checking these conditions for the construction in \cref{sec:abstraction_procedure} (\cref{lemma:abstraction_correctness}).

Throughout this section, we use the measurability assumptions in \cref{app:measurability}.
Moreover, let $\dtss=\DTSS$ be a DTSS with specification $\tuple{\X_0,\XTarget,\XUnsafe,\horizon}$, and let $\smdp=\SMDP$ be an SMDP with specification $\tuple{\S_0,\STarget,\SUnsafe,\horizon}$.
We also define:
\begin{enumerate}[leftmargin=*, itemsep=0pt, topsep=0pt]
    \item A measurable abstraction function $\AbsF\colon\X\to\S$ that defines cells $\cell_s\coloneqq\AbsF^{-1}(\{s\})$.
    \item An interface function $\interface\colon\S\times\A\to\U$ that assigns a concrete action $\interface(s,a) = \control_a$ to each enabled abstract state-action pair.
\end{enumerate}
For any abstract Markov policy $\policyFin$, we use the policy refinement from \cref{def:refined_policy}, i.e., $\policy_t(\x)= \control_a = \interface(\AbsF(\x),\policyFin_t(\AbsF(\x)))$, which defines a measurable Markov policy for any such $\AbsF$ and $\interface$.

Furthermore, for brevity, we equivalently write the dynamics of the DTSS as a stochastic transition kernel $\mathbf{t} \colon \mathcal{B}_{\X} \times \X \times \U \to [0,1]$ which, for every state-action pair $(\state,\control) \in \X \times \U$ and every Borel set $B \in \mathcal{B}_{\X}$, is defined as the probability of reaching $B$ from $(\state, \control) $, i.e.,
\[
\mathbf{t}(B \mid \state,\control)
\coloneqq
\noisedist
(
    \{
        \noise \in \Noise
        \mid
        \dynamics(\state,\control,\noise) \in B
    \}
).
\]

As the first step of the proof, we define a general notion of soundness for the SMDP abstraction.

\begin{definition}[Sound abstraction]
    \label{def:sound_abstraction}
    The SMDP $\smdp$, equipped with specification $\tuple{\S_0,\STarget,\SUnsafe,\horizon}$, is a \emph{sound abstraction} of $\dtss$ with specification $\tuple{\X_0,\XTarget,\XUnsafe,\horizon}$ via the functions $\AbsF$ and $\interface$ if:
    \begin{enumerate}[label=(\roman*), leftmargin=*, itemsep=0pt, topsep=0pt]
        \item \textbf{Initial states are represented:} $\AbsF(\X_0)\subseteq\S_0$.
        \item \textbf{Target and unsafe sets are conservative:}
        $\AbsF^{-1}(\STarget)\subseteq\XTarget$ and
        $\XUnsafe\subseteq\AbsF^{-1}(\SUnsafe)$.
        \item \textbf{One-step values are conservative:} for every $s\in\S$, $a\in\A(s)$, $\x\in\cell_s$, and $v\colon\S\to[0,1]$,
        \begin{equation}
            \label{eq:one-step-soundness}
            \sum_{S'\in2^\S\setminus\{\emptyset\}}
            \transfun(s,a)(S')\min_{q\in S'}v(q)
            \;\leq\;
            \sum_{q\in\S}\mathbf{t}(\cell_q\mid\x,\interface(s,a))v(q).
        \end{equation}
    \end{enumerate}
\end{definition}

Condition~(iii) compares the worst-case expected continuation value in the SMDP with the expected value after the corresponding concrete transition.
It does not require the abstracted concrete process to be Markov, or its transition distribution to be induced by a single deterministic abstract adversary.

\begin{theorem}[Reach-avoid soundness]
    \label{thm:generic_soundness}
    Let $\smdp = \SMDP$ with specification $\tuple{\S_0,\STarget,\SUnsafe,\horizon}$ be a sound abstraction of $\dtss = \DTSS$ with specification $\tuple{\X_0,\XTarget,\XUnsafe,\horizon}$, defined via the functions $\AbsF$ and $\interface$.
    For every abstract Markov policy $\policyFin$ and its refinement $\policy$,
    \begin{equation}
        \label{eq:generic-soundness}
        \satprob^{\policy}_{\x_0}(\XTarget,\XUnsafe,\horizon)
        \;\geq\;
        \satprob^{\policyFin}_{\AbsF(\x_0)}(\STarget,\SUnsafe,\horizon)
        \qquad\text{for all }\x_0 \in \X.
    \end{equation}
\end{theorem}

\begin{proof}
    Throughout the proof, fix any abstract Markov policy $\policyFin = (\policyFin_0, \policyFin_1, \ldots)$ and its refinement $\policy = (\policy_0, \policy_1, \ldots)$.
    We first prove the finite-horizon case and then extend to unbounded horizons.

    \textit{Finite horizons.}
    Let $\horizon<\infty$.
    The reach-avoid probabilities on both models can be computed via dynamic programming on the value functions $\underline V_t \colon \S \to [0,1]$ and $\overline V_t \colon \X \to [0,1]$ for $t = \horizon-1,\ldots,0$.
    Initialize these value functions as
    \[
        \underline V_\horizon(s)
        = \mathbf{1}_{\STarget\setminus\SUnsafe}(s),
        \qquad
        \overline V_\horizon(\x)
        = \mathbf{1}_{\XTarget\setminus\XUnsafe}(\x).
    \]
    For all subsequent time steps $t=\horizon-1,\ldots,0$, the values on all states are defined as
    \begin{align*}
        \underline V_t(s)
        &=
        \mathbf{1}_{\STarget\setminus\SUnsafe}(s)
        +
        \mathbf{1}_{\S\setminus(\STarget\cup\SUnsafe)}(s)
        \sum_{S'\in2^\S\setminus\{\emptyset\}}
        \transfun(s,\policyFin_t(s))(S') \cdot
        \min_{q\in S'}\underline V_{t+1}(q),
        \\
        \overline V_t(\x)
        &=
        \mathbf{1}_{\XTarget\setminus\XUnsafe}(\x)
        +
        \mathbf{1}_{\X\setminus(\XTarget\cup\XUnsafe)}(\x)
        \int_{\X}\overline V_{t+1}(\x') \cdot
        \mathbf{t}(d\x'\mid\x,\policy_t(\x)).
    \end{align*}
    The abstract minima are attained because every successor set is finite and nonempty.
    Selecting a minimizing successor for each time, state, action, and sampled set gives a Markov adversary attaining these values.
    Thus, 
    \[
        \overline V_0(\x) = \satprob^{\policy}_{\x}(\XTarget, \XUnsafe, \horizon),
        \qquad
        \text{and}
        \qquad
        \underline V_0(s) = \satprob^{\policyFin}_{s}(\STarget, \SUnsafe, \horizon).
    \]
    These recursions enforce avoidance up to and including the target-hitting time, as in \cref{eq:reachavoid_prob}.

    We prove by backward induction that
    \begin{equation}
        \label{eq:induction}
        \underline V_t(\AbsF(\x))
        \leq
        \overline V_t(\x)
        \qquad\text{for all }\x \in \X, \enskip t = \horizon, \ldots, 0.
    \end{equation}
    At $t=\horizon$, condition~(ii) implies
    $\AbsF(\x)\in\STarget\setminus\SUnsafe\Rightarrow\x\in\XTarget\setminus\XUnsafe$, proving the claim.

    Suppose the claim holds at time $t+1$, and write $s=\AbsF(\x)$ and $a=\policyFin_t(s)$ for any $\x \in \X$.
    If $s\in\SUnsafe$, then $\underline V_t(s) = 0 \leq \overline V_t(\x)$.
    If $s\in\STarget\setminus\SUnsafe$, condition~(ii) implies $\x\in\XTarget\setminus\XUnsafe$, and hence $\overline V_t(\x) = 1 \geq \underline V_t(s)$.
    For the remaining case $s\notin\STarget\cup\SUnsafe$, condition~(ii) implies $\x\notin\XUnsafe$.
    If $\x \in \XTarget$, then $\overline V_t(\x) = 1 \geq \underline V_t(s)$; otherwise, $\x \notin \XTarget$, and both states use the transition terms in the recursions above.
    Applying condition~(iii) with $v=\underline V_{t+1}$ gives
    \begin{align*}
        \underline V_t(s)
        =
        \sum_{S' \in 2^\S \setminus \{\emptyset\}} \!\!\!\!
        \transfun(s,a)(S')\min_{q \in S'}v(q)
        &\leq
        \,\sum_{q\in\S}
        \mathbf{t}(\cell_q\mid\x,\interface(s,a))
        \underline V_{t+1}(q)
        \\
        &=
        \int_{\X}
        \underline V_{t+1}(\AbsF(\x'))
        \mathbf{t}(d\x'\mid\x,\policy_t(\x))
        \\
        &\leq
        \int_{\X}
        \overline V_{t+1}(\x')
        \mathbf{t}(d\x'\mid\x,\policy_t(\x))
        =\overline V_t(\x),
    \end{align*}
    where the middle equality uses the definition of the refined policy, and the last inequality uses the induction hypothesis.
    Evaluating \cref{eq:induction} at $t=0$ proves \cref{eq:generic-soundness} for finite horizons.
    
    \textit{Unbounded horizons.}
    For $\horizon = \infty$, we must show convergence of the abstract worst-case values.
    Fixing $\policyFin$ but leaving the adversary unspecified induces a time-dependent MDP whose actions assign a successor $q \in S'$ to each possible set $S'$.
    Its action set is finite, and its deterministic Markov policies correspond to Markov adversaries in the SMDP.
    We define a reach-avoid objective on this induced MDP: we stop at the first visit to $\STarget \cup \SUnsafe$, with a cost of $1$ if this visit is to $\STarget \setminus \SUnsafe$ and zero otherwise; trajectories that never stop incur zero cost.
    The expected total cost then equals the reach-avoid probability.
    For such nonnegative-cost MDPs, it is shown by \citet[Cor.~9.17.1]{Bertsekas.Shreve78} that finite-horizon values converge and an optimal deterministic stationary policy exists.
    Including time in the state thus gives an optimal Markov adversary and
    \[
        \satprob^{\policyFin}_{s}(\STarget, \SUnsafe, \infty)
        = \lim_{n \to \infty} \satprob^{\policyFin}_{s}(\STarget, \SUnsafe, n).
    \]
    The concrete probabilities converge by continuity from below, so taking limits in the finite-horizon inequality proves \cref{eq:generic-soundness} for $\horizon = \infty$.
    Finally, condition~(i) ensures $\AbsF(\x_0) \in \S_0$ for every $\x_0 \in \X_0$.
    Thus, if the abstract policy's reach-avoid probability is at least $\threshold$ at every $s_0 \in \S_0$, its refinement solves \cref{problem:synthesis}, as in \cref{cor:synthesis}.
\end{proof}

We next prove that the abstraction procedure from \cref{sec:abstraction_procedure} indeed defines a sound abstraction, in the sense of \cref{def:sound_abstraction}.

\begin{lemma}
    \label{lemma:abstraction_correctness}
    Given a DTSS $\dtss=\DTSS$ and specification $\tuple{\X_0,\XTarget,\XUnsafe,\horizon}$, the procedure in \cref{sec:abstraction_procedure} constructs a sound abstraction $\smdp=\SMDP$ with specification $\tuple{\S_0,\STarget,\SUnsafe,\horizon}$.
    This remains true if each successor set $\Succ_{s,a}(j)$ is replaced in \cref{eq:dense-smdp-transition} by a nonempty superset in $\S$, in particular one obtained by a sound reachable-set overapproximation.
\end{lemma}

\begin{proof}
    The Borel state cells partition $\X$, so $\AbsF$ is measurable.
    The noise cells are Borel, disjoint, and cover $\Noise$, so their probabilities sum to $1$.
    Every successor set is nonempty, including the sets assigned to the noise remainder and any empty state remainder.
    Hence, grouping noise-cell probabilities as in \cref{eq:dense-smdp-transition} defines a probability distribution over nonempty successor sets for every state-action pair.

    The initial states are defined as $\S_0 \coloneqq \AbsF(\X_0)$, directly satisfying condition~(i).

    The target states are defined as $\STarget \coloneqq \{s \in \S : \cell_s \subseteq \XTarget\}$, so indeed $\AbsF^{-1}(\STarget) \subseteq \XTarget$.
    The unsafe states are defined as $\SUnsafe \coloneqq \AbsF(\XUnsafe) \cup \{ s_\out \}$, so indeed $\XUnsafe \subseteq \AbsF^{-1}(\SUnsafe)$, as additionally declaring $s_\out$ to be unsafe preserves the requirement.
    This proves condition~(ii).

    For condition~(iii), fix $s \in \S$, $a \in \A(s)$, $\x \in \cell_s$, and $v \colon \S \to [0,1]$.
    By the definition of $\Succ_{s,a}(j)$, for every $j\in\J$,
    \[
        \min_{q\in\Succ_{s,a}(j)}v(q)
        \leq
        v\bigl(\AbsF(\dynamics(\x,\control_a,\noise))\bigr)
        \qquad\text{for every }\noise\in W_j.
    \]
    This inequality is also valid for the remainder noise element $j_\out$, since $\Succ_{s,a}(j_\out)=\S$.
    Using \cref{eq:dense-smdp-transition}, the noise partition, and plugging in the interface function $\interface(s,a)=\control_a$, we obtain
    \begin{align*}
        \sum_{S'\in2^\S\setminus\{\emptyset\}}
        \transfun(s,a)(S')\min_{q\in S'}v(q)
        &=
        \sum_{j\in\J}
        \noisedist(W_j)
        \min_{q\in\Succ_{s,a}(j)}v(q)
        \\
        &\leq
        \sum_{j\in\J}
        \int_{W_j}
        v\bigl(\AbsF(\dynamics(\x,\control_a,\noise))\bigr)
        \,\noisedist(d\noise)
        \\
        &=
        \sum_{q\in\S}
        \mathbf{t}(\cell_q\mid\x,\interface(s,a))v(q),
    \end{align*}
    which is \cref{eq:one-step-soundness}.
    This proves condition~(iii) and thus concludes the proof.
\end{proof}

The proof of \cref{thm:soundness} now follows directly from combining the results above.
For completeness, we restate this main result.

\soundnessthm*

\begin{proof}
    By \cref{lemma:abstraction_correctness}, the construction is sound via the functions $\AbsF$ and $\interface$ from \cref{sec:abstraction_procedure}.
    Applying \cref{thm:generic_soundness} with the refined policy from \cref{def:refined_policy} gives \cref{eq:soundness}, for both finite and unbounded $\horizon$.
\end{proof}

\begin{figure}[b!]
    \centering
    \includegraphics[width=0.43\linewidth]{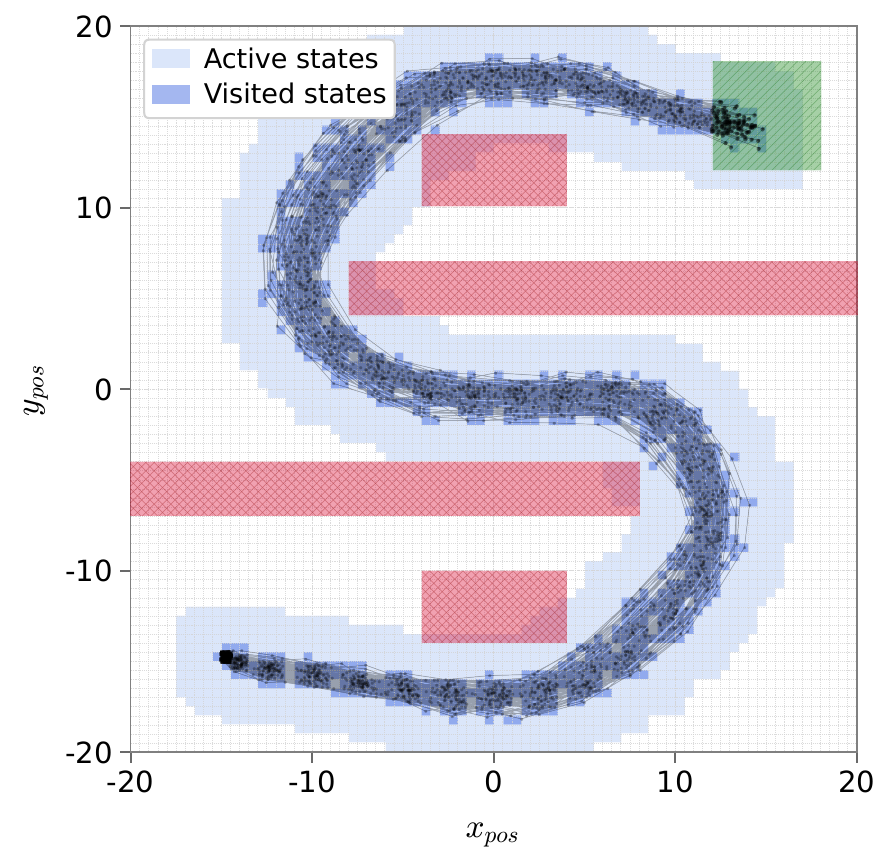}
    \caption{The rollouts under the RL policy $\policy_\RL$, the visited abstract states $\Svis$, and the active states $\Sact$ obtained by inflating the visited states, shown for the Quadcopter4D benchmark (see \cref{sec:experiments}).}
    \label{fig:tube_expansion}
\end{figure}

\section{State-Action Tube Extraction}
\label{app:tube_extraction}
In this appendix, we further elaborate on extracting the state-action tube $\tube$ defined in \cref{sec:learning-guided-abstractions}.
In particular, \cref{fig:tube_expansion} shows the visited abstract states $\Svis$ and the active states $\Sact$ for the Quadcopter4D benchmark (also used for the overview in \cref{fig:framework}).
The trajectories in \cref{fig:tube_expansion} correspond to $100$ rollouts under the RL policy $\policy_\RL$.
Observe that the visited state set $\Svis$ does not form a dense and continuous tube towards the goal.
Thus, using only $\Svis$ as the active SMDP states (i.e., no inflation) would not yield a strong bound on the reach-avoid probability.
Instead, the inflation into the active states $\Sact$ fills these \emph{gaps} and additionally expands the tube in the state space, which is needed to counteract the conservatism caused by the abstraction procedure.

\section{Proof of \cref{thm:sparse-monotonicity}}
\label{app:sparse-soundness-proof}

In this appendix, we prove \cref{thm:sparse-monotonicity}, first restated here for completeness.

\sparsesoundnessthm*

\begin{proof}
    The key to the proof is that enlarging the state-action tube only makes additional states explicit that were mapped to the unsafe sink $s_\out$ in the smaller abstraction.

    Let $\Sacti{1}$ and $\Sacti{2}$ be the active states induced by $\tube_1$ and $\tube_2$, respectively.
    Since $\tube_1 \subseteq \tube_2$, we have $\Sacti{1} \subseteq \Sacti{2}$ and $\Aacti{1}(s) \subseteq \Aacti{2}(s)$ for every $s\in\Sacti{1}$.
    Define the \emph{collapse map} $h \colon \widehat \S_2 \to \widehat \S_1$ as
    \[
    h(s)
    \coloneqq
    \begin{cases}
        s, & s \in \Sacti{1},\\
        s_\out, & s \in \widehat \S_2 \setminus \Sacti{1}.
    \end{cases}
    \]
    Thus, $h$ leaves states already present in the smaller
    abstraction $\smdp_1$ unchanged and collapses all additional states back into $s_\out$. By construction, applying $h$ to the abstraction function $\widehat\AbsF_2$ recovers the abstraction function $\widehat\AbsF_1$:
    \begin{equation}
        \label{eq:collapse-abstraction}
        \widehat\AbsF_1 = h \circ \widehat\AbsF_2.
    \end{equation}
    Similarly, for every $s \in \Sacti{1}$, $a \in \Aacti{1}(s)$, and $j \in \J$,
    \begin{equation}
        \label{eq:collapse-successors}
        \widehat\Succ{}^1_{s,a}(j)
        =
        h\!\left( \widehat\Succ{}^2_{s,a}(j) \right),
    \end{equation}
    where $h(S')\coloneqq \{ h(q) \mid q \in S' \}$.
    Indeed, both successor sets originate from the same dense successor set, but the smaller abstraction on $\tube_1$ collapses more states into $s_\out$.

    Now fix any Markov policy $\widehat\policyFin^1 = (\widehat\policyFin^1_0, \widehat\policyFin^1_1, \ldots)$ for the smaller sparse SMDP $\widehat\smdp_1$. 
    Construct a Markov policy $\widehat\policyFin^2 =(\widehat\policyFin^2_0, \widehat\policyFin^2_1, \ldots)$ for $\widehat\smdp_2$ such that, for every $t \in \N_0$,
    \[
        \widehat\policyFin^2_t(s)
        =
        \widehat\policyFin^1_t(s)
        \qquad
        \text{for all } s \in \Sacti{1} \cup \{s_\out\},
    \]
    and that chooses arbitrary enabled actions on $\Sacti{2} \setminus \Sacti{1}$.
    Such a policy exists because $\Aacti{1}(s) \subseteq \Aacti{2}(s)$ for every $s \in \Sacti{1}$ and $\widehat\A_1(s_\out) = \widehat\A_2(s_\out) = \A$.
    
    First suppose the horizon $\horizon$ is finite, and let $V^i_t$ denote the robust reach-avoid value under $\widehat\policyFin^i$ from time $t$ onward.
    We show by backward induction that
    \begin{equation}
        \label{eq:value-monotonicity}
        V^1_t \!\left( h(s) \right)
        \leq
        V^2_t(s)
        \qquad
        \text{for all } s \in \widehat\S_2.
    \end{equation}
    At the terminal time, \cref{eq:value-monotonicity} follows directly from the target and unsafe sets: if $s$ is collapsed by $h$, its value in the smaller abstraction is that of the unsafe sink, namely zero; otherwise its target and unsafe labels agree in both abstractions.

    Suppose \cref{eq:value-monotonicity} holds at time $t+1$.
    If $h(s)=s_\out$, \cref{eq:value-monotonicity} for time $t$ follows because the left-hand side is zero.
    Otherwise, $s \in \Sacti{1}$, and we distinguish two cases:
    If $s \in \widehat\S_{T,1} \cup \widehat\S_{U,1}$, the claim is immediate, as $s$ has the same target and unsafe labels in both SMDPs.
    Otherwise, both policies select the same action $a$, and \cref{eq:collapse-successors} and the induction hypothesis imply that, for every noise cell $j \in \J$,
    \begin{equation}
        \label{eq:value-inequality}
        \min_{q \in \widehat\Succ{}^1_{s,a}(j)}
            V^1_{t+1}(q)
        =
        \min_{q \in \widehat\Succ{}^2_{s,a}(j)}
        V^1_{t+1}\!\left( h(q) \right)
        \leq
        \min_{q \in \widehat\Succ{}^2_{s,a}(j)}
            V^2_{t+1}(q).
    \end{equation}
    Using \cref{eq:sparse-smdp-transition}, the Bellman update in the proof of \cref{thm:generic_soundness} can equivalently be written as a sum over $j \in \J$ weighted by $\noisedist(W_j)$.
    Hence, summing the inequalities in \cref{eq:value-inequality} over the $j \in \J$ yields
    $
        V^1_t(s)\leq V^2_t(s),
    $
    which proves \cref{eq:value-monotonicity} at time $t$.

    Finally, using \cref{eq:collapse-abstraction} at $t=0$ gives
    \[
        \satprob^{\widehat\policyFin^1}_{\widehat\AbsF_1(\x_0)}
        (\widehat\S_{T,1},\widehat\S_{U,1},\horizon)
        \leq
        \satprob^{\widehat\policyFin^2}_{\widehat\AbsF_2(\x_0)}
        (\widehat\S_{T,2},\widehat\S_{U,2},\horizon)
        \qquad
        \text{for all } \x_0 \in \X_0.
    \]
    Analogous to the proof of \cref{thm:generic_soundness}, for $\horizon=\infty$, the result follows by taking the limit of the
    corresponding finite-horizon reach-avoid probabilities.
\end{proof}

\section{Experiments}
\label{app:experiments}

\subsection{Hyperparameters}
\label{app:hyperparameters}

Table~\ref{tab:hyperparameters} summarizes the hyperparameters used for our experiments, which are split between the \emph{general} hyperparameters and those specific to \emph{PPO} and \emph{SAC}.

\begin{table}[t!]
\centering
\small
\caption{Hyperparameters used for the experiments in \cref{sec:experiments}.}
\label{tab:hyperparameters}
\begin{tabular}{ll}
\toprule
\textbf{Hyperparameter} & \textbf{Value} \\
\midrule
\multicolumn{2}{l}{\textit{\textbf{General}}} \\
Parallel environments & $32$ \\
Optimizer & Adam \\
Learning rate & $3 \times 10^{-4}$ \\
Discount factor & $0.99$ \\
Episode horizon & $128$ \\
Network architecture & MLP [64, 64] (ReLU) \\
Tube rollout episodes & $25{,}000$ \\
RPI tolerance $\varepsilon$ / time limit & $10^{-3}$ / \SI{2}{\hour} \\
Goal reward & $+10.0$ \\
Unsafe / out-of-bounds penalty & $-1.0$ \\
Per-step penalty & $-0.05$ \\
Obstacle proximity penalty & $-0.5$ \\
\midrule
\multicolumn{2}{l}{\textit{\textbf{PPO}}} \\
Adam epsilon & $10^{-5}$ \\
Rollout steps per update & $128$ \\
Total batch / minibatch size & $4{,}096$ / $128$ \\
Optimization epochs & $10$ \\
Clip parameter & $0.2$ \\
GAE parameter & $0.95$ \\
Value function coefficient & $0.5$ \\
Entropy coefficient & $0.02$ \\
Max gradient norm & $0.5$ \\
\midrule
\multicolumn{2}{l}{\textit{\textbf{SAC}}} \\
Adam epsilon & $10^{-8}$ \\
Replay buffer size & $262{,}144$ ($2^{18}$) \\
Minibatch size & $512$ \\
Warmup exploration steps & $65{,}536$ ($2^{16}$) \\
Target smoothing rate (Polyak) & $0.01$ \\
Target entropy & $-m$ (action space dimension) \\
\bottomrule
\end{tabular}
\end{table}

\textbf{General \enskip}
Both reinforcement learning algorithms share the same basic setup, utilizing a 2-layer MLP architecture with $[64, 64]$ hidden units and ReLU activations, optimized via Adam with a learning rate of $3 \times 10^{-4}$. All environments operate over an episode horizon of $128$ steps with a discount factor of $0.99$. The reward structure assigns $+10.0$ for reaching the target, $-1.0$ for entering unsafe or out-of-bounds regions, a non-terminal step penalty of $-0.05$ to encourage minimum-time trajectories, and a proximity penalty of $-0.5$ to penalize trajectories passing dangerously close to obstacles.

\textbf{Reinforcement learning algorithms \enskip}
We evaluate two RL algorithms: PPO and SAC. PPO is trained on-policy across 32 parallel environments using clipped surrogate objectives, Generalized Advantage Estimation (GAE), and entropy regularization to encourage exploration. SAC operates off-policy using twin Q-critics, a replay buffer of size $262{,}144$, Polyak target smoothing, and automatic temperature tuning where target entropy is set to the negative of the action dimension.

\textbf{Tube construction \& abstraction \enskip}
To construct the sparse abstraction tube, the trained policy is rolled out for $25{,}000$ episodes to record all visited partition cells in the state space. We run robust policy iteration (RPI) until the lower and upper bounds on the reach-avoid probability differ by less than $\varepsilon = 10^{-3}$ (see \cref{app:SMDP_DP}), with a time limit of \SI{2}{\hour}.
Only for Q3, we terminate RPI early once the lower bound reaches the threshold of $99\%$ verified by the neural certificate (see \cref{app:benchmark_neural_certificates}).

\textbf{Hyperparameter selection \enskip}
The benchmark-specific hyperparameters are listed in \cref{app:model_specifications}.
To determine the number of RL training steps for each benchmark, we tested several increasing values and measured the fraction of RL rollouts that reach the target set.
We then used the smallest number of steps that consistently led to a high fraction of successful rollouts.
Similarly, we evaluated several values of the state-inflation parameter $\beta$ and the number of enabled actions $\kappa$ in reasonable increments.
A smaller value of $\kappa$ yields a smaller abstraction, but we additionally prefer a value larger than one to allow for some deviations from the RL policy.
By \cref{thm:sparse-monotonicity}, increasing $\beta$ or $\kappa$ never decreases the reach-avoid probability, but it does increase the abstraction size.
We therefore use values beyond which the improvement is marginal (see \cref{tab:ablation_stacked}; for example, increasing $\beta$ from $(4,2,4,2)$ to $(6,3,6,3)$ improves the reach-avoid probability for Quadcopter4D only from $0.985$ to $0.992$).
Finally, we tested several partition sizes $N$ and chose values that yield high reach-avoid probabilities without being unnecessarily fine-grained.
As shown in \cref{tab:fixed_budget_results} in \cref{app:experiments_results}, dense abstractions on substantially coarser partitions mostly yield poor or vacuous bounds.

\subsection{Model specifications}
\label{app:model_specifications}

We give the dynamics, reach-avoid specifications, abstraction parameters, and benchmark-specific RL settings for all benchmarks in \cref{tab:main_results}.
Each benchmark defines a DTSS $\dtss=\DTSS$ with dynamics $\x_{t+1}=\dynamics(\x_t,\control_t,\noise_t)$.
Throughout this section, we use the following notation:
\[
 \operatorname{clip}(z;a,b)=\min\{b,\max\{a,z\}\},
 \qquad\text{and}\qquad
 \operatorname{wrap}(\theta)=((\theta+\pi)\bmod 2\pi)-\pi.
\]
We use the following discretization settings across all benchmarks:
\begin{enumerate}[leftmargin=*, itemsep=0pt, topsep=0pt]
    \item \textbf{State discretization.}
    For the state space $\X \subseteq \R^d$, we let the compact subset $\Xgrid = \prod_{i=1}^d[\ell_i,r_i]$ to discretize be a hyperrectangle.
    We discretize every dimension $i = 1,\ldots,d$ into $N_i$ cells of a width $(r_i-\ell_i)/N_i$.
    For state variables representing angles, we normalize by wrapping around.
    \item \textbf{Action discretization.}
    As each action space $\U$ is a hyperrectangle, we create a uniform action grid with $M_j$ points for every dimension $j = 1,\ldots,m$.
    \item \textbf{Noise discretization.}
    For simplicity, we consider each benchmark with additive Gaussian noise, for which numerical procedures can compute the transition probabilities in \cref{eq:dense-smdp-transition} to arbitrary precision.
    We discretize the noise space $\Noise$ to cover four times the standard deviation, such that
    $
    \NoiseGrid=\prod_{k=1}^p[-4\sigma_k,4\sigma_k]
    $.
    We discretize every dimension $k$ into a fixed number of $Y_k$ noise cells and merge cells that induce identical successor state sets in \cref{eq:successors} by summing their probabilities.
\end{enumerate}
To report reach-avoid probabilities, we use a singleton initial state for every benchmark in \cref{tab:main_results}, although our approach is amenable to any initial state set $\X_0$ (as demonstrated by Q4 in \cref{sec:experiments}).

\subsubsection{MountainCar}
\label{app:benchmark_mountaincar}

\textbf{Dynamics \enskip}
We use the original dynamics of Gymnasium's \texttt{MountainCarContinuous-v0} \citep{DBLP:conf/nips/TowersKBCDGKKKP25}, with an additional additive Gaussian noise distribution $\noisedist=\mathcal N(0,\operatorname{diag}(0.005^2,0.0005^2))$ in the state order $\x=(p,v)$, where $p$ is the position and $v$ is the velocity.
We discretize the dynamics over $\Xgrid=[-1.2,0.6]\times[-0.07,0.07] \subseteq \X = \R^2$.

\textbf{Reach-avoid specification \enskip}
We define the specification $\tuple{\X_0, \XTarget, \XUnsafe, \horizon}$ using
\[
    \X_0 = \{(-0.6,0)\}, \qquad
    \XTarget = [0.45,0.6]\times[0,0.07], \qquad
    \XUnsafe = \X \setminus \Xgrid, \qquad
    \horizon = \infty,
\]
which models the standard task where the car must climb to the right-hand goal region.

\textbf{Abstraction parameters \enskip}
We use the following abstraction parameters:
\begin{itemize}[leftmargin=10pt, itemsep=0pt, topsep=0pt]
    \item State discretization into $N = (180, 280)$ cells per state dimension;
    \item Action discretization into $M = (3)$ inputs per action dimension;
    \item Noise discretization into $Y = (10, 10)$ cells per noise dimension;
    \item State-inflation parameter for the sparse abstraction of $\beta = (50, 50)$ cells;
    \item Number of enabled actions per state in the sparse abstraction of $\kappa = 3$;
    \item We use $1$ million steps to train RL policies (same for both PPO and SAC).
\end{itemize}

\subsubsection{Pendulum}
\label{app:benchmark_pendulum}

\textbf{Dynamics \enskip}
We use the original dynamics of Gymnasium's \texttt{Pendulum-v1}~\citep{DBLP:conf/nips/TowersKBCDGKKKP25}, with an additional additive Gaussian noise distribution
$\noisedist=\mathcal N(0,\operatorname{diag}(0.03^2,0.1^2))$ in the state order $\x=(\theta,v)$, where $\theta$ is the angle and $v$ is the angular velocity.
We discretize the dynamics over $\Xgrid = [-\pi, \pi] \times [-8,8] \subseteq \X = \R^2$.
The angle $\theta$ is always wrapped around to $[-\pi, \pi]$.

\textbf{Reach-avoid specification \enskip}
We define the specification $\tuple{\X_0, \XTarget, \XUnsafe, \horizon}$ using
\[
    \X_0 = \{(0.99\pi,0)\}, \qquad
    \XTarget = [-0.1\pi,0.1\pi]\times[-1,1], \qquad
    \XUnsafe = \X\setminus\Xgrid, \qquad
    \horizon = \infty,
\]
which models the standard task where the pendulum must swing up from near the downward position to a neighborhood of the upright equilibrium.

\textbf{Abstraction parameters \enskip}
We use the following abstraction parameters:
\begin{itemize}[leftmargin=10pt, itemsep=0pt, topsep=0pt]
    \item State discretization into $N = (300, 300)$ cells per state dimension;
    \item Action discretization into $M = (11)$ inputs per action dimension;
    \item Noise discretization into $Y = (25, 25)$ cells per noise dimension;
    \item State-inflation parameter for the sparse abstraction of $\beta = (5, 5)$ cells;
    \item Number of enabled actions per state in the sparse abstraction of $\kappa = 5$;
    \item We use $1$ million steps to train RL policies (same for both PPO and SAC).
\end{itemize}

\subsubsection{Dubins3D}
\label{app:benchmark_dubins3d}

\textbf{Dynamics \enskip}
The state $\x=(p_x,p_y,\theta)$ represents planar position in the $(x,y)$-plane and heading.
The input $\control=(u_1,u_2)\in\U=[-0.5,0.5]^2$ specifies steering and signed speed.
The dynamics are
\[
 \dynamics(\x,\control,\noise)=
 \begin{pmatrix}
 p_x+u_2\cos\theta\\
 p_y+u_2\sin\theta\\
 \operatorname{wrap}(\theta+0.85u_1+\noise_3)
 \end{pmatrix},
 \qquad \noisedist=\mathcal N(0,\operatorname{diag}(0,0,0.25^2)).
\]
We discretize the dynamics over $\Xgrid=[-10,10]^2\times[-\pi,\pi]\subseteq\X=\R^3$.
The heading $\theta$ is always wrapped around to $[-\pi, \pi]$.

\textbf{Reach-avoid specification \enskip}
We define the specification $\tuple{\X_0, \XTarget, \XUnsafe, \horizon}$ using
\begin{align*}
 \X_0 &= \{(-7.5,-7.5,0)\},\\
 \XTarget &= [-10,-5]\times[5,10]\times[-\pi,\pi],\\
 \XUnsafe &= \bigl([-10,-1]\times[-1,1]\times[-\pi,\pi]\bigr)
       \cup\bigl([-1,1]\times[-5,5]\times[-\pi,\pi]\bigr)
       \cup(\X\setminus\Xgrid),\\
 \horizon &= \infty.
\end{align*}

\textbf{Abstraction parameters \enskip}
We use the following abstraction parameters:
\begin{itemize}[leftmargin=10pt, itemsep=0pt, topsep=0pt]
    \item State discretization into $N = (100, 100, 100)$ cells per state dimension;
    \item Action discretization into $M = (5, 5)$ inputs per action dimension;
    \item Noise discretization into $Y = (1, 1, 10)$ cells per noise dimension;
    \item State-inflation parameter for the sparse abstraction of $\beta = (5, 5, 5)$ cells;
    \item Number of enabled actions per state in the sparse abstraction of $\kappa = 3^m = 9$;
    \item We use $5$ million steps to train RL policies (same for both PPO and SAC).
\end{itemize}

\subsubsection{CartPole}
\label{app:benchmark_cartpole}

\textbf{Dynamics \enskip}
We use the original dynamics of Gymnasium's \texttt{CartPole-v1}~\citep{DBLP:conf/nips/TowersKBCDGKKKP25}, with an additional additive Gaussian noise distribution $\noisedist=\mathcal N(0,\operatorname{diag}(0,0.001^2,0,0))$ in the state order $\x=(p,v,\theta,w)$, where $p$ and $v$ are the cart position and velocity, and $\theta$ and $w$ are the pole angle and velocity.
In contrast with~\cite{DBLP:conf/nips/TowersKBCDGKKKP25}, we use a continuous control action in the interval $\U=[-10,10]$ and increase the Euler time step from $0.02$ to $0.1$ seconds.
Moreover, we add an obstacle that hangs above the middle of the track.
To allow for the large pole angles and cart velocities needed to pass the obstacle, we discretize the dynamics over $\Xgrid=[-2.4,2.4]\times[-5,5]\times[-0.5,0.5]\times[-3,3]\subseteq\X=\R^4$.

\textbf{Reach-avoid specification \enskip}
The obstacle spans the horizontal interval $[-0.05,0.05]$, and its lower edge lies at a height of $0.97$ above the pivot of the pole, which has length $1$.
Hence, the upright pole does not fit under the obstacle, and the cart can only pass underneath while the pole is tilted.
The pole hits the obstacle if a point at distance $\ell\in[0,1]$ from the pivot lies inside the obstacle, so the set of colliding states is
\[
 B=\bigl\{(p,v,\theta,w) : \exists\ell\in[0,1] \text{ such that } p+\ell\sin\theta\in[-0.05,0.05] \text{ and } \ell\cos\theta\geq0.97\bigr\},
\]
which we over-approximate by a union of $32$ boxes in the $(p,\theta)$-plane.
We define the specification $\tuple{\X_0, \XTarget, \XUnsafe, \horizon}$ using
\begin{align*}
 \X_0 &= \{(-1,0,0,0)\},\\
 \XTarget &= [1,2.4]\times[-1.5,1.5]\times[-0.05,0.05]\times[-1,1],\\
 \XUnsafe &= B\cup(\X\setminus\Xgrid),\\
 \horizon &= \infty.
\end{align*}
Thus, the cart must pass under the obstacle to reach the right-hand target region while keeping the pole close to upright.

\textbf{Abstraction parameters \enskip}
We use the following abstraction parameters:
\begin{itemize}[leftmargin=10pt, itemsep=0pt, topsep=0pt]
    \item State discretization into $N = (200, 400, 400, 200)$ cells per state dimension;
    \item Action discretization into $M = (41)$ inputs per action dimension;
    \item Noise discretization into $Y = (1, 25, 1, 1)$ cells per noise dimension;
    \item State-inflation parameter for the sparse abstraction of $\beta = (9, 9, 9, 9)$ cells;
    \item Number of enabled actions per state in the sparse abstraction of $\kappa = 21$;
    \item We use $10$ million steps to train RL policies (same for both PPO and SAC), with a goal reward of $+20$, a penalty of $-100$ for hitting the obstacle and of $-35$ for leaving $\Xgrid$, a per-step penalty of $-0.2$, and an additional per-step cost of $0.1$ times the distance of the cart position $p$ to the target interval $[1,2.4]$ (normalized by its maximum of $3.4$). 
    Moreover, $10\%$ of the training episodes start in the initial partition cell instead of uniformly in $\Xgrid$.
\end{itemize}

\subsubsection{Dubins4D}
\label{app:benchmark_dubins4d}

\textbf{Dynamics \enskip}
This benchmark extends Dubins3D with a speed variable $v$, such that the state becomes $\x=(p_x,p_y,\theta,v)$.
The input $\control=(u_1,u_2)\in\U=[-0.5,0.5]^2$ controls steering and acceleration.
The dynamics are defined as
\[
 \dynamics(\x,\control,\noise)=
 \begin{pmatrix}
 p_x+v\cos\theta\\p_y+v\sin\theta\\
 \operatorname{wrap}(\theta+0.85u_1+\noise_3)\\
 \operatorname{clip}(v+0.2u_2;-0.5,0.5)
 \end{pmatrix},
 \quad \noisedist=\mathcal N(0,\operatorname{diag}(0,0,0.1^2,0)).
\]
Writing $V=[-0.5,0.5]$ and $\Theta=[-\pi,\pi]$, we discretize the dynamics over
$\Xgrid=[-10,10]\times[0,10]\times\Theta\times V\subseteq\X=\R^4$.
The heading $\theta$ is always wrapped around to $[-\pi, \pi]$.

\textbf{Reach-avoid specification \enskip}
We define the specification $\tuple{\X_0, \XTarget, \XUnsafe, \horizon}$ using
\begin{alignat*}{2}
    \X_0      &= \{(-3,2,\pi/2,0)\},\\
    \XTarget  &= [6,9]\times[6,9]\times\Theta\times V,\\
    \XUnsafe  &= \bigl([4,5]\times[5,10]\times\Theta\times V\bigr)
    &&{}\cup \bigl([-1,0]\times[0,5]\times\Theta\times V\bigr)\\
              &&&{}\cup \bigl([-5,-1]\times[4,5]\times\Theta\times V\bigr)
              \cup (\X\setminus\Xgrid),\\
    \horizon  &= \infty.
\end{alignat*}

\textbf{Abstraction parameters \enskip}
We use the following abstraction parameters:
\begin{itemize}[leftmargin=10pt, itemsep=0pt, topsep=0pt]
    \item State discretization into $N = (100, 50, 100, 100)$ cells per state dimension;
    \item Action discretization into $M = (5, 5)$ inputs per action dimension;
    \item Noise discretization into $Y = (1, 1, 25, 1)$ cells per noise dimension;
    \item State-inflation parameter for the sparse abstraction of $\beta = (5, 5, 5, 5)$ cells;
    \item Number of enabled actions per state in the sparse abstraction of $\kappa = 3^m = 9$;
    \item We use $20$ million steps to train RL policies (same for both PPO and SAC).
\end{itemize}

\subsubsection{Quadcopter4D}
\label{app:benchmark_Quadcopter4D}

\textbf{Dynamics \enskip}
The state $\x=(p_x,v_x,p_y,v_y)$ models the position $p$ and velocity $v$ in the $(x,y)$-plane, and the action $\control=(u_x,u_y)\in\U=[-1,1]^2$ is the acceleration input in both directions.
For each axis $j\in\{x,y\}$, the dynamics are
\begin{align}
 p_{j,t+1} &= p_{j,t}+v_{j,t}+\tfrac12u_{j,t}+\eta_{j,t},\nonumber\\
 v_{j,t+1} &= \operatorname{clip}\bigl(v_{j,t}+u_{j,t}-c v_{j,t}|v_{j,t}|;-2,2\bigr).
 \label{eq:benchmark_quadcopter_dynamics}
\end{align}
Here, $c\geq0$ is the damping coefficient and
$\noise_t=(\eta_{x,t},0,\eta_{y,t},0)\sim\mathcal N(0,\operatorname{diag}(0.15^2,0,0.15^2,0))$.
This default Quadcopter4D instance is undamped, i.e., $c=0$ (we use damping in the variant with battery; see \cref{app:benchmark_Quadcopter4D_battery}).
Writing $V=[-2,2]$, we discretize the dynamics over
$\Xgrid=[-20,20]\times V\times[-20,20]\times V\subseteq\X=\R^4$.

\textbf{Reach-avoid specification \enskip}
Define the set of obstacles in the $(x,y)$-plane
\begin{align*}
 B&=([-20,8]\times V\times[-7,-4]\times V)
    \cup([-8,20]\times V\times[4,7]\times V)\\
  &\quad\cup([-4,4]\times V\times[-14,-10]\times V)
    \cup([-4,4]\times V\times[10,14]\times V).
\end{align*}
We define the specification $\tuple{\X_0, \XTarget, \XUnsafe, \horizon}$ as reaching the target while avoiding these obstacles:
\begin{align*}
 \X_0 &= \{(-15,0.01,-15,0.01)\},\\
 \XTarget &= [12,18]\times V\times[12,18]\times V,\\
 \XUnsafe &= B\cup(\X\setminus\Xgrid),\\
 \horizon &= \infty.
\end{align*}

\textbf{Abstraction parameters \enskip}
We use the following abstraction parameters:
\begin{itemize}[leftmargin=10pt, itemsep=0pt, topsep=0pt]
    \item State discretization into $N = (80, 10, 80, 10)$ cells per state dimension;
    \item Action discretization into $M = (5, 5)$ inputs per action dimension;
    \item Noise discretization into $Y = (10, 1, 10, 1)$ cells per noise dimension;
    \item State-inflation parameter for the sparse abstraction of $\beta = (4, 2, 4, 2)$ cells;
    \item Number of enabled actions per state in the sparse abstraction of $\kappa = 3^m = 9$;
    \item We use $3$ million steps to train RL policies (same for both PPO and SAC).
\end{itemize}

\subsubsection{Quadcopter4D with battery and damping}
\label{app:benchmark_Quadcopter4D_battery}

\textbf{Dynamics \enskip}
We extend Quadcopter4D with damping and a battery that drains at every step (\emph{Quadcopter4D (+batt.+damp.)} in \cref{tab:main_results}).
We extend the state to $\x=(p_x,v_x,p_y,v_y,q)$, where $q$ is the battery charge.
The dynamics follow \cref{eq:benchmark_quadcopter_dynamics} with $c=0.1$, $\U=[-1,1]^2$, and additive Gaussian noise on the position variables with a standard deviation of $0.15$.
The charging pad is located at
\[
 C=[-9,-6]\times V\times[-5,5]\times V\times[0,100],\qquad V=[-2,2].
\]
The battery charge evolves according to the current state (before the motion update):
\[
 q_{t+1}=\begin{cases}
       \min\{q_t+10,100\},&\x_t\in C,\\
       q_t-5,&\x_t\notin C.
     \end{cases}
\]
We discretize the dynamics over
$\Xgrid=[-10,10]\times V\times[-10,10]\times V\times[0,100]\subseteq\X=\R^5$.

\textbf{Reach-avoid specification \enskip}
We define the specification $\tuple{\X_0, \XTarget, \XUnsafe, \horizon}$ using
\begin{align*}
 \X_0 &= \{(0.01,0.01,-9,0.01,50)\},\\
 \XTarget &= [6,10]\times V\times[6,10]\times V\times[50,100],\\
 \XUnsafe &= \bigl([-5,5]\times V\times[-1,1]\times V\times[0,100]\bigr)\\
  &\quad\cup\bigl([-1,1]\times V\times[-5,5]\times V\times[0,100]\bigr)
  \cup(\X\setminus\Xgrid),\\
 \horizon &= \infty.
\end{align*}
Thus, the quadcopter must reach the target with a battery charge of at least $50$.
Since the initial charge is $50$, this task forces the quadcopter to take the longer route via the charging pad, instead of taking the short route directly to the goal.

\textbf{Abstraction parameters \enskip}
We use the following abstraction parameters:
\begin{itemize}[leftmargin=10pt, itemsep=0pt, topsep=0pt]
    \item State discretization into $N = (40, 10, 40, 10, 20)$ cells per state dimension;
    \item Action discretization into $M = (5, 5)$ inputs per action dimension;
    \item Noise discretization into $Y = (10, 1, 10, 1, 1)$ cells per noise dimension;
    \item State-inflation parameter for the sparse abstraction of $\beta = (4, 2, 4, 2, 2)$ cells;
    \item Number of enabled actions per state in the sparse abstraction of $\kappa = 5^m = 25$;
    \item We use $1$ million steps to train RL policies (same for both PPO and SAC).
\end{itemize}

\subsubsection{Quadcopter6D}
\label{app:benchmark_quadcopter6d}

\textbf{Dynamics \enskip}
This benchmark extends Quadcopter4D to the $(x,y,z)$-space, so $\x=(p_x,v_x,p_y,v_y,p_z,v_z)$ and $\control=(u_x,u_y,u_z)\in\U=[-1,1]^3$.
Each of the three axes follows \cref{eq:benchmark_quadcopter_dynamics} with $c=0$ and a unit time step.
The additive Gaussian noise distribution is defined as
\[
 \noisedist=\mathcal N\bigl(0,\operatorname{diag}(0.05^2,0,0.05^2,0,0.05^2,0)\bigr).
\]
Writing $V=[-2,2]$, we discretize the dynamics over
$\Xgrid=[-17,17]\times V\times[-9,9]\times V\times[-7,7]\times V\subseteq\X=\R^6$.

\textbf{Reach-avoid specification \enskip}
We define the specification $\tuple{\X_0, \XTarget, \XUnsafe, \horizon}$ using
\begin{align*}
    \X_0 &= \{(-14.5,0.01,6,0.01,2,0.01)\}, \qquad
    \XTarget = [11,15]\times V\times[1,5]\times V\times[-7,-3]\times V,
    \\
    \horizon &= \infty.
\end{align*}
The unsafe states $\XUnsafe$ consist of $13$ box-shaped obstacles in the position coordinates and the complement $\X\setminus\Xgrid$.
The obstacles are shown in \cref{fig:trajectories}; we omit a full enumeration for brevity.

\textbf{Abstraction parameters \enskip}
We use the following abstraction parameters:
\begin{itemize}[leftmargin=10pt, itemsep=0pt, topsep=0pt]
    \item State discretization into $N = (68, 8, 36, 8, 28, 8)$ cells per state dimension;
    \item Action discretization into $M = (5, 5, 5)$ inputs per action dimension;
    \item Noise discretization into $Y = (5, 1, 5, 1, 5, 1)$ cells per noise dimension;
    \item State-inflation parameter for the sparse abstraction of $\beta = (3, 2, 3, 2, 3, 2)$ cells;
    \item Number of enabled actions per state in the sparse abstraction of $\kappa = 3^m = 27$;
    \item We use $10$ million steps to train RL policies (same for both PPO and SAC), with an unsafe and out-of-bounds penalty of $-10$.
\end{itemize}

\subsubsection{Quadcopter6D with battery}
\label{app:benchmark_quadcopter6d_battery}

\textbf{Dynamics \enskip}
We extend Quadcopter6D with a battery (\emph{Quadcopter6D (+battery)} in \cref{tab:main_results}), so the state becomes $\x=(p_x,v_x,p_y,v_y,p_z,v_z,q)$, where $q$ is the battery charge.
Each of the three axes follows \cref{eq:benchmark_quadcopter_dynamics} with $c=0$, as for Quadcopter6D.
As for Quadcopter4D with battery (\cref{app:benchmark_Quadcopter4D_battery}), the battery charge increases by $10$ (up to $100$) when the current state lies on the charging pad
\[
 C=[-15,-7]\times V\times[-9,-4]\times V\times[-7,0]\times V\times[0,100],
\]
and decreases by $5$ otherwise.
In contrast with Quadcopter6D, the additive Gaussian noise only acts on the positions $p_x$ and $p_z$, i.e.,
$\noisedist=\mathcal N\bigl(0,\operatorname{diag}(0.05^2,0,0,0,0.05^2,0,0)\bigr)$.
We discretize the dynamics over
$\Xgrid=[-17,17]\times V\times[-9,9]\times V\times[-7,7]\times V\times[0,100]\subseteq\X=\R^7$.

\textbf{Reach-avoid specification \enskip}
We define the specification $\tuple{\X_0, \XTarget, \XUnsafe, \horizon}$ using
\begin{align*}
    \X_0 &= \{(-14.5,0.01,6,0.01,2,0.01,50)\},\\
    \XTarget &= [11,15]\times V\times[1,5]\times V\times[-7,-3]\times V\times[20,100],\\
    \horizon &= \infty,
\end{align*}
and the obstacles of Quadcopter6D.
Thus, the quadcopter must reach the target of Quadcopter6D with a battery charge of at least $20$.
Since the charge cannot drop below $0$ (as $\X\setminus\Xgrid\subseteq\XUnsafe$), and the initial charge of $50$ does not suffice to reach the target with a charge of at least $20$, the quadcopter must recharge on its way.

\textbf{Abstraction parameters \enskip}
We use the following abstraction parameters:
\begin{itemize}[leftmargin=10pt, itemsep=0pt, topsep=0pt]
    \item State discretization into $N = (68, 8, 36, 8, 28, 8, 20)$ cells per state dimension;
    \item Action discretization into $M = (5, 5, 5)$ inputs per action dimension;
    \item Noise discretization into $Y = (5, 1, 1, 1, 5, 1, 1)$ cells per noise dimension;
    \item State-inflation parameter for the sparse abstraction of $\beta = (3, 2, 3, 2, 3, 2, 2)$ cells;
    \item Number of enabled actions per state in the sparse abstraction of $\kappa = 3^m = 27$;
    \item We use $25$ million steps to train RL policies (same for both PPO and SAC), with an unsafe and out-of-bounds penalty of $-10$.
\end{itemize}

\subsubsection{Crossroads}
\label{app:benchmark_crossroads}

\textbf{Dynamics \enskip}
This benchmark consists of two quadcopters $i\in\{1,2\}$, which each follow the dynamics of Quadcopter4D in \cref{eq:benchmark_quadcopter_dynamics} with $c=0$.
The state is $\x=(p^1_x,v^1_x,p^1_y,v^1_y,p^2_x,v^2_x,p^2_y,v^2_y)$, and the action $\control=(u^1_x,u^1_y,u^2_x,u^2_y)\in\U=[-1,1]^4$ contains the acceleration inputs of both quadcopters.
Quadcopter~1 flies from west to east and quadcopter~2 from south to north, and the additive Gaussian noise acts on the position of each quadcopter perpendicular to its direction of travel:
\[
 \noisedist=\mathcal N\bigl(0,\operatorname{diag}(0,0,0.05^2,0,0.05^2,0,0,0)\bigr).
\]
Writing $P=[-10,10]$ and $V=[-2,2]$, we discretize the dynamics over $\Xgrid=(P\times V\times P\times V)^2\subseteq\X=\R^8$.

\textbf{Reach-avoid specification \enskip}
We define the specification $\tuple{\X_0, \XTarget, \XUnsafe, \horizon}$ using
\begin{align*}
 \X_0 &= \{(-8,0,0,0,0,0,-8,0)\},\\
 \XTarget &= \bigl\{\x\in\Xgrid : (p^1_x,p^1_y)\in[6.5,9.5]\times[-2,1] \text{ and } (p^2_x,p^2_y)\in[-2,1]\times[6.5,9.5]\bigr\},\\
 \horizon &= \infty.
\end{align*}
The unsafe states $\XUnsafe$ consist of $\X\setminus\Xgrid$ and the states in which either quadcopter is inside one of the four blocks in \cref{fig:trajectories} or both quadcopters are in the same $0.5\times0.5$ position cell; we omit a full definition for brevity.
Both quadcopters start at rest at a distance of $8$ from the center, so they must coordinate to cross the intersection without colliding.

\textbf{Abstraction parameters \enskip}
We use the following abstraction parameters:
\begin{itemize}[leftmargin=10pt, itemsep=0pt, topsep=0pt]
    \item State discretization into $N = (40, 8, 40, 8, 40, 8, 40, 8)$ cells per state dimension;
    \item Action discretization into $M = (5, 5, 5, 5)$ inputs per action dimension;
    \item Noise discretization into $Y = (1, 1, 5, 1, 5, 1, 1, 1)$ cells per noise dimension;
    \item State-inflation parameter for the sparse abstraction of $\beta = (3, 1, 3, 1, 3, 1, 3, 1)$ cells;
    \item Number of enabled actions per state in the sparse abstraction of $\kappa = 3^m = 81$;
    \item We use $10$ million steps to train RL policies (same for both PPO and SAC), with networks of $[256, 256]$ hidden units, a goal reward of $+50$, an unsafe and out-of-bounds penalty of $-50$, a per-step penalty of $-0.01$, and a maximum proximity penalty of $-0.1$; during training only, an episode also ends with a penalty of $-50$ when the quadcopters are closer than $1.5$ to each other;
    \item We construct the tube from $300$ RL rollouts (instead of $25{,}000$).
\end{itemize}

\subsubsection{Benchmarks for Q3: neural certificates}
\label{app:benchmark_neural_certificates}

The benchmarks for Q3 are taken directly from~\cite{DBLP:conf/cav/BadingsKJJ25}, so we refer to their appendix for the system dynamics.
For consistency, we repeat the reach-avoid specification and the abstraction parameters.
Each benchmark has a set of initial states $\X_0$ (a union of boxes) instead of a singleton initial state as in \cref{tab:main_results}.
For all four benchmarks, we consider only RL policies trained with PPO, and we terminate RPI once the lower bound on the reach-avoid probability reaches the threshold of $99\%$ verified by the neural certificate.

\textbf{CollisionAvoidance \enskip}
The state $\x=(p_x,p_y)$ is the position in the $(x,y)$-plane, and we discretize the dynamics over $\Xgrid=[-1,1]^2\subseteq\X=\R^2$.
The specification $\tuple{\X_0, \XTarget, \XUnsafe, \horizon}$ uses $\horizon = \infty$ and
\begin{align*}
 \X_0 &= \bigl([-1,-0.9]\times[-0.6,0.6]\bigr)\cup\bigl([0.9,1]\times[-0.6,0.6]\bigr),\\
 \XTarget &= [-0.2,0.2]\times[-0.2,0.2],\\
 \XUnsafe &= \bigl([-0.3,0.3]\times[0.7,1]\bigr)
       \cup\bigl([-0.3,0.3]\times[-1,-0.7]\bigr)
       \cup(\X\setminus\Xgrid). %
\end{align*}
We use the following abstraction parameters:
\begin{itemize}[leftmargin=10pt, itemsep=0pt, topsep=0pt]
    \item State discretization into $N = (50, 50)$ cells per state dimension;
    \item Action discretization into $M = (7, 7)$ inputs per action dimension;
    \item Noise discretization into $Y = (10, 10)$ cells per noise dimension;
    \item State-inflation parameter for the sparse abstraction of $\beta = (2, 2)$ cells;
    \item Number of enabled actions per state in the sparse abstraction of $\kappa = 3^m = 9$;
    \item We use $100{,}000$ steps to train the PPO policy.
\end{itemize}

\textbf{TripleIntegrator \enskip}
The dynamics are discretized over $\Xgrid=[-1,1]^3\subseteq\X=\R^3$.
We define the specification $\tuple{\X_0, \XTarget, \XUnsafe, \horizon}$ with $\horizon = \infty$ and using
\begin{align*}
 \X_0 &= \bigl([-0.25,-0.2]\times[-0.25,-0.2]\times[-0.1,0.1]\bigr)
       \cup\bigl([0.2,0.25]\times[0.2,0.25]\times[-0.1,0.1]\bigr),\\
 \XTarget &= [-0.2,0.2]\times[-0.2,0.2]\times[-0.2,0.2],\\
 \XUnsafe &= \bigl([-1,-0.9]\times[-1,-0.9]\times[-1,0]\bigr)
       \cup\bigl([0.9,1]\times[0.9,1]\times[0,1]\bigr)
       \cup(\X\setminus\Xgrid). %
\end{align*}
We use the following abstraction parameters:
\begin{itemize}[leftmargin=10pt, itemsep=0pt, topsep=0pt]
    \item State discretization into $N = (100, 100, 100)$ cells per state dimension;
    \item Action discretization into $M = (11)$ inputs per action dimension;
    \item Noise discretization into $Y = (10, 10, 10)$ cells per noise dimension;
    \item State-inflation parameter for the sparse abstraction of $\beta = (5, 5, 5)$ cells;
    \item Number of enabled actions per state in the sparse abstraction of $\kappa = 5$;
    \item We use $500{,}000$ steps to train the PPO policy.
\end{itemize}

\textbf{PlanarRobot \enskip}
The state $\x=(p_x,p_y,v)$ describes the position in the $(x,y)$-plane and the speed $v$.
Defining the shorthand $V=[-1,1]$, we discretize the dynamics over $\Xgrid=[-1,1]\times[-1,1]\times V\subseteq\X=\R^3$.
We define the specification $\tuple{\X_0, \XTarget, \XUnsafe, \horizon}$ with $\horizon = \infty$ and using
\begin{align*}
 \X_0 &= [0.4,0.6]\times[-0.8,-0.6]\times[-0.1,0.1],\\
 \XTarget &= [-1,-0.6]\times[0.6,1]\times V,\\
 \XUnsafe &= \bigl([-1,-0.8]\times[-1,0]\times V\bigr)
       \cup\bigl([-0.1,1]\times[0.8,1]\times V\bigr)\\
  &\quad\cup\bigl([0.8,1]\times[0,0.8]\times V\bigr)
       \cup\bigl([-0.4,0]\times[-0.4,0.1]\times V\bigr)
       \cup(\X\setminus\Xgrid). %
\end{align*}
We use the following abstraction parameters:
\begin{itemize}[leftmargin=10pt, itemsep=0pt, topsep=0pt]
    \item State discretization into $N = (50, 50, 50)$ cells per state dimension;
    \item Action discretization into $M = (5, 5)$ inputs per action dimension;
    \item Noise discretization into $Y = (10, 10, 1)$ cells per noise dimension;
    \item State-inflation parameter for the sparse abstraction of $\beta = (2, 2, 2)$ cells;
    \item Number of enabled actions per state in the sparse abstraction of $\kappa = 3^m = 9$;
    \item We use $2$ million steps to train the PPO policy.
\end{itemize}

\textbf{Drone4D \enskip}
The state $\x=(p_x,v_x,p_y,v_y)$ models the position $p$ and velocity $v$ in the $(x,y)$-plane.
Writing $V=[-0.5,0.5]$, we discretize the dynamics over $\Xgrid=[-0.5,0.5]\times V\times[-0.5,0.5]\times V\subseteq\X=\R^4$.
We define the specification $\tuple{\X_0, \XTarget, \XUnsafe, \horizon}$ with $\horizon = \infty$ and using
\begin{align*}
 \X_0 &= [-0.45,-0.35]\times[-0.1,0.1]\times[-0.45,-0.35]\times[0.25,0.35],\\
 \XTarget &= [0.3,0.5]\times V\times[0.3,0.5]\times V,\\
 \XUnsafe &= \bigl([0.2,0.5]\times V\times[-0.5,-0.3]\times V\bigr)
       \cup\bigl([0,0.2]\times V\times[-0.5,-0.1]\times V\bigr)\\
  &\quad\cup\bigl([-0.5,0]\times V\times[0.4,0.5]\times V\bigr)
       \cup(\X\setminus\Xgrid). %
\end{align*}
We use the following abstraction parameters:
\begin{itemize}[leftmargin=10pt, itemsep=0pt, topsep=0pt]
    \item State discretization into $N = (50, 20, 50, 20)$ cells per state dimension;
    \item Action discretization into $M = (5, 5)$ inputs per action dimension;
    \item Noise discretization into $Y = (1, 10, 1, 10)$ cells per noise dimension;
    \item State-inflation parameter for the sparse abstraction of $\beta = (4, 4, 4, 4)$ cells;
    \item Number of enabled actions per state in the sparse abstraction of $\kappa = 3^m = 9$;
    \item We use $1$ million steps to train the PPO policy.
\end{itemize}

\subsection{Further experimental results}
\label{app:experiments_results}

\textbf{Dense abstractions with coarser discretization \enskip}
In this experiment, we test whether the benchmark discretizations in \cref{sec:experiments} were unnecessarily fine-grained to begin with.
We run the dense abstraction baselines reported in \cref{tab:main_results} but restrict the size of the abstract SMDP to match the total number of state-action pairs of the sparse learning-guided abstractions.
We consider two variants:
\begin{enumerate}[leftmargin=*, itemsep=0pt, topsep=0pt]
    \item \textbf{Default actions.} 
    We use the same number of abstract actions as the dense baseline and scale only the number of discrete states per state space dimension, so the total number of state-action pairs matches that of our method in \cref{tab:main_results}.
    \item \textbf{Number of RL actions.}
    We restrict the number of abstract actions to match the number of active actions (hyperparameter $\kappa$ in \cref{algo}). 
    We then use a coarser action discretization of the action space $\U$ into $\kappa$ abstract actions and scale only the number of discrete states per state space dimension, so the total number of state-action pairs matches that of our method in \cref{tab:main_results}.
\end{enumerate}
Note that exactly matching the number of state-action pairs is generally not possible, since our dense abstraction uses a rectangular partition.

We present the results in \cref{tab:fixed_budget_results}.
For the small benchmarks (MountainCar, Pendulum, and Dubins3D), the fixed-budget dense abstractions achieve a good lower bound on the reach-avoid probability.
This is as expected, since the sparse learning-guided abstractions only moderately reduced the number of abstract states and state-action pairs (see \cref{tab:main_results}).
In contrast, for all other benchmarks, the coarser discretizations yield poor and, in most cases, vacuous bounds on the reach-avoid probability.
The only exception is Dubins4D with $9$ abstract actions, which achieves $95.3\%$, still below the medians of $98.7\%$ (PPO) and $99.3\%$ (SAC) of our method in \cref{tab:main_results}.
These results confirm that the fine-grained discretizations used for our benchmarks in \cref{tab:main_results} are necessary to obtain a certified control policy with strong probabilistic reach-avoid guarantees.

\begin{table*}[t!]
\setlength{\tabcolsep}{8pt}
\renewcommand{\arraystretch}{1}
\setlength{\aboverulesep}{0.45ex}
\setlength{\belowrulesep}{0.55ex}
\centering
\caption{State-action dimensions $(d,m)$, abstraction sizes, and reach-avoid probabilities for \emph{dense abstractions with a fixed budget} for the number of state-action pairs.
The budget is chosen to match the size of the learning-guided abstractions in \cref{tab:main_results} as closely as possible.
\emph{`Default actions'} uses the original action grid of the dense abstraction, whereas \emph{`num. RL actions'} uses the same number of actions per state (listed in the respective column) as our learning-guided abstractions in \cref{tab:main_results}.}
\label{tab:fixed_budget_results}

\resizebox{\textwidth}{!}{%
\begin{tabular}{llll rrr r}
\toprule
\multirow{2}{*}{\textbf{Benchmark}} & \multirow{2}{*}{$d$} & \multirow{2}{*}{$m$} & \multirow{2}{*}{\textbf{Method}} & \multicolumn{3}{c}{\textbf{Abstraction size}} & \multicolumn{1}{c}{\textbf{Reach-avoid prob.}} \\
\cmidrule(lr){5-7} \cmidrule(lr){8-8}
& & & & $|\S|$ & $|\A(s)|$ & $|\S| \cdot |\A(s)|$ & $\satprob^\star_{s_0}$ %
\\
\midrule
\multirow{2}{*}{\textbf{MountainCar}} & \multirow{2}{*}{2} & \multirow{2}{*}{1}
 & Dense (default actions) & $3.7 \times 10^4$ & $3$ & $1.1 \times 10^5$ & $0.964$ %
 \\
 & & & Dense (num. RL actions) & $3.7 \times 10^4$ & $3$ & $1.1 \times 10^5$ & $0.964$ %
 \\
\midrule
\multirow{2}{*}{\textbf{Pendulum}} & \multirow{2}{*}{2} & \multirow{2}{*}{1}
 & Dense (default actions) & $2.9 \times 10^4$ & $11$ & $3.2 \times 10^5$ & $0.987$ %
 \\
 & & & Dense (num. RL actions) & $6.4 \times 10^4$ & $5$ & $3.2 \times 10^5$ & $0.990$ %
 \\
\midrule
\multirow{2}{*}{\textbf{Dubins3D}} & \multirow{2}{*}{3} & \multirow{2}{*}{2}
 & Dense (default actions) & $1.0 \times 10^5$ & $25$ & $2.6 \times 10^6$ & $0.978$ %
 \\
 & & & Dense (num. RL actions) & $2.9 \times 10^5$ & $9$ & $2.6 \times 10^6$ & $0.991$ %
 \\
\midrule
\multirow{2}{*}{\textbf{CartPole}} & \multirow{2}{*}{4} & \multirow{2}{*}{1}
 & Dense (default actions) & $8.1 \times 10^6$ & $41$ & $3.3 \times 10^8$ & $0.000$ %
 \\
 & & & Dense (num. RL actions) & $1.6 \times 10^7$ & $21$ & $3.3 \times 10^8$ & $0.000$ %
 \\
\midrule
\multirow{2}{*}{\textbf{Dubins4D}} & \multirow{2}{*}{4} & \multirow{2}{*}{2}
 & Dense (default actions) & $8.4 \times 10^5$ & $25$ & $2.1 \times 10^7$ & $0.000$ %
 \\
 & & & Dense (num. RL actions) & $2.3 \times 10^6$ & $9$ & $2.1 \times 10^7$ & $0.953$ %
 \\
\midrule
\multirow{2}{*}{\textbf{Quadcopter4D}} & \multirow{2}{*}{4} & \multirow{2}{*}{2}
 & Dense (default actions) & $3.6 \times 10^4$ & $25$ & $9.0 \times 10^5$ & $0.000$ %
 \\
 & & & Dense (num. RL actions) & $9.0 \times 10^4$ & $9$ & $8.1 \times 10^5$ & $0.001$ %
 \\
\midrule
\multirow{2}{*}{\shortstack[l]{\textbf{Quadcopter4D}\\(+batt.+damp.)}} & \multirow{2}{*}{5} & \multirow{2}{*}{2}
 & Dense (default actions) & $4.6 \times 10^5$ & $25$ & $1.2 \times 10^7$ & $0.000$ %
 \\
 & & & Dense (num. RL actions) & $4.6 \times 10^5$ & $25$ & $1.2 \times 10^7$ & $0.000$ %
 \\
\midrule
\multirow{2}{*}{\textbf{Quadcopter6D}} & \multirow{2}{*}{6} & \multirow{2}{*}{3}
 & Dense (default actions) & $6.6 \times 10^5$ & $125$ & $8.2 \times 10^7$ & $0.000$ %
 \\
 & & & Dense (num. RL actions) & $2.7 \times 10^6$ & $27$ & $7.4 \times 10^7$ & $0.000$ %
 \\
\midrule
\multirow{2}{*}{\shortstack[l]{\textbf{Quadcopter6D}\\(+battery)}} & \multirow{2}{*}{7} & \multirow{2}{*}{3}
 & Dense (default actions) & $7.2 \times 10^6$ & $125$ & $9.0 \times 10^8$ & $0.000$ %
 \\
 & & & Dense (num. RL actions) & $3.6 \times 10^7$ & $27$ & $9.7 \times 10^8$ & $0.000$ %
 \\
\midrule
\multirow{2}{*}{\textbf{Crossroads}} & \multirow{2}{*}{8} & \multirow{2}{*}{4}
 & Dense (default actions) & $4.1 \times 10^6$ & $625$ & $2.6 \times 10^9$ & $0.000$ %
 \\
 & & & Dense (num. RL actions) & $3.3 \times 10^7$ & $81$ & $2.7 \times 10^9$ & $0.000$ %
 \\
\bottomrule
\end{tabular}%
}
\end{table*}

\textbf{Detailed results for Q2: Abstraction improvement loop \enskip}
In \cref{tab:ablation_stacked}, we present the complete results for Q2 in \cref{sec:experiments}. 
For the Dubins3D and Quadcopter4D benchmarks, and using PPO (with $5$ seeds) to train the RL policy, we report the mean reach-avoid probability over the seeds from a fixed initial state $s_0$, for different choices of the tube extraction parameters $\beta$ and $\kappa$. 

\begin{figure}[t!]
\centering

\begin{minipage}{0.4\textwidth}
    \centering
    \includegraphics[width=\linewidth]{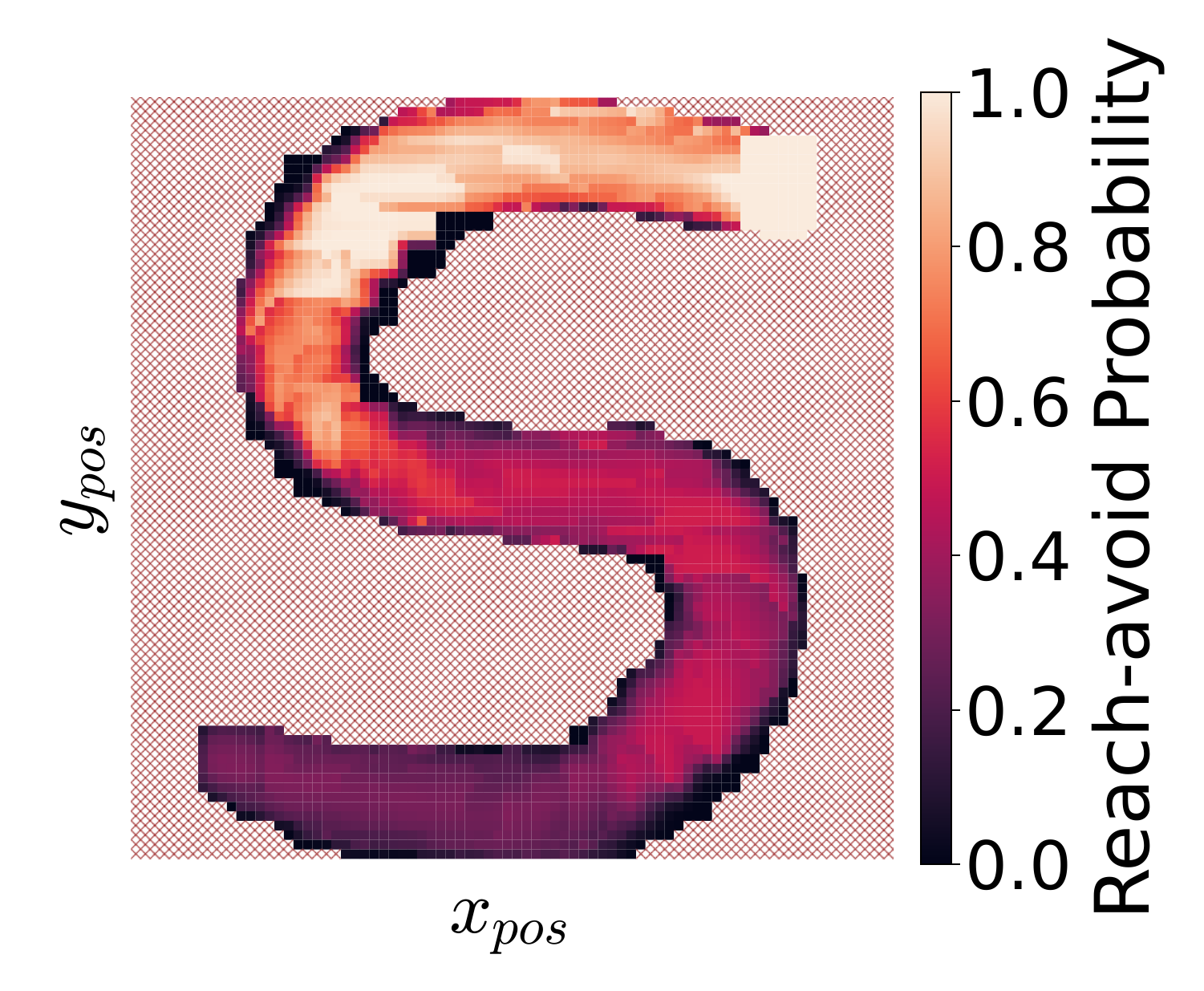}
    \\[-0.5em]
    $\beta = (2,1,2,1)$
\end{minipage}
\hspace{1cm}
\begin{minipage}{0.4\textwidth}
    \centering
    \includegraphics[width=\linewidth]{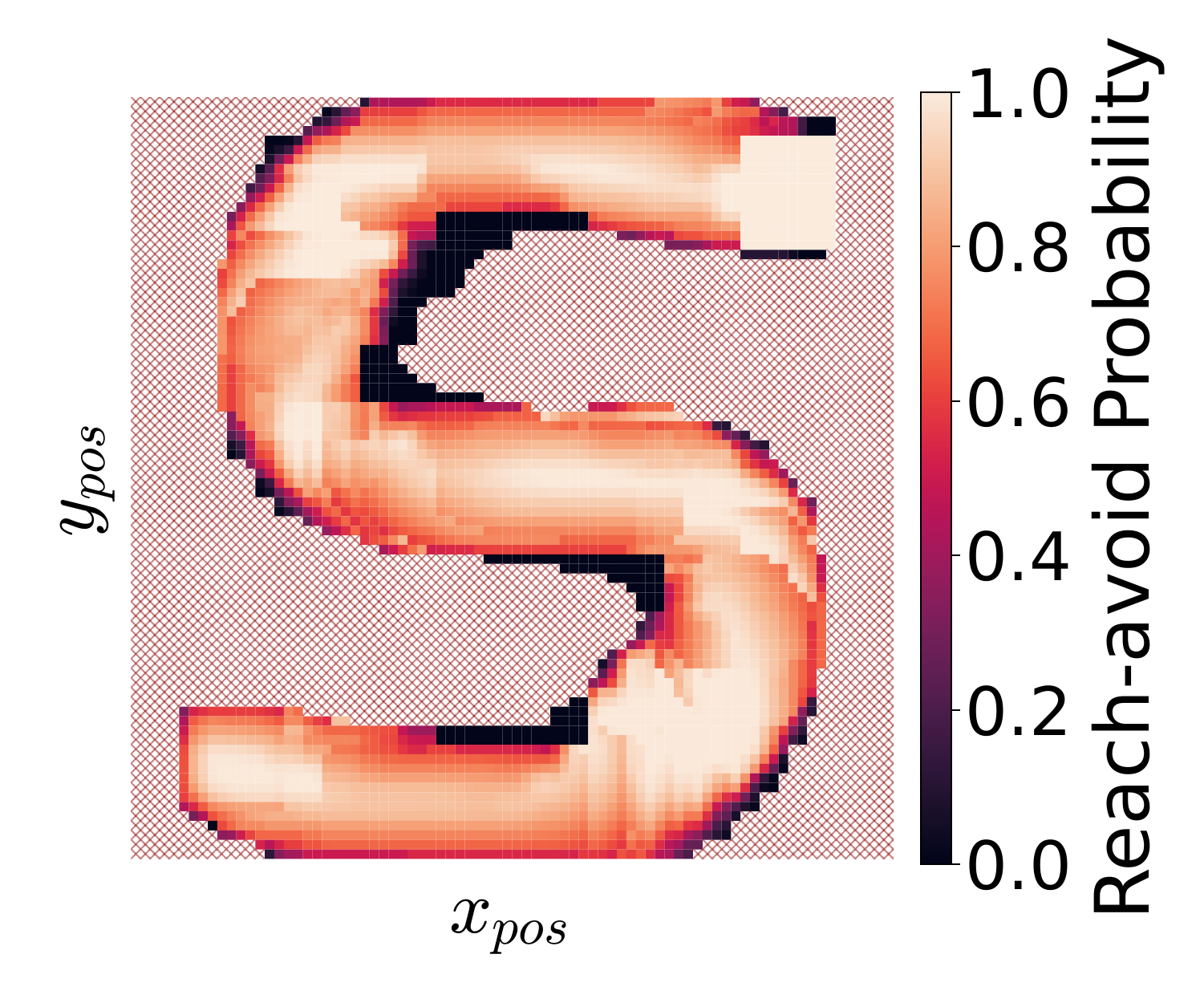}
    \\[-0.5em]
    $\beta = (4,2,4,2)$
\end{minipage}
\hfill

\caption{Heatmaps of the reach-avoid probabilities for Quadcopter4D from all initial states in the active state set $\Sact$ (averaged over all velocity cells), for $\kappa = 9$ and different $\beta$. 
Hatched cells are not in $\Sact$ and are merged into the unsafe sink $s_\out$; the light square in the top right is the target set.}
\label{fig:Q2_heatmaps}
\end{figure}

Increasing $\beta$ or $\kappa$ can sometimes yield a large increase in reach-avoid probability, for example, when increasing $\beta$ from $(2,1,2,1)$ to $(4,2,4,2)$ for Quadcopter4D at $\kappa = 9$.
In this particular example, the tube for $\beta = (2,1,2,1)$ is too thin to produce a policy that keeps the system within the active subset of the state space under the worst-case abstract dynamics.
More specifically, the successor state sets (as defined in \cref{eq:successors}) span three cells in the position dimension, meaning the worst-case abstract dynamics can push the system to the outside of the tube by one cell per time step.
On the other hand, at $\beta = (4,2,4,2)$, the tube is thick enough so that a policy can recover from this worst-case behavior, by choosing actions that bring the state back to the center of the tube.
The heatmaps for the reach-avoid probability in \cref{fig:Q2_heatmaps} confirm this behavior: at $(2,1,2,1)$, much probability mass is lost when navigating around the two corners, leading to a poor reach-avoid probability in the initial state.

\begin{table}[t!]
\setlength{\tabcolsep}{8pt}
\renewcommand{\arraystretch}{0.85}
\setlength{\aboverulesep}{0.35ex}
\setlength{\belowrulesep}{0.45ex}
\centering
\caption{Reach-avoid probability $\satprob^\star_{s_0}$ (average over 5 seeds, rounded down) across varying state-inflation parameters ($\beta$) and numbers of active actions per state ($\kappa = |\A(s)|$). Highlighted values denote the values used in \cref{tab:main_results}.}
\label{tab:ablation_stacked}

\textbf{Dubins3D} ($d=3, \, m=2$) \\[0.5ex]
\begin{tabular}{c rrrrr}
\toprule
\multirow{2}{*}{\textbf{State-inflation ($\beta$})} & \multicolumn{5}{c}{\textbf{Active actions per state} ($\kappa = |\A(s)|$)} \\
\cmidrule(lr){2-6}
& $1$ & $4$ & \cellcolor{hlcell}$9$ & $16$ & $25$ \\
\midrule
$(1,1,1)$                     & $0.000$ & $0.002$ & $0.965$ & $0.972$ & $0.974$ \\
$(3,3,3)$                     & $0.000$ & $0.174$ & $0.990$ & $0.991$ & $0.991$ \\
\cellcolor{hlcell}$(5,5,5)$   & $0.000$ & $0.231$ & $0.993$ & $0.993$ & $0.993$ \\
$(7,7,7)$                     & $0.000$ & $0.246$ & $0.993$ & $0.993$ & $0.993$ \\
\bottomrule
\end{tabular}

\vspace{1.5ex}

\textbf{Quadcopter4D} ($d=4, \, m=2$) \\[0.5ex]
\begin{tabular}{c rrrrr}
\toprule
\multirow{2}{*}{\textbf{State-inflation ($\beta$})} & \multicolumn{5}{c}{\textbf{Active actions per state} ($\kappa = |\A(s)|$)} \\
\cmidrule(lr){2-6}
& $1$ & $4$ & \cellcolor{hlcell}$9$ & $16$ & $25$ \\
\midrule
$(1,1,1,1)$                   & $0.000$ & $0.000$ & $0.006$ & $0.012$ & $0.012$ \\
$(2,1,2,1)$                   & $0.000$ & $0.000$ & $0.334$ & $0.476$ & $0.477$ \\
\cellcolor{hlcell}$(4,2,4,2)$ & $0.000$ & $0.000$ & $0.985$ & $0.993$ & $0.993$ \\
$(6,3,6,3)$                   & $0.000$ & $0.000$ & $0.992$ & $0.993$ & $0.993$ \\
\bottomrule
\end{tabular}
\end{table}

\phantomsection\label{app:experiments_Q4}%
\textbf{Details for Q4: Size of initial state set \enskip}
For Q4 in \cref{sec:experiments}, we use the Quadcopter4D benchmark from \cref{app:benchmark_Quadcopter4D} with the same dynamics, target set, obstacles, and abstraction parameters, but we replace the singleton initial state set $\X_0 = \{(-15,0.01,-15,0.01)\}$ by the parameterized box
\begin{equation*}
    \X_0(w) = \big[-14.75 - \tfrac{w}{2},\, -14.75 + \tfrac{w}{2}\big]
        \times [-0.8,\, 1.2]
        \times \big[-14.75 - \tfrac{w}{2},\, -14.75 + \tfrac{w}{2}\big]
        \times [-0.8,\, 1.2].
\end{equation*}
Thus, $\X_0(w)$ has width $w$ in both position coordinates $p_x$ and $p_y$, and a fixed width of $2$ in both velocity coordinates $v_x$ and $v_y$, and it is centered at $(-14.75, 0.2, -14.75, 0.2)$, which is the center of the partition cell that contains the original initial state.
We consider the widths $w \in \{1.5, 2.5, \ldots, 9.5\}$.
Since the partition cells have width $0.5$ in the position coordinates and $0.4$ in the velocity coordinates, the bounds of $\X_0(w)$ coincide with cell boundaries.
Hence, $\X_0(w)$ is exactly the union of $(2w)^2 \cdot 25$ cells ($2w$ partition cells in each position coordinate and $5$ cells in each velocity coordinate), thus ranging from $225$ cells for $w = 1.5$, to $9\,025$ cells for $w = 9.5$.
For each $w$, we run our approach with PPO and SAC for $5$ random seeds each, and the dense baseline once (which is deterministic).

For Dubins4D, we use the benchmark from \cref{app:benchmark_dubins4d} with the same dynamics, target set, obstacles, and abstraction parameters, but we replace the singleton initial set $\X_0 = \{(-3, 2, \pi/2, 0)\}$ with
\begin{equation*}
    \X_0(w) = \big[-2.9 - \tfrac{w}{2},\, -2.9 + \tfrac{w}{2}\big]
        \times \big[2.1 - \tfrac{w}{2},\, 2.1 + \tfrac{w}{2}\big]
        \times [0.46\pi,\, 0.56\pi]
        \times [-0.02,\, 0.03].
\end{equation*}
Thus, $\X_0(w)$ has width $w$ in both position coordinates $p_x$ and $p_y$ and a fixed width in the heading $\theta$ and speed $v$, and it is centered at $(-2.9, 2.1, 0.51\pi, 0.005)$, the center of the partition cell that contains the original initial state.
We consider the widths $w \in \{0.6, 1.0, \ldots, 2.6\}$.
Since the partition cells have width $0.2$ in both position coordinates, $\pi/50$ in the heading, and $0.01$ in the speed, the bounds of $\X_0(w)$ coincide with cell boundaries in the partition.
Hence, $\X_0(w)$ is exactly the union of $(5w)^2 \cdot 25$ cells ($5w$ cells in each position coordinate and $5$ cells in both the heading and speed), thus ranging from $225$ cells for $w = 0.6$, to $4\,225$ cells for $w = 2.6$.
For both benchmarks, the rollouts may not visit every cell of $\X_0(w)$, so we additionally add all cells intersecting $\X_0(w)$ to the visited states $\Svis$ before inflating them into $\Sact$.

The experiments for Q4 consist of $99$ runs for Quadcopter4D (PPO and SAC with $5$ seeds each, plus the dense baseline, for each of the $9$ widths $w$) and $60$ runs for Dubins4D (PPO and SAC with $5$ seeds each, for each of the $6$ widths $w$).
We do not run the dense baseline for Dubins4D, as it does not fit into memory.
We use the same termination criterion for robust policy iteration (RPI) as for Q1 and Q2 (see \cref{app:hyperparameters}): RPI stops once the lower and upper bounds on $\min_{s_0 \in \S_0} V(s_0)$ (for the sparse abstractions, with $\widehat\S_0$ in place of $\S_0$) differ by less than $\varepsilon = 10^{-3}$.

\subsubsection{Exploratory comparison to RRT-based tube construction}
In principle, our framework is compatible with algorithms other than RL for finding a promising tube in state-action space, such as sampling-based planning. 
We leave a systematic comparison of many possible variants for future work and instead provide preliminary results using \emph{rapidly exploring random trees} (RRT)~\citep{lavalle1998rapidly}.
Specifically, we use a dynamics-aware version of RRT, called kinodynamic RRT~\citep{DBLP:journals/ijrr/LaValleK01}. 
We omit the rewiring of RRT$^\star$~\citep{DBLP:journals/ijrr/KaramanF11,DBLP:conf/icra/WebbB13} as it requires solving a two-point boundary value problem at each rewiring step and is thus computationally expensive for nonlinear or constrained dynamics.

\textbf{Setup \enskip}
We implement kinodynamic RRT in Python using JAX. At each iteration, kinodynamic RRT expands the search tree by selecting up to 16 existing nodes and, from each, randomly picking 16 control inputs and simulating the dynamics under those inputs and a sampled noise realization.
Because the algorithm only uses single noise realizations, paths tend to get too close to state-space boundaries and obstacles. 
To mitigate this, we inflate the obstacles and add safety margins to the state-space boundaries. 
A plan returned by RRT is a (single) finite sequence of states and inputs rather than a policy $\policy_\RL \colon \X \to \U$.
The active states $\Sact$ are all cells within $\beta$ cells of the planned state trajectory.
For RRT, it is not immediately clear which $\kappa$ actions to enable in each abstract state (as we did with the RL policy $\policy_\RL$).
Thus, we keep all abstract actions enabled in all abstract states.

\begin{figure}[b!]
\centering
\begin{minipage}{0.42\textwidth}
    \centering
    \includegraphics[width=\linewidth]{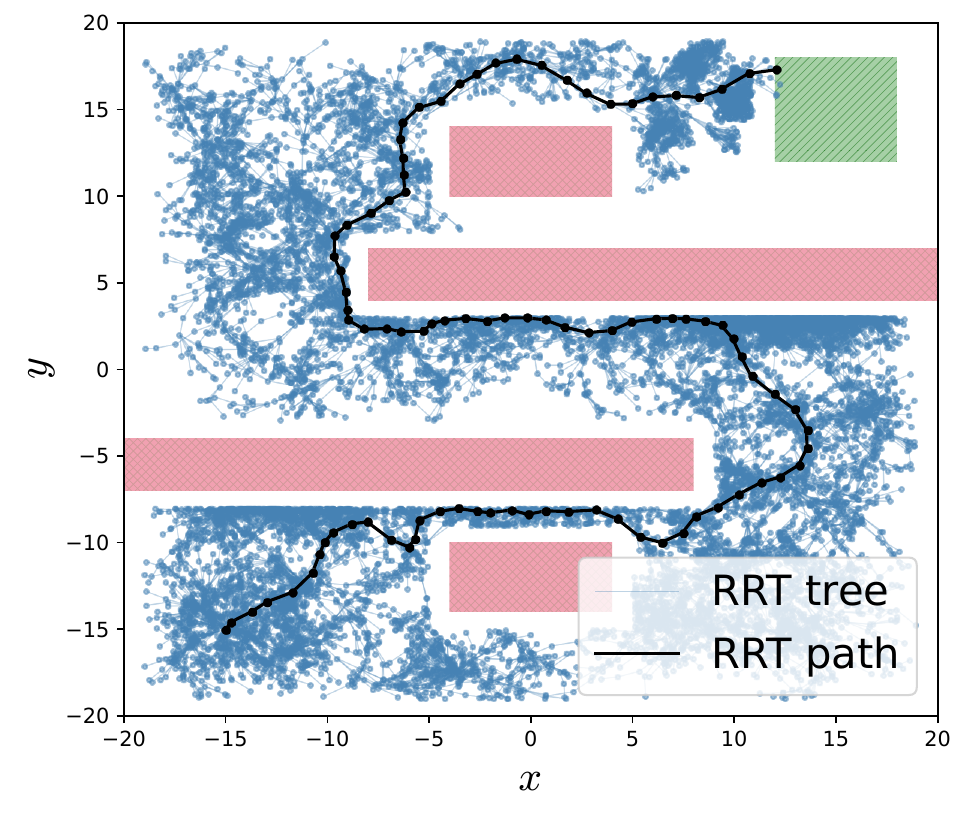}
\end{minipage}
\hspace{0.3cm}
\begin{minipage}{0.42\textwidth}
    \centering
    \includegraphics[width=\linewidth]{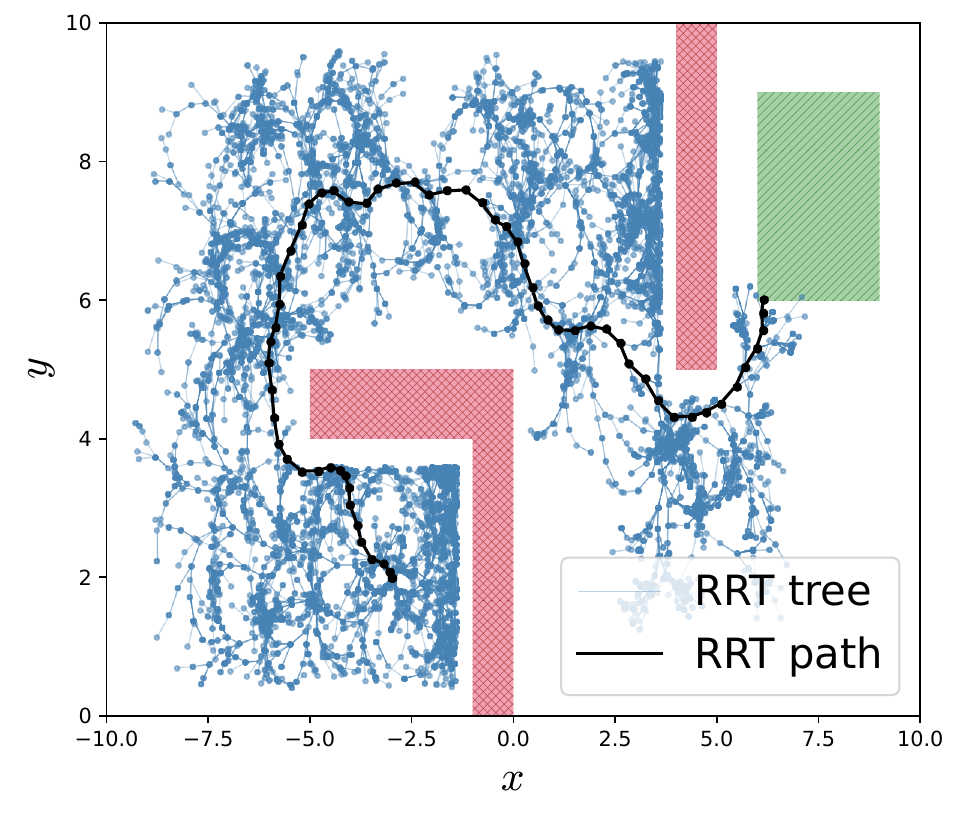}
\end{minipage}%
\caption{RRT trees for Quadcopter4D (left) and Dubins4D (right), with the returned path shown in black.
In Quadcopter4D, RRT underestimates the risk and chooses the narrow path around the first~obstacle.}
\label{fig:RRT}
\end{figure}

\textbf{Results \enskip}
We use kinodynamic RRT to construct tubes for Quadcopter4D and Dubins4D and provide the results in Tables~\ref{tab:rrt-Quadcopter4D} and~\ref{tab:rrt-dubins4d}, respectively. 
For each benchmark and across different state-inflation parameters $\beta$, we report the abstraction size averaged over five seeds, and the minimum, median, and maximum reach-avoid probability over these seeds. 
On both benchmarks, the RRT-based abstractions are larger than those obtained with RL, to reach comparable reach-avoid probabilities.
Because RRT plans for a single noise realization, it selects the narrower path around the first obstacle in Quadcopter4D (see \cref{fig:RRT}), resulting in a low reach-avoid probability of only about $69\%$ even for the largest state-inflation tested.
On Dubins4D, increasing the inflation does yield reach-avoid probabilities of about $99\%$, but at the cost of a larger abstraction than with RL.

\textbf{Discussion \enskip}
We believe that the low reach-avoid probabilities for RRT are caused by a \emph{misalignment} between the tubes obtained with RRT and the robust dynamics in the abstract model.
Specifically, as depicted earlier in \cref{fig:Q2_heatmaps}, it is crucial that, under the worst-case abstract dynamics, the system can stay close to the center of the tube.
When RL rollouts are used, the tube inherently contains paths that are feasible under some policy on the continuous system, and the inflation accounts for additional conservatism in the abstraction.
By contrast, tubes obtained from RRT are derived from a sequence of inputs (and not a policy) under some noise realization.
As a result, the RRT-based tubes generally require a higher state-inflation $\beta$, leading to larger abstractions (as observed in \cref{tab:rrt-dubins4d}).
Furthermore, not accounting for multiple noise realizations means RRT-based tubes underestimate risk: in Quadcopter4D, the RRT tube chooses the narrow corridor, which (under the current abstraction parameters) would even lead to a poor bound on the reach-avoid probability with the dense baseline.
These results suggest that an RL-based approach is beneficial compared to path-planning algorithms.
Nevertheless, more systematic experiments with other variants such as LQR-trees~\citep{DBLP:journals/ijrr/TedrakeMTR10} are needed to further validate these results.

\begin{table}[b!]

\setlength{\tabcolsep}{5.5pt}
\renewcommand{\arraystretch}{0.8}

    \centering
    \caption{Results for kinodynamic RRT and our RL-based approach on Quadcopter4D. Abstraction sizes are averages over 5 seeds; the reach-avoid probabilities are the minimum, median, and maximum over the seeds, rounded down.}
    \label{tab:rrt-Quadcopter4D}
    \resizebox{\textwidth}{!}{%
    \small
    \begin{tabular}{@{}llrrrrrrr@{}}
        \toprule
        \textbf{Method}
        & \textbf{State-inflation} ($\beta$)
        & \textbf{Trajectories}
        & \multicolumn{3}{c}{\textbf{Abstraction size}}
        & \multicolumn{3}{c}{\textbf{Reach-avoid prob.} $\satprob^\star_{s_0}$} \\
        \cmidrule(lr){4-6} \cmidrule(lr){7-9}
        & & & $|\S|$ & $|\A(s)|$ & $|\S| \cdot |\A(s)|$
        & Min & Median & Max \\
        \midrule
        \multirow{5}{*}{RRT}
        & $(4,2,4,2)$ & 1 & $4.7 \times 10^{4}$ & 25 & $1.2 \times 10^{6}$ & $0.000$ & $0.000$ & $0.000$ \\
        & $(5,3,5,3)$ & 1 & $8.8 \times 10^{4}$ & 25 & $2.2 \times 10^{6}$ & $0.085$ & $0.180$ & $0.351$ \\
        & $(6,4,6,4)$ & 1 & $1.4 \times 10^{5}$ & 25 & $3.5 \times 10^{6}$ & $0.543$ & $0.632$ & $0.659$ \\
        & $(7,5,7,5)$ & 1 & $2.0 \times 10^{5}$ & 25 & $4.9 \times 10^{6}$ & $0.655$ & $0.685$ & $0.690$ \\
        & $(8,6,8,6)$ & 1 & $2.6 \times 10^{5}$ & 25 & $6.4 \times 10^{6}$ & $0.687$ & $0.691$ & $0.691$ \\
        \midrule
        RL (PPO) & $(4,2,4,2)$ & $25\,000$ & $9.4 \times 10^{4}$ & 9 & $8.5 \times 10^{5}$ & $0.963$ & $0.990$ & $0.991$ \\
        RL (SAC) & $(4,2,4,2)$ & $25\,000$ & $8.7 \times 10^{4}$ & 9 & $7.8 \times 10^{5}$ & $0.976$ & $0.981$ & $0.991$ \\
        \bottomrule
    \end{tabular}
    }
\end{table}

\begin{table}[b!]

\setlength{\tabcolsep}{5.5pt}
\renewcommand{\arraystretch}{0.8}

    \centering
    \caption{Results for kinodynamic RRT and our RL-based approach on Dubins4D. Abstraction sizes are averages over 5 seeds; the reach-avoid probabilities are the minimum, median, and maximum over the seeds, rounded down.}
    \label{tab:rrt-dubins4d}
    \resizebox{\textwidth}{!}{%
    \small
    \begin{tabular}{@{}llrrrrrrr@{}}
        \toprule
        \textbf{Method}
        & \textbf{State-inflation} ($\beta$)
        & \textbf{Trajectories}
        & \multicolumn{3}{c}{\textbf{Abstraction size}}
        & \multicolumn{3}{c}{\textbf{Reach-avoid prob.} $\satprob^\star_{s_0}$} \\
        \cmidrule(lr){4-6} \cmidrule(lr){7-9}
        & & & $|\S|$ & $|\A(s)|$ & $|\S| \cdot |\A(s)|$
        & Min & Median & Max \\
        \midrule
        \multirow{6}{*}{RRT}
        & $(5,5,5,5)$ & 1 & $3.9 \times 10^{5}$ & 25 & $9.8 \times 10^{6}$ & $0.000$ & $0.000$ & $0.000$ \\
        & $(6,6,6,6)$ & 1 & $6.1 \times 10^{5}$ & 25 & $1.5 \times 10^{7}$ & $0.001$ & $0.018$ & $0.214$ \\
        & $(7,7,7,7)$ & 1 & $8.8 \times 10^{5}$ & 25 & $2.2 \times 10^{7}$ & $0.212$ & $0.320$ & $0.727$ \\
        & $(8,8,8,8)$ & 1 & $1.2 \times 10^{6}$ & 25 & $3.0 \times 10^{7}$ & $0.713$ & $0.859$ & $0.952$ \\
        & $(9,9,9,9)$ & 1 & $1.6 \times 10^{6}$ & 25 & $4.0 \times 10^{7}$ & $0.930$ & $0.974$ & $0.990$ \\
        & $(10,10,10,10)$ & 1 & $2.1 \times 10^{6}$ & 25 & $5.2 \times 10^{7}$ & $0.981$ & $0.993$ & $0.995$ \\
        \midrule
        RL (PPO) & $(5,5,5,5)$ & $25\,000$ & $2.3 \times 10^{6}$ & 9 & $2.1 \times 10^{7}$ & $0.904$ & $0.987$ & $0.992$ \\
        RL (SAC) & $(5,5,5,5)$ & $25\,000$ & $1.7 \times 10^{6}$ & 9 & $1.5 \times 10^{7}$ & $0.986$ & $0.993$ & $0.994$ \\
        \bottomrule
    \end{tabular}
    }
\end{table}

\end{document}

%% file: math_commands.tex
\usepackage{amsmath,amsfonts,bm}

\def\eqref#1{equation~\ref{#1}}

\def\1{\bm{1}}

\DeclareMathAlphabet{\mathsfit}{\encodingdefault}{\sfdefault}{m}{sl}
\SetMathAlphabet{\mathsfit}{bold}{\encodingdefault}{\sfdefault}{bx}{n}

\newcommand{\R}{\mathbb{R}}

\DeclareMathOperator*{\argmax}{arg\,max}

%% file: ancillary/include.tex
\usepackage{algorithm}
\usepackage{algpseudocode}
\usepackage[table]{xcolor}
\definecolor{hlcell}{gray}{0.88}

\crefname{equation}{Eq.}{Eqs.}
\crefname{pluralequation}{Eqs.}{Eqs.}

\crefname{algorithm}{Algorithm}{Algorithm}

\crefname{figure}{Fig.}{Figs.}
\crefname{pluralfigure}{Figs.}{Figs.}

\crefname{section}{Sect.}{Sects.}
\crefname{pluralsection}{Sects.}{Sects.}

\crefname{table}{Table}{Tables}
\crefname{pluraltable}{Tables}{Tables}

\crefname{definition}{Def.}{Defs.}
\crefname{pluraldefinition}{Defs.}{Defs.}

\crefname{theorem}{Theorem}{Theorems}
\crefname{pluraltheorem}{Theorems}{Theorems}

\crefname{lemma}{Lemma}{Lemmas}
\crefname{plurallemma}{Lemmas}{Lemmas}

\crefname{example}{Example}{Examples}
\crefname{pluralexample}{Examples}{Examples}

\crefname{problem}{Problem}{Problems}
\crefname{pluralproblem}{Problems}{Problems}

\crefname{problemBold}{Problem}{Problems}
\crefname{pluralproblemBoldm}{Problems}{Problems}

\crefname{assumption}{Assumption}{Assumptions}
\crefname{pluralassumption}{Assumptions}{Assumptions}

\crefname{remark}{Remark}{Remarks}
\crefname{pluralremark}{Remarks}{Remarks}

\crefname{proposition}{Proposition}{Propositions}
\crefname{pluralproposition}{Propositions}{Propositions}

\crefname{property}{Property}{Properties}
\crefname{pluralproperty}{Properties}{Properties}

\crefname{corollary}{Corollary}{Corollaries}
\crefname{pluralcorollary}{Corollaries}{Corollaries}

\crefname{appendix}{App.}{Apps.}
\crefname{pluralappendix}{Apps.}{Apps.}
\Crefname{appendix}{App.}{Apps.}

\usepackage{fontawesome5}

\newcommand{\tuple}[1]{\langle #1 \rangle}

\newcommand{\Prob}{\mathbb{P}}

\newcommand{\N}{\mathbb{N}}
\newcommand{\Nzero}{\N_0}
\newcommand{\distr}[1]{\ensuremath{\Delta(#1)}}

\newcommand*{\dtss}{\ensuremath{\mathcal{D}}}
\newcommand*{\DTSS}{\ensuremath{\tuple{\X, \U, \Noise, \noisedist, \dynamics}}}
\newcommand{\x}{\mathbf{x}}
\newcommand{\state}{\x}
\newcommand{\control}{\mathbf{u}}
\newcommand{\policy}{\pi}
\newcommand{\noise}{\omega}
\newcommand{\noisedist}{\mu}
\newcommand{\X}{\mathcal{X}}
\newcommand{\grid}{\mathrm{grid}}
\newcommand{\Xgrid}{\X_\grid}
\newcommand{\U}{\mathcal{U}}
\newcommand{\Noise}{\Omega}
\newcommand{\NoiseGrid}{\Noise_\grid}
\newcommand{\dynamics}{f}

\newcommand{\RL}{\mathrm{RL}}

\renewcommand{\S}{\mathcal{S}}
\newcommand{\A}{\mathcal{A}}
\newcommand{\transfun}{P}

\newcommand{\smdp}{\mathcal{M}}
\newcommand{\SMDP}{\tuple{\S, \A, \transfun}} %
\newcommand{\policyFin}{\sigma}
\newcommand{\adversary}{\tau}
\newcommand{\Adversaries}{\mathcal{T}}

\newcommand{\out}{\mathrm{out}}

\newcommand{\satprob}{\mathrm{Pr}}
\newcommand*{\XTarget}{\X_T}
\newcommand*{\XUnsafe}{\X_U}
\newcommand*{\threshold}{\rho}
\newcommand*{\horizon}{H}

\newcommand*{\STarget}{\S_T}
\newcommand*{\SUnsafe}{\S_U}

\newcommand*{\cell}{C}
\newcommand*{\AbsF}{R}

\newcommand*{\interface}{I}      %

\newcommand*{\J}{\mathcal{J}}    %
\newcommand*{\Succ}{\operatorname{Succ}}    %

\providecommand{\Sact}{\S_{\mathrm{act}}}
\providecommand{\Sacti}[1]{\S_{\mathrm{act},#1}}
\providecommand{\Aact}{\A_{\mathrm{act}}}
\providecommand{\Aacti}[1]{\A_{\mathrm{act},#1}}
\providecommand{\Svis}{\S_{\mathrm{vis}}}
\newcommand*{\tube}{\mathbb{T}}

\usepackage[most]{tcolorbox}

\tcolorboxenvironment{problem}{
    enhanced,
    breakable,
    colback=teal!3,
    colframe=teal!10!black,
    boxrule=0.7pt,
    arc=1mm,
    left=1pt,
    right=1pt,
    top=1pt,
    bottom=1pt,
    before skip=5pt,
    after skip=5pt
}

%% file: figures/overview.tex
\def\figscale{0.8}
\def\boxwidth{3.8cm}
\def\boxheight{3.6cm}
\def\imageheight{2.4cm}
\def\boxsep{2.3cm}
\def\inputsep{0.5cm}
\def\boxpadding{1.2mm}

\begin{tikzpicture}[
    >=stealth,
    font=\small,
    scale=\figscale,
    transform shape,
    imagebox/.style={
        draw=gray!50,
        line width=1pt,
        rounded corners=1.5mm,
        inner sep=\boxpadding
    }
]

\node[imagebox] (rl) {
    \begin{minipage}[c][\boxheight][t]{\boxwidth}
        \centering
        \textbf{Reinforcement learning on continuous MDP}

        \vspace{1mm}

        \includegraphics[
            width=\boxwidth,
            height=\imageheight,
            keepaspectratio
        ]{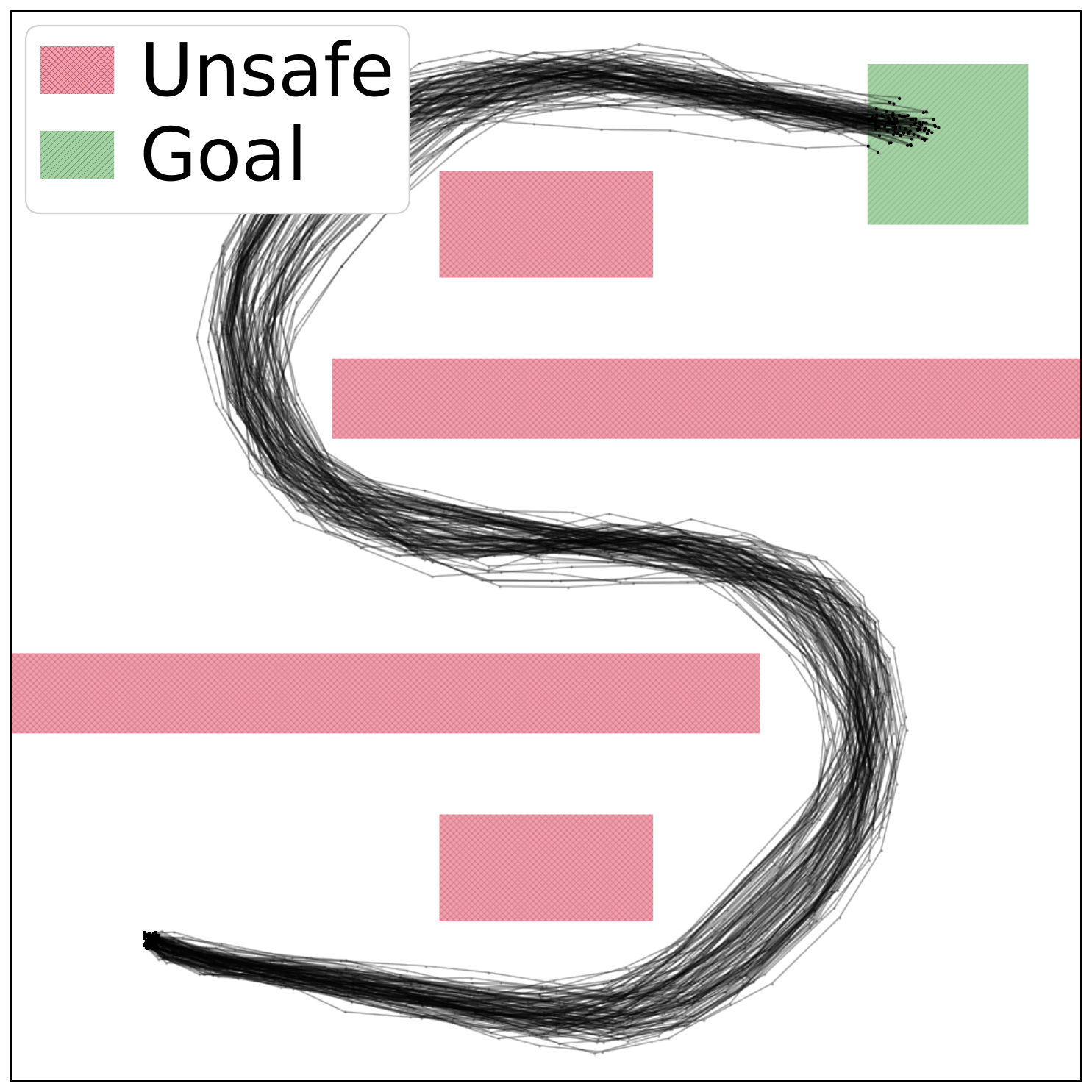}

        \vspace{0mm}

        Untrusted RL policy $\pi_\text{RL}$
    \end{minipage}
};

\node[imagebox, right=\boxsep of rl] (abs) {
    \begin{minipage}[c][\boxheight][t]{\boxwidth}
        \centering
        \textbf{Sparse SMDP abstraction}

        \vspace{1mm}

        \includegraphics[
            width=\boxwidth,
            height=\imageheight,
            keepaspectratio
        ]{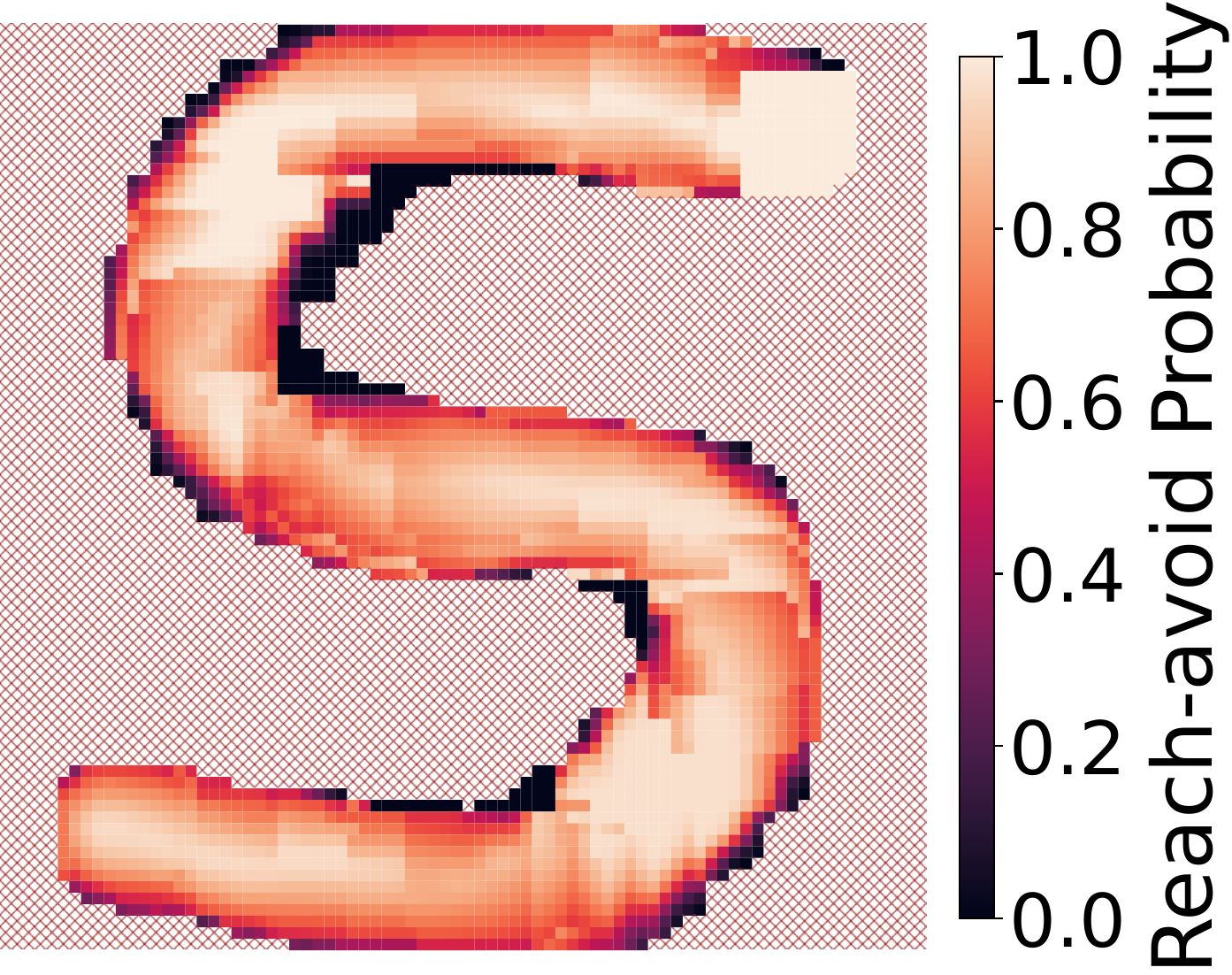}

        \vspace{-0mm}
        Optimal SMDP policy $\policyFin^\star$
        \\
        Reach-avoid probability $\satprob^{\policyFin^\star}$
    \end{minipage}
};

\node[imagebox, right=\boxsep of abs] (out) {
    \begin{minipage}[c][\boxheight][t]{\boxwidth}
        \centering
        \textbf{Deploy verified policy $\policy$ on continuous MDP}

        \vspace{1mm}

        \includegraphics[
            width=\boxwidth,
            height=\imageheight,
            keepaspectratio
        ]{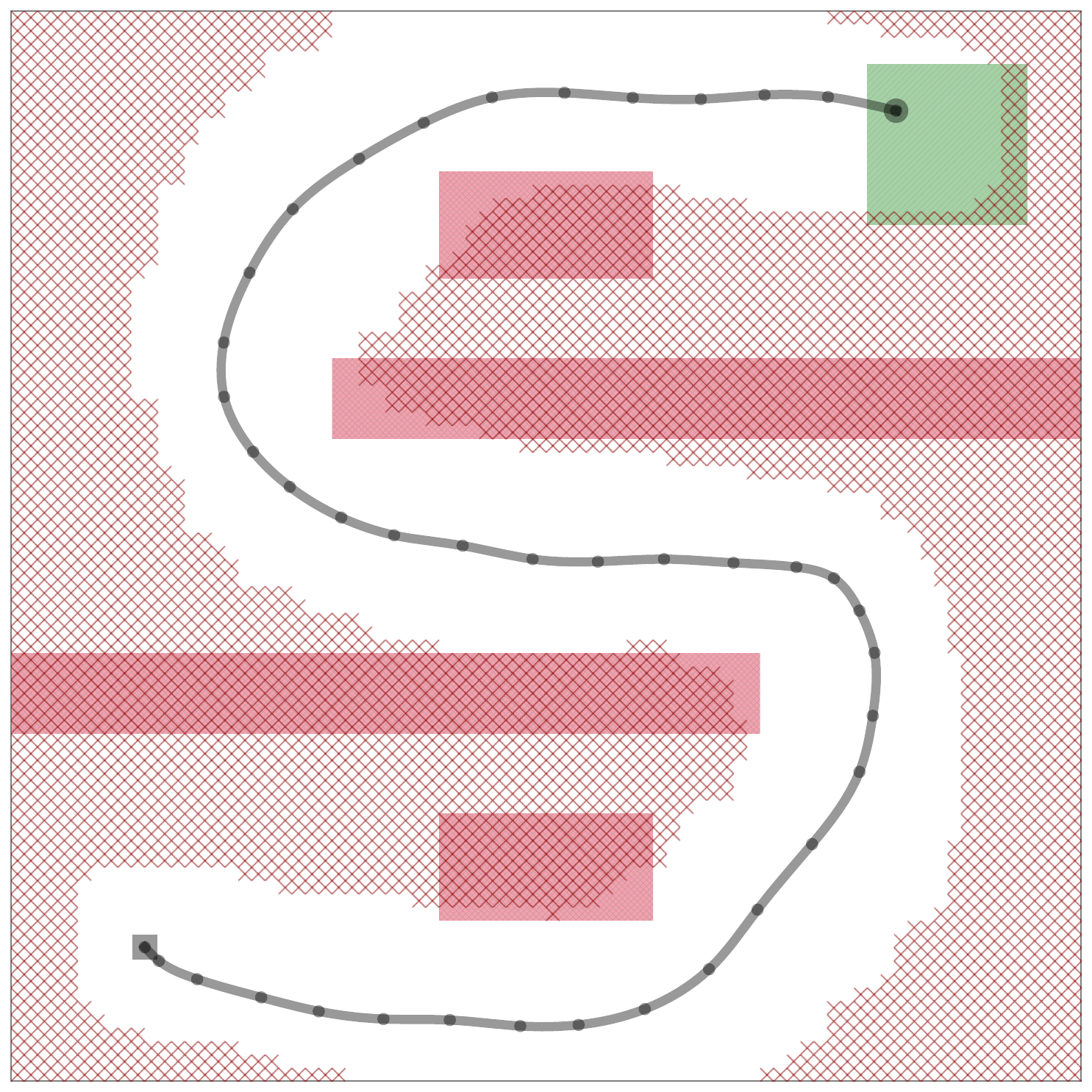}

        \vspace{0mm}

        {\color{green!40!black}\textbf{Guaranteed: $\satprob^\policy \geq \rho$}}
    \end{minipage}
};

\draw[->, thick]
    (rl.east)
    -- node[above, align=center] {
        Extract \\ state-action tube
    }
    (abs.west);

\draw[->, thick]
    (abs.east)
    -- node[below, text=green!40!black] {\faCheck \, $\satprob^{\policyFin^\star} \geq \threshold$}
    node[above, align=center] {Refine abstract \\ policy $\policyFin^\star$}
    (out.west);

\draw[->, thick]
    ([yshift=-12mm]abs.east)
    -- ++(1,0) -- ++(0,-1.1)
    -| 
    node[pos=0.0, below, text=red!75!black] {\faTimes \, $\satprob^{\policyFin^\star} < \threshold$}
    node[pos=0.25, below, text=red!0!black] {Improve RL policy or expand tube}
    ([xshift=0mm]rl.south);

\end{tikzpicture}

%% file: figures/abstraction_sub.tex
\def\headingY{2.85}
\def\noisePanelX{0}
\def\successorPanelX{3.5}
\def\smdpPanelX{10.8}

\def\dynamicsStartX{8.5}
\def\dynamicsEndX{9.5}
\def\dynamicsY{1.4}

\def\stateGridX{0.5}       %
\def\stateGridY{0.5}      %
\def\stateCellSize{0.48}   %
\def\stateNumCellsX{6}     %
\def\stateNumCellsY{4}     %
\def\stateOuterMargin{0.2}

\def\stateSelectedX{1}
\def\stateSelectedY{2}

\def\noiseXMin{0}
\def\noiseXMax{2.5}
\def\noiseNumCells{6}
\def\noiseMean{1.25}
\def\noiseSigma{0.5}
\def\noisePeak{1.4}
\def\noiseAxisX{2.75}
\def\noiseAxisY{1.8}

\def\noiseSelectedCell{3}

\pgfmathsetmacro{\stateGridWidth}{\stateNumCellsX*\stateCellSize}
\pgfmathsetmacro{\stateGridHeight}{\stateNumCellsY*\stateCellSize}
\pgfmathsetmacro{\stateGridRight}{\stateGridX+\stateGridWidth}
\pgfmathsetmacro{\stateGridTop}{\stateGridY+\stateGridHeight}

\pgfmathsetmacro{\stateOuterLeft}{\stateGridX-\stateOuterMargin}
\pgfmathsetmacro{\stateOuterBottom}{\stateGridY-\stateOuterMargin}
\pgfmathsetmacro{\stateOuterRight}{\stateGridRight+\stateOuterMargin}
\pgfmathsetmacro{\stateOuterTop}{\stateGridTop+\stateOuterMargin}

\pgfmathtruncatemacro{\stateInternalLinesX}{\stateNumCellsX-1}
\pgfmathtruncatemacro{\stateInternalLinesY}{\stateNumCellsY-1}

\pgfmathsetmacro{\stateSelLeft}
    {\stateGridX+\stateSelectedX*\stateCellSize}
\pgfmathsetmacro{\stateSelBottom}
    {\stateGridY+\stateSelectedY*\stateCellSize}
\pgfmathsetmacro{\stateSelRight}
    {\stateSelLeft+\stateCellSize}
\pgfmathsetmacro{\stateSelTop}
    {\stateSelBottom+\stateCellSize}
\pgfmathsetmacro{\stateSelCenterX}
    {\stateSelLeft+0.5*\stateCellSize}
\pgfmathsetmacro{\stateSelCenterY}
    {\stateSelBottom+0.5*\stateCellSize}

\pgfmathsetmacro{\noiseCellWidth}
    {(\noiseXMax-\noiseXMin)/\noiseNumCells}
\pgfmathtruncatemacro{\noiseInternalLines}{\noiseNumCells-1}

\pgfmathsetmacro{\noiseSelLeft}
    {\noiseXMin+\noiseSelectedCell*\noiseCellWidth}
\pgfmathsetmacro{\noiseSelRight}
    {\noiseSelLeft+\noiseCellWidth}
\pgfmathsetmacro{\noiseSelCenter}
    {0.5*(\noiseSelLeft+\noiseSelRight)}

\begin{tikzpicture}[
    font=\small,
    >=stealth,
    space/.style={draw=black!70, line width=0.6pt},
    partition/.style={draw=black!35, densely dashed, line width=0.35pt},
    selected/.style={
        draw=darkgreen!75!black,
        fill=darkgreen!12,
        line width=0.5pt %
    },
    heading/.style={font=\small\bfseries, anchor=south},
    annotation/.style={font=\footnotesize, inner sep=2pt},
    scale=0.85,
    transform shape,
]

\begin{scope}[xshift=\noisePanelX cm]

    \node[heading]
        at ({0.5*\noiseXMax},\headingY)
        {(a) Noise partition};

    \begin{scope}[yshift=0.65cm]

        \path[fill=darkgreen!12]
            (\noiseSelLeft,0)
            --
            plot[
                domain=\noiseSelLeft:\noiseSelRight,
                samples=25
            ]
            (\x,{
                \noisePeak*
                exp(-((\x-\noiseMean)/\noiseSigma)^2)
            })
            --
            (\noiseSelRight,0)
            --
            cycle;

        \path[
            pattern=north east lines,
            pattern color=darkgreen!65!black
        ]
            (\noiseSelLeft,0)
            --
            plot[
                domain=\noiseSelLeft:\noiseSelRight,
                samples=25
            ]
            (\x,{
                \noisePeak*
                exp(-((\x-\noiseMean)/\noiseSigma)^2)
            })
            --
            (\noiseSelRight,0)
            --
            cycle;

        \foreach \i in {1,...,\noiseInternalLines} {
            \pgfmathsetmacro{\xx}
                {\noiseXMin+\noiseCellWidth*\i}

            \draw[partition]
                (\xx,0)
                --
                (\xx,{
                    \noisePeak*
                    exp(-((\xx-\noiseMean)/\noiseSigma)^2)
                });

            \draw[black!65]
                (\xx,0) -- (\xx,-0.06);
        }

        \draw[darkgreen!75!black, line width=0.5pt]
            (\noiseSelLeft,0)
            --
            (\noiseSelLeft,{
                \noisePeak*
                exp(-((\noiseSelLeft-\noiseMean)/\noiseSigma)^2)
            });

        \draw[darkgreen!75!black, line width=0.5pt]
            (\noiseSelRight,0)
            --
            (\noiseSelRight,{
                \noisePeak*
                exp(-((\noiseSelRight-\noiseMean)/\noiseSigma)^2)
            });

        \draw[
            black!75,
            line width=0.8pt,
            domain=\noiseXMin:\noiseXMax,
            samples=65
        ]
            plot
            (\x,{
                \noisePeak*
                exp(-((\x-\noiseMean)/\noiseSigma)^2)
            });

        \draw[->, space]
            (0,0) -- (\noiseAxisX,0)
            node[above] {$\Noise$};

        \draw[->, space]
            (0,0) -- (0,\noiseAxisY)
            node[annotation, anchor=south west] {$\noisedist$};

        \node[
            annotation,
            text=darkgreen!65!black,
            anchor=north
        ] at (\noiseSelCenter,-0.08)
            {$W_j$};

        \node[
            annotation,
            text=darkgreen!65!black
        ] (mass) at (1.4,1.8)
            {$\noisedist(W_j)$};

        \draw[darkgreen!65!black, thin]
            (mass.south) -- ({\noiseSelCenter-0.05},0.65);

    \end{scope}
\end{scope}

\begin{scope}[xshift=\successorPanelX cm]

    \node[heading]
        at ({0.5*(\stateOuterLeft+\stateOuterRight)},\headingY)
        {(b) Reachability analysis};

    \draw[space]
        (\stateOuterLeft,\stateOuterBottom)
        rectangle
        (\stateOuterRight,{\stateOuterTop+0.25});

    \node[
        font=\footnotesize,
        inner sep=0.5pt,
        anchor=north west
    ] at ({\stateOuterLeft+0.03},{\stateOuterTop+0.20})
        {$\cell_{s_\out} = \X \setminus \Xgrid$};

    \path[fill=red!10]
        ({\stateGridX+3*\stateCellSize},{\stateGridY+\stateCellSize})
        rectangle
        (\stateGridX+5*\stateCellSize,
         {\stateGridY+3*\stateCellSize});

    \foreach \i in {1,...,\stateInternalLinesX} {
        \draw[partition]
            ({\stateGridX+\stateCellSize*\i},\stateGridY)
            --
            ({\stateGridX+\stateCellSize*\i},\stateGridTop);
    }
    \foreach \i in {1,...,\stateInternalLinesY} {
        \draw[partition]
            (\stateGridX,{\stateGridY+\stateCellSize*\i})
            --
            (\stateGridRight,{\stateGridY+\stateCellSize*\i});
    }

    \draw[space]
        (\stateGridX,\stateGridY)
        rectangle
        (\stateGridRight,\stateGridTop);

    \draw[red, line width=0.5pt]
        ({\stateGridX+3*\stateCellSize},{\stateGridY+\stateCellSize})
        rectangle
        (\stateGridX+5*\stateCellSize,
        {\stateGridY+3*\stateCellSize});

    \draw[black, fill=black!20, line width=0.4pt, rounded corners=2.2pt, fill opacity=0.6]
    (2.10, 1.32) --
    (2.2, 1.74) --
    (2.62, 1.70) --
    (2.82, 1.32) --
    (2.61, 1.20) --
    (2.66, 1.04) --
    (2.26, 1.06) -- cycle;

    \node[
        annotation,
        font=\scriptsize,
        text=darkgreen!65!black,
        fill=white,
        inner sep=1pt,
        anchor=south west
    ] (reach-label)
        at ({3.8},{2.3})
        {$\textcolor{black}{f(}\cell_s\textcolor{black}{,}\control_a\textcolor{black}{,}W_j\textcolor{black}{)}$};

    \draw[->, black, thin]
        ($(reach-label.south west) + (0,0.1)$) -- (2.62,1.65);

    \node[
        annotation,
        font=\scriptsize,
        text=red,
        fill=white,
        inner sep=1pt,
        anchor=south west
    ] (succ-label)
        at ({3.8},{1.8})
        {$S' = \Succ_{s,a}(j)$};

    \draw[->, red, thin]
        ($(succ-label.south west) + (0,0.15)$) -- (\stateGridX+5*\stateCellSize, {\stateGridY+2.2*\stateCellSize});

    \draw[
        ->,
        black,
        line width=0.5pt
    ]
        (\stateSelCenterX,\stateSelCenterY)
        .. controls (1.55,1.75) and (1.85,1.45) ..
        (2.4,1.40) node[pos=0.5, above, black, inner sep=1.5pt] {$\dynamics$};

    \draw[selected]
        (\stateSelLeft,\stateSelBottom)
        rectangle
        (\stateSelRight,\stateSelTop);

    \node[
        annotation,
        text=darkgreen!65!black
    ] at (\stateSelCenterX,\stateSelCenterY)
        {$\cell_s$};

\end{scope}

\begin{scope}[shift={({\smdpPanelX},0)}]

\node[heading]
        at (1,\headingY)
        {(c) SMDP (fragment)};

    \begin{scope}[shift={(0.55,1.55)}]

    \tikzset{
      state/.style={
        circle,
        line width=0.5pt,
        minimum size=0.5cm,
        inner sep=0pt,
        draw=red,
        text=red,
        fill=red!10,
      },
      bobbel/.style={
        minimum size=1mm,
        inner sep=0pt,
        fill=black,
        circle
      },
    }

    \node[
        state,
        draw=darkgreen!75!black,
        fill=darkgreen!12,
        text=darkgreen!75!black
    ] (s) at (-1.25,0) {$s$};

    \node[bobbel] (a) at (-0.5,0) {};
    \draw[->]
        (s) -- node[above, font=\scriptsize] {$a$} (a.center);

    \node[font=\scriptsize, text=black!55] (other-actions)
        at (0.5,-1) {$\hdots$};
    \draw[->, black!45, thin]
        (s.south east) to[bend right=18] node[above, pos=0.5, font=\scriptsize] {$a'$} (other-actions.west);

    \node[state] (s1) at (1.75, 0.34) {$s_1$};
    \node[state] (s2) at (2.35, 0.34) {$s_2$};
    \node[state] (s3) at (1.75,-0.34) {$s_3$};
    \node[state] (s4) at (2.35,-0.34) {$s_4$};

    \node[
        draw,
        densely dashed,
        rounded corners=2pt,
        fit=(s1)(s2)(s3)(s4),
        inner sep=1.1mm,
        label={[font=\scriptsize, text=red, yshift=0.3mm]above:$S'$}
    ] (box) {};

    \draw[->]
        (a.center) --
        node[above, font=\scriptsize, pos=0.6] {$\transfun(s,a)(S')$}
        (box.west);

    \node[font=\scriptsize, text=black!55] (other-successors)
        at (1,1) {$\hdots$};
    \draw[->, black!45, thin]
        (a.center) to[bend left=24] (other-successors.west);

    \end{scope}
\end{scope}

\end{tikzpicture}

%% file: figures/results/Q4/Quadcopter2D_x0set_bound_invlog.tex
\begin{tikzpicture}[baseline=(current axis.south)]
\definecolor{q4ppo}{RGB}{42,120,214}
\definecolor{q4sac}{RGB}{235,104,52}
\definecolor{q4dense}{RGB}{0,0,0}
\begin{axis}[
    scale only axis, width=\linewidth-25pt-4pt, height=2.4cm,
    xlabel={Width of $\X_0$ in $x,y$},
    ylabel={Reach-avoid prob.}, ylabel style={align=center},
    xmin=1.5, xmax=9.5, xtick={2,4,6,8,10},
    ymode=log, y dir=reverse, ymin=0.005, ymax=1,
    ytick={1,0.5,0.1,0.05,0.01}, yticklabels={0,0.5,0.9,0.95,0.99},
    minor ytick={0.2,0.3,...,0.9, 0.02,0.03,...,0.09, 0.006,0.007,...,0.009},
    grid=major, grid style={gray!20}, clip marker paths=true,
    label style={font=\footnotesize}, tick label style={font=\fontsize{8}{9}\selectfont, inner sep=2pt},
    xlabel shift=-2pt, ylabel shift=-3pt,  %
    legend pos=south west, legend cell align=left,
    legend style={xshift=0pt, yshift=0pt, font=\fontsize{8}{9}\selectfont, draw=none, fill=white, fill opacity=0.8, text opacity=1,
        inner sep=0.5pt, row sep=-3.5pt},
    legend image code/.code={\draw[mark repeat=2, mark phase=2, #1] plot coordinates {(0cm,0cm) (0.15cm,0cm) (0.30cm,0cm)};},
]
\addplot[draw=none, fill=q4ppo, fill opacity=0.2, forget plot] coordinates {(1.5,0.0082345) (2.5,0.00804651) (3.5,0.00818157) (4.5,0.00812918) (5.5,0.00827128) (6.5,0.00818372) (7.5,0.00798833) (8.5,0.00807428) (9.5,0.384567) (10.5,1) (10.5,1) (9.5,0.401029) (8.5,0.03913) (7.5,0.0404458) (6.5,0.0390016) (5.5,0.0331039) (4.5,0.029728) (3.5,0.042699) (2.5,0.0305446) (1.5,0.040432)} -- cycle;
\addplot[q4ppo, semithick, mark=*, mark size=0.85pt] coordinates {(1.5,0.00868589) (2.5,0.00872731) (3.5,0.00870204) (4.5,0.00958776) (5.5,0.0095458) (6.5,0.00942147) (7.5,0.00922579) (8.5,0.00946677) (9.5,0.385903) (10.5,1)};
\addlegendentry{PPO}
\addplot[draw=none, fill=q4sac, fill opacity=0.2, forget plot] coordinates {(1.5,0.00864303) (2.5,0.00851142) (3.5,0.00849605) (4.5,0.00852841) (5.5,0.0088433) (6.5,0.00916374) (7.5,0.00978929) (8.5,0.0180258) (9.5,0.385758) (10.5,1) (10.5,1) (9.5,0.991755) (8.5,0.768971) (7.5,0.0936191) (6.5,0.0240068) (5.5,0.0281352) (4.5,0.0256755) (3.5,0.024504) (2.5,0.0269865) (1.5,0.0283963)} -- cycle;
\addplot[q4sac, semithick, mark=square*, mark size=0.85pt] coordinates {(1.5,0.0148684) (2.5,0.0147449) (3.5,0.0178858) (4.5,0.0172442) (5.5,0.0189543) (6.5,0.0176969) (7.5,0.0222622) (8.5,0.0253417) (9.5,0.393283) (10.5,1)};
\addlegendentry{SAC}
\addplot[q4dense, semithick, mark=triangle*, mark size=0.85pt, densely dotted, mark options={solid}] coordinates {(1.5,0.00660276) (2.5,0.006639) (3.5,0.00667787) (4.5,0.00671124) (5.5,0.00674844) (6.5,0.00678521) (7.5,0.00681877) (8.5,0.0071221) (9.5,0.383867) (10.5,1)};
\addlegendentry{Dense}
\end{axis}
\path (current axis.south west |- current bounding box.south) ++(-25pt,0) coordinate (q4sw)
      (current axis.north east |- current bounding box.north) ++(4pt,0) coordinate (q4ne);
\pgfresetboundingbox
\useasboundingbox (q4sw) rectangle (q4ne);
\end{tikzpicture}%

%% file: figures/results/Q4/Quadcopter2D_x0set_runtime.tex
\begin{tikzpicture}[baseline=(current axis.south)]
\definecolor{q4ppo}{RGB}{42,120,214}
\definecolor{q4sac}{RGB}{235,104,52}
\definecolor{q4dense}{RGB}{0,0,0}
\begin{axis}[
    scale only axis, width=\linewidth-25pt-4pt, height=2.4cm,
    xlabel={Width of $\X_0$ in $x,y$},
    ylabel={Total runtime [s]}, ylabel style={align=center},
    xmin=1.5, xmax=9.5, xtick={2,4,6,8,10},
    ymin=0, ymax=100, ytick={0,50,100,150},
    grid=major, grid style={gray!20}, clip marker paths=true,
    label style={font=\footnotesize}, tick label style={font=\fontsize{8}{9}\selectfont, inner sep=2pt},
    xlabel shift=-2pt, ylabel shift=-3pt,  %
]
\addplot[draw=none, fill=q4ppo, fill opacity=0.2, forget plot] coordinates {(1.5,23.7776) (2.5,25.1928) (3.5,25.2319) (4.5,25.8759) (5.5,26.2714) (6.5,27.4427) (7.5,26.8775) (8.5,27.566) (9.5,27.0106) (10.5,20.7387) (10.5,20.7788) (9.5,28.524) (8.5,28.5721) (7.5,28.1215) (6.5,27.9487) (5.5,27.9422) (4.5,27.3997) (3.5,26.793) (2.5,26.4675) (1.5,26.0132)} -- cycle;
\addplot[q4ppo, semithick, mark=*, mark size=0.85pt] coordinates {(1.5,25.5401) (2.5,25.3148) (3.5,26.5727) (4.5,26.629) (5.5,27.7036) (6.5,27.8115) (7.5,27.6505) (8.5,28.0567) (9.5,28.3798) (10.5,20.7522)};
\addplot[draw=none, fill=q4sac, fill opacity=0.2, forget plot] coordinates {(1.5,51.5691) (2.5,51.5065) (3.5,52.4159) (4.5,51.8308) (5.5,52.8466) (6.5,53.207) (7.5,53.7963) (8.5,54.3625) (9.5,53.8647) (10.5,47.5081) (10.5,48.3556) (9.5,56.6872) (8.5,55.7412) (7.5,55.6099) (6.5,55.0229) (5.5,55.6356) (4.5,54.8847) (3.5,54.0695) (2.5,53.9949) (1.5,53.042)} -- cycle;
\addplot[q4sac, semithick, mark=square*, mark size=0.85pt] coordinates {(1.5,52.2902) (2.5,53.334) (3.5,53.7839) (4.5,53.5281) (5.5,53.9403) (6.5,54.8569) (7.5,55.4488) (8.5,55.1187) (9.5,54.6502) (10.5,47.7548)};
\addplot[q4dense, semithick, mark=triangle*, mark size=0.85pt, densely dotted, mark options={solid}] coordinates {(1.5,69.5471) (2.5,72.0964) (3.5,70.0952) (4.5,70.114) (5.5,74.6886) (6.5,74.7347) (7.5,74.6808) (8.5,73.5993) (9.5,72.3458) (10.5,5.50778)};
\end{axis}
\path (current axis.south west |- current bounding box.south) ++(-25pt,0) coordinate (q4sw)
      (current axis.north east |- current bounding box.north) ++(4pt,0) coordinate (q4ne);
\pgfresetboundingbox
\useasboundingbox (q4sw) rectangle (q4ne);
\end{tikzpicture}%

%% file: figures/results/Q4/Quadcopter2D_x0set_states_log.tex
\begin{tikzpicture}[baseline=(current axis.south)]
\definecolor{q4ppo}{RGB}{42,120,214}
\definecolor{q4sac}{RGB}{235,104,52}
\definecolor{q4dense}{RGB}{0,0,0}
\begin{axis}[
    scale only axis, width=\linewidth-25pt-4pt, height=2.4cm,
    xlabel={Width of $\X_0$ in $x,y$},
    ylabel={Abstract states ($|S|$)}, ylabel style={align=center},
    xmin=1.5, xmax=9.5, xtick={2,4,6,8,10},
    ymode=log, ymin=1e4, ymax=1e6,
    grid=major, grid style={gray!20}, clip marker paths=true,
    label style={font=\footnotesize}, tick label style={font=\fontsize{8}{9}\selectfont, inner sep=2pt},
    xlabel shift=-2pt, ylabel shift=-3pt,  %
]
\addplot[draw=none, fill=q4ppo, fill opacity=0.2, forget plot] coordinates {(1.5,104362) (2.5,109804) (3.5,115502) (4.5,122755) (5.5,128971) (6.5,133822) (7.5,138254) (8.5,142734) (9.5,146889) (10.5,151462) (10.5,153817) (9.5,149167) (8.5,145759) (7.5,140770) (6.5,137038) (5.5,132822) (4.5,126167) (3.5,119503) (2.5,113958) (1.5,108990)} -- cycle;
\addplot[q4ppo, semithick, mark=*, mark size=0.85pt] coordinates {(1.5,106560) (2.5,111833) (3.5,118215) (4.5,124103) (5.5,131099) (6.5,136136) (7.5,140302) (8.5,144322) (9.5,148865) (10.5,153363)};
\addplot[draw=none, fill=q4sac, fill opacity=0.2, forget plot] coordinates {(1.5,94050) (2.5,99915) (3.5,105915) (4.5,112373) (5.5,118903) (6.5,123644) (7.5,127654) (8.5,132006) (9.5,136250) (10.5,141145) (10.5,152372) (9.5,146570) (8.5,142468) (7.5,138952) (6.5,134075) (5.5,129781) (4.5,121128) (3.5,116206) (2.5,110518) (1.5,103712)} -- cycle;
\addplot[q4sac, semithick, mark=square*, mark size=0.85pt] coordinates {(1.5,100754) (2.5,106874) (3.5,112655) (4.5,119349) (5.5,125485) (6.5,129511) (7.5,134385) (8.5,138662) (9.5,142994) (10.5,147445)};
\addplot[q4dense, semithick, mark=triangle*, mark size=0.85pt, densely dotted, mark options={solid}] coordinates {(1.5,640000) (2.5,640000) (3.5,640000) (4.5,640000) (5.5,640000) (6.5,640000) (7.5,640000) (8.5,640000) (9.5,640000) (10.5,640000)};
\end{axis}
\path (current axis.south west |- current bounding box.south) ++(-25pt,0) coordinate (q4sw)
      (current axis.north east |- current bounding box.north) ++(4pt,0) coordinate (q4ne);
\pgfresetboundingbox
\useasboundingbox (q4sw) rectangle (q4ne);
\end{tikzpicture}%

%% file: figures/results/Q4/Dubins4D_x0set_bound_invlog.tex
\begin{tikzpicture}[baseline=(current axis.south)]
\definecolor{q4ppo}{RGB}{42,120,214}
\definecolor{q4sac}{RGB}{235,104,52}
\begin{axis}[
    scale only axis, width=\linewidth-25pt-4pt, height=2.4cm,
    xlabel={Width of $\X_0$ in $x,y$},
    ylabel={Reach-avoid prob.}, ylabel style={align=center},
    xmin=0.6, xmax=2.6, xtick={1,1.5,2,2.5},
    ymode=log, y dir=reverse, ymin=0.005, ymax=1,
    ytick={1,0.5,0.1,0.05,0.01}, yticklabels={0,0.5,0.9,0.95,0.99},
    minor ytick={0.2,0.3,...,0.9, 0.02,0.03,...,0.09, 0.006,0.007,...,0.009},
    grid=major, grid style={gray!20}, clip marker paths=true,
    label style={font=\footnotesize}, tick label style={font=\fontsize{8}{9}\selectfont, inner sep=2pt},
    xlabel shift=-2pt, ylabel shift=-3pt,  %
    legend pos=north east, legend cell align=left,
    legend style={xshift=0pt, yshift=0pt, font=\fontsize{8}{9}\selectfont, draw=none, fill=white, fill opacity=0.8, text opacity=1,
        inner sep=0.5pt, row sep=-3.5pt},
    legend image code/.code={\draw[mark repeat=2, mark phase=2, #1] plot coordinates {(0cm,0cm) (0.15cm,0cm) (0.30cm,0cm)};},
]
\addplot[draw=none, fill=q4ppo, fill opacity=0.2, forget plot] coordinates {(0.6,0.00957561) (1,0.0219506) (1.4,0.108808) (1.8,0.555078) (2.2,0.954097) (2.6,0.998969) (2.6,1) (2.2,0.999995) (1.8,0.999564) (1.4,0.984698) (1,0.830859) (0.6,0.437509)} -- cycle;
\addplot[q4ppo, semithick, mark=*, mark size=0.85pt] coordinates {(0.6,0.0297551) (1,0.0549375) (1.4,0.172812) (1.8,0.714145) (2.2,0.975442) (2.6,0.999892)};
\addlegendentry{PPO}
\addplot[draw=none, fill=q4sac, fill opacity=0.2, forget plot] coordinates {(0.6,0.00573802) (1,0.00752199) (1.4,0.00694078) (1.8,0.0240194) (2.2,0.218338) (2.6,0.804336) (2.6,1) (2.2,0.999995) (1.8,0.99649) (1.4,0.707347) (1,0.424304) (0.6,0.160617)} -- cycle;
\addplot[q4sac, semithick, mark=square*, mark size=0.85pt] coordinates {(0.6,0.0122862) (1,0.0320517) (1.4,0.0140009) (1.8,0.0310805) (2.2,0.533101) (2.6,0.99291)};
\addlegendentry{SAC}
\end{axis}
\path (current axis.south west |- current bounding box.south) ++(-25pt,0) coordinate (q4sw)
      (current axis.north east |- current bounding box.north) ++(4pt,0) coordinate (q4ne);
\pgfresetboundingbox
\useasboundingbox (q4sw) rectangle (q4ne);
\end{tikzpicture}%

%% file: figures/results/Q4/Dubins4D_x0set_runtime.tex
\begin{tikzpicture}[baseline=(current axis.south)]
\definecolor{q4ppo}{RGB}{42,120,214}
\definecolor{q4sac}{RGB}{235,104,52}
\begin{axis}[
    scale only axis, width=\linewidth-25pt-4pt, height=2.4cm,
    xlabel={Width of $\X_0$ in $x,y$},
    ylabel={Total runtime [s]}, ylabel style={align=center},
    xmin=0.6, xmax=2.6, xtick={1,1.5,2,2.5},
    ymin=0, scale ticks above exponent=2,
    grid=major, grid style={gray!20}, clip marker paths=true,
    label style={font=\footnotesize}, tick label style={font=\fontsize{8}{9}\selectfont, inner sep=2pt},
    xlabel shift=-2pt, ylabel shift=-3pt,  %
]
\addplot[draw=none, fill=q4ppo, fill opacity=0.2, forget plot] coordinates {(0.6,150.399) (1,156.921) (1.4,157.949) (1.8,163.056) (2.2,172.478) (2.6,140.466) (2.6,258.101) (2.2,263.036) (1.8,444.067) (1.4,504.088) (1,458.272) (0.6,598.393)} -- cycle;
\addplot[q4ppo, semithick, mark=*, mark size=0.85pt] coordinates {(0.6,318.09) (1,369.832) (1.4,290.229) (1.8,267.564) (2.2,226.426) (2.6,199.112)};
\addplot[draw=none, fill=q4sac, fill opacity=0.2, forget plot] coordinates {(0.6,362.105) (1,394.241) (1.4,392.353) (1.8,419.151) (2.2,363.464) (2.6,341.633) (2.6,443.691) (2.2,577.657) (1.8,639.49) (1.4,619.006) (1,766.634) (0.6,586.249)} -- cycle;
\addplot[q4sac, semithick, mark=square*, mark size=0.85pt] coordinates {(0.6,399.305) (1,465.815) (1.4,416.042) (1.8,423.135) (2.2,414.47) (2.6,395.529)};
\end{axis}
\path (current axis.south west |- current bounding box.south) ++(-25pt,0) coordinate (q4sw)
      (current axis.north east |- current bounding box.north) ++(4pt,0) coordinate (q4ne);
\pgfresetboundingbox
\useasboundingbox (q4sw) rectangle (q4ne);
\end{tikzpicture}%

%% file: figures/results/Q4/Dubins4D_x0set_states_log.tex
\begin{tikzpicture}[baseline=(current axis.south)]
\definecolor{q4ppo}{RGB}{42,120,214}
\definecolor{q4sac}{RGB}{235,104,52}
\definecolor{q4dense}{RGB}{0,0,0}
\begin{axis}[
    scale only axis, width=\linewidth-25pt-4pt, height=2.4cm,
    xlabel={Width of $\X_0$ in $x,y$},
    ylabel={Abstract states ($|S|$)}, ylabel style={align=center},
    xmin=0.6, xmax=2.6, xtick={1,1.5,2,2.5},
    ymode=log, ymin=1e6, ymax=1e8,
    grid=major, grid style={gray!20}, clip marker paths=true,
    label style={font=\footnotesize}, tick label style={font=\fontsize{8}{9}\selectfont, inner sep=2pt},
    xlabel shift=-2pt, ylabel shift=-3pt,  %
]
\addplot[draw=none, fill=q4ppo, fill opacity=0.2, forget plot] coordinates {(0.6,946538) (1,1.04594e+06) (1.4,1.16472e+06) (1.8,1.30933e+06) (2.2,1.44143e+06) (2.6,1.56886e+06) (2.6,5.81237e+06) (2.2,5.65725e+06) (1.8,5.41321e+06) (1.4,5.02085e+06) (1,4.79177e+06) (0.6,4.48229e+06)} -- cycle;
\addplot[q4ppo, semithick, mark=*, mark size=0.85pt] coordinates {(0.6,3.06056e+06) (1,3.35428e+06) (1.4,3.65611e+06) (1.8,3.98916e+06) (2.2,4.28165e+06) (2.6,4.56849e+06)};
\addplot[draw=none, fill=q4sac, fill opacity=0.2, forget plot] coordinates {(0.6,1.44378e+06) (1,1.61207e+06) (1.4,1.90443e+06) (1.8,2.04327e+06) (2.2,2.20571e+06) (2.6,2.45349e+06) (2.6,4.78727e+06) (2.2,4.46745e+06) (1.8,4.08566e+06) (1.4,3.7907e+06) (1,3.09692e+06) (0.6,2.78696e+06)} -- cycle;
\addplot[q4sac, semithick, mark=square*, mark size=0.85pt] coordinates {(0.6,1.76503e+06) (1,2.03158e+06) (1.4,2.28339e+06) (1.8,2.41634e+06) (2.2,2.53507e+06) (2.6,2.84023e+06)};
\addplot[q4dense, semithick, mark=triangle*, mark size=0.85pt, densely dotted, mark options={solid}] coordinates {(0.6,5e+07) (1,5e+07) (1.4,5e+07) (1.8,5e+07) (2.2,5e+07) (2.6,5e+07)};
\end{axis}
\path (current axis.south west |- current bounding box.south) ++(-25pt,0) coordinate (q4sw)
      (current axis.north east |- current bounding box.north) ++(4pt,0) coordinate (q4ne);
\pgfresetboundingbox
\useasboundingbox (q4sw) rectangle (q4ne);
\end{tikzpicture}%

%% file: references.bib
@book{Bertsekas.Shreve78,
  author    = {Bertsekas, Dimitri P. and Shreve, Steven E.},
  title     = {Stochastic Optimal Control: The Discrete-Time Case},
  publisher = {Athena Scientific},
  year      = {1996},
}

@book{DBLP:books/wi/Puterman94,
    author = "Puterman, Martin L.",
    title = "Markov Decision Processes: Discrete Stochastic Dynamic Programming",
    series = "Wiley Series in Probability and Statistics",
    publisher = "Wiley",
    year = "1994"
}

@inproceedings{DBLP:conf/cav/BadingsKJJ25,
  author       = {Thom Badings and
                  Wietze Koops and
                  Sebastian Junges and
                  Nils Jansen},
  title        = {Policy Verification in Stochastic Dynamical Systems Using Logarithmic
                  Neural Certificates},
  booktitle    = {{CAV} {(2)}},
  series       = {Lecture Notes in Computer Science},
  volume       = {15932},
  pages        = {349--375},
  publisher    = {Springer},
  year         = {2025}
}

@book{BaierKatoen08,
    author = "Baier, Christel and Katoen, Joost{-}Pieter",
    title = "Principles of Model Checking",
    publisher = "{MIT} Press",
    year = "2008",
}

@article{DBLP:journals/arcras/BrunkeGHYZPS22,
  author       = {Lukas Brunke and
                  Melissa Greeff and
                  Adam W. Hall and
                  Zhaocong Yuan and
                  Siqi Zhou and
                  Jacopo Panerati and
                  Angela P. Schoellig},
  title        = {Safe Learning in Robotics: From Learning-Based Control to Safe Reinforcement
                  Learning},
  journal      = {Annu. Rev. Control. Robotics Auton. Syst.},
  volume       = {5},
  pages        = {411--444},
  year         = {2022}
}

@article{DBLP:journals/jmlr/GarciaF15,
  author    = {Javier Garc{\'{\i}}a and
               Fernando Fern{\'{a}}ndez},
  title     = {A comprehensive survey on safe reinforcement learning},
  journal   = {J. Mach. Learn. Res.},
  volume    = {16},
  pages     = {1437--1480},
  year      = {2015}
}

@article{LSAZ21,
    author = "Lavaei, Abolfazl and Soudjani, Sadegh and Abate, Alessandro and Zamani, Majid",
    title = "Automated verification and synthesis of stochastic hybrid systems: {A} survey",
    journal = "Autom.",
    volume = "146",
    pages = "110617",
    year = "2022"
}

@article{DBLP:journals/jair/BadingsRAPPSJ23,
    author = {Badings, Thom and Romao, Licio and Abate, Alessandro and Parker, David and Poonawala, Hasan A. and Stoelinga, Mari{\"{e}}lle and Jansen, Nils},
    title = "Robust Control for Dynamical Systems with Non-{G}aussian Noise via Formal Abstractions",
    journal = "J. Artif. Intell. Res.",
    volume = "76",
    pages = "341--391",
    year = "2023"
}

@article{DBLP:journals/siamads/SoudjaniA13,
    author = "Soudjani, Sadegh and Abate, Alessandro",
    title = "Adaptive and Sequential Gridding Procedures for the Abstraction and Verification of Stochastic Processes",
    journal = "{SIAM} J. Appl. Dyn. Syst.",
    volume = "12",
    number = "2",
    pages = "921--956",
    year = "2013"
}

@article{DBLP:journals/tac/LahijanianAB15,
  author       = {Morteza Lahijanian and
                  Sean B. Andersson and
                  Calin Belta},
  title        = {Formal Verification and Synthesis for Discrete-Time Stochastic Systems},
  journal      = {{IEEE} Trans. Autom. Control.},
  volume       = {60},
  number       = {8},
  pages        = {2031--2045},
  year         = {2015}
}

@article{DBLP:journals/tac/HaesaertS21,
  author       = {Sofie Haesaert and
                  Sadegh Soudjani},
  title        = {Robust Dynamic Programming for Temporal Logic Control of Stochastic
                  Systems},
  journal      = {{IEEE} Trans. Autom. Control.},
  volume       = {66},
  number       = {6},
  pages        = {2496--2511},
  year         = {2021}
}

@inproceedings{DBLP:conf/aaai/ZikelicLHC23,
  author       = {Dorde Zikelic and
                  Mathias Lechner and
                  Thomas A. Henzinger and
                  Krishnendu Chatterjee},
  title        = {Learning Control Policies for Stochastic Systems with Reach-Avoid
                  Guarantees},
  booktitle    = {{AAAI}},
  pages        = {11926--11935},
  publisher    = {{AAAI} Press},
  year         = {2023}
}

@article{DBLP:journals/jcss/ChatterjeeH12,
  author       = {Krishnendu Chatterjee and
                  Thomas A. Henzinger},
  title        = {A survey of stochastic {\(\omega\)}-regular games},
  journal      = {J. Comput. Syst. Sci.},
  volume       = {78},
  number       = {2},
  pages        = {394--413},
  year         = {2012}
}

@article{Abate2008probabilisticSystems,
    author = "Abate, Alessandro and Prandini, Maria and Lygeros, John and Sastry, Shankar",
    title = "Probabilistic reachability and safety for controlled discrete time stochastic hybrid systems",
    journal = "Autom.",
    volume = "44",
    number = "11",
    pages = "2724--2734",
    year = "2008"
}

@article{DBLP:journals/automatica/ZamaniAG15,
  author       = {Majid Zamani and
                  Alessandro Abate and
                  Antoine Girard},
  title        = {Symbolic models for stochastic switched systems: {A} discretization
                  and a discretization-free approach},
  journal      = {Autom.},
  volume       = {55},
  pages        = {183--196},
  year         = {2015}
}

@inproceedings{DBLP:conf/aaai/BadingsRA023,
  author       = {Thom Badings and
                  Licio Romao and
                  Alessandro Abate and
                  Nils Jansen},
  title        = {Probabilities Are Not Enough: Formal Controller Synthesis for Stochastic
                  Dynamical Models with Epistemic Uncertainty},
  booktitle    = {{AAAI}},
  pages        = {14701--14710},
  publisher    = {{AAAI} Press},
  year         = {2023}
}

@inproceedings{DBLP:conf/uai/CorsiMF21,
  author       = {Davide Corsi and
                  Enrico Marchesini and
                  Alessandro Farinelli},
  title        = {Formal verification of neural networks for safety-critical tasks in
                  deep reinforcement learning},
  booktitle    = {{UAI}},
  series       = {Proceedings of Machine Learning Research},
  volume       = {161},
  pages        = {333--343},
  publisher    = {{AUAI} Press},
  year         = {2021}
}

@inproceedings{DBLP:conf/cdc/SunS22,
  author       = {Xiaowu Sun and
                  Yasser Shoukry},
  title        = {{NNSynth}: Neural Network Guided Abstraction-Based Controller Synthesis
                  for Stochastic Systems},
  booktitle    = {{CDC}},
  pages        = {2905--2910},
  publisher    = {{IEEE}},
  year         = {2022}
}

@article{DBLP:journals/tac/PrajnaJP07,
    author = "Prajna, Stephen and Jadbabaie, Ali and Pappas, George J.",
    title = "A Framework for Worst-Case and Stochastic Safety Verification Using Barrier Certificates",
    journal = "{IEEE} Trans. Autom. Control.",
    volume = "52",
    number = "8",
    pages = "1415--1428",
    year = "2007"
}

@inproceedings{DBLP:conf/nips/ChangRG19,
    author = "Chang, Ya{-}Chien and Roohi, Nima and Gao, Sicun",
    title = "Neural {L}yapunov Control",
    booktitle = "NeurIPS",
    pages = "3240--3249",
    year = "2019"
}

@inproceedings{DBLP:conf/corl/RichardsB018,
    author = "Richards, Spencer M. and Berkenkamp, Felix and Krause, Andreas",
    title = "The {L}yapunov Neural Network: Adaptive Stability Certification for Safe Learning of Dynamical Systems",
    booktitle = "CoRL",
    series = "Proceedings of Machine Learning Research",
    volume = "87",
    pages = "466--476",
    publisher = "{PMLR}",
    year = "2018"
}

@inproceedings{DBLP:conf/nips/ZhouQSL22,
    author = "Zhou, Ruikun and Quartz, Thanin and Sterck, Hans De and Liu, Jun",
    title = "Neural {L}yapunov Control of Unknown Nonlinear Systems with Stability Guarantees",
    booktitle = "NeurIPS",
    year = "2022"
}

@inproceedings{DBLP:conf/nips/00010KV23,
    author = "Wu, Junlin and Clark, Andrew and Kantaros, Yiannis and Vorobeychik, Yevgeniy",
    title = "Neural {L}yapunov Control for Discrete-Time Systems",
    booktitle = "NeurIPS",
    year = "2023"
}

@article{DBLP:journals/tac/DutreixC21,
  author       = {Maxence Dutreix and
                  Samuel Coogan},
  title        = {Specification-Guided Verification and Abstraction Refinement of Mixed
                  Monotone Stochastic Systems},
  journal      = {{IEEE} Trans. Autom. Control.},
  volume       = {66},
  number       = {7},
  pages        = {2975--2990},
  year         = {2021}
}

@inproceedings{DBLP:conf/aaai/DelgrangeN022,
  author       = {Florent Delgrange and
                  Ann Now{\'{e}} and
                  Guillermo A. P{\'{e}}rez},
  title        = {Distillation of {RL} Policies with Formal Guarantees via Variational
                  Abstraction of {M}arkov Decision Processes},
  booktitle    = {{AAAI}},
  pages        = {6497--6505},
  publisher    = {{AAAI} Press},
  year         = {2022}
}

@inproceedings{DBLP:conf/iclr/DelgrangeN023,
  author       = {Florent Delgrange and
                  Ann Now{\'{e}} and
                  Guillermo A. P{\'{e}}rez},
  title        = {Wasserstein Auto-encoded {MDPs}: Formal Verification of Efficiently
                  Distilled {RL} Policies with Many-sided Guarantees},
  booktitle    = {{ICLR}},
  publisher    = {OpenReview.net},
  year         = {2023}
}

@inproceedings{DBLP:conf/aaai/NeustroevGL25,
  author       = {Grigory Neustroev and
                  Mirco Giacobbe and
                  Anna Lukina},
  title        = {Neural Continuous-Time Supermartingale Certificates},
  booktitle    = {{AAAI}},
  pages        = {27538--27546},
  publisher    = {{AAAI} Press},
  year         = {2025}
}

@article{DBLP:journals/trob/DawsonGF23,
    author = "Dawson, Charles and Gao, Sicun and Fan, Chuchu",
    title = "Safe Control With Learned Certificates: {A} Survey of Neural {L}yapunov, Barrier, and Contraction Methods for Robotics and Control",
    journal = "{IEEE} Trans. Robotics",
    volume = "39",
    number = "3",
    pages = "1749--1767",
    year = "2023"
}

@article{DBLP:journals/jmlr/PerkinsB02,
  author       = {Theodore J. Perkins and
                  Andrew G. Barto},
  title        = {Lyapunov Design for Safe Reinforcement Learning},
  journal      = {J. Mach. Learn. Res.},
  volume       = {3},
  pages        = {803--832},
  year         = {2002}
}

@article{DBLP:journals/csysl/MathiesenCL23,
    author = "Mathiesen, Frederik Baymler and Calvert, Simeon C. and Laurenti, Luca",
    title = "Safety Certification for Stochastic Systems via Neural Barrier Functions",
    journal = "{IEEE} Control. Syst. Lett.",
    volume = "7",
    pages = "973--978",
    year = "2023"
}

@article{DBLP:journals/corr/abs-2507-02213,
  author       = {Ibon Gracia and
                  Morteza Lahijanian},
  title        = {Beyond Interval {MDPs}: Tight and Efficient Abstractions of Stochastic
                  Systems},
  journal      = {CoRR},
  volume       = {abs/2507.02213},
  year         = {2025}
}

@inproceedings{DBLP:conf/icra/YuLPK25,
  author       = {Pian Yu and
                  Yong Li and
                  David Parker and
                  Marta Kwiatkowska},
  title        = {Planning with Linear Temporal Logic Specifications: Handling Quantifiable
                  and Unquantifiable Uncertainty},
  booktitle    = {{ICRA}},
  pages        = {3940--3946},
  publisher    = {{IEEE}},
  year         = {2025}
}

@inproceedings{DBLP:conf/ijcai/TrevizanCB07,
  author       = {Felipe W. Trevizan and
                  F{\'{a}}bio Gagliardi Cozman and
                  Leliane Nunes de Barros},
  title        = {Planning under Risk and {K}nightian Uncertainty},
  booktitle    = {{IJCAI}},
  pages        = {2023--2028},
  year         = {2007}
}

@article{DBLP:journals/nature/KaufmannBL0K023,
  author       = {Elia Kaufmann and
                  Leonard Bauersfeld and
                  Antonio Loquercio and
                  Matthias M{\"{u}}ller and
                  Vladlen Koltun and
                  Davide Scaramuzza},
  title        = {Champion-level drone racing using deep reinforcement learning},
  journal      = {Nat.},
  volume       = {620},
  number       = {7976},
  pages        = {982--987},
  year         = {2023}
}

@article{DBLP:journals/nature/WurmanBKMS0CDE022,
  author       = {Peter R. Wurman and
                  Samuel Barrett and
                  Kenta Kawamoto and
                  James MacGlashan and
                  Kaushik Subramanian and
                  Thomas J. Walsh and
                  Roberto Capobianco and
                  Alisa Devlic and
                  Franziska Eckert and
                  Florian Fuchs and
                  Leilani Gilpin and
                  Piyush Khandelwal and
                  Varun Raj Kompella and
                  HaoChih Lin and
                  Patrick MacAlpine and
                  Declan Oller and
                  Takuma Seno and
                  Craig Sherstan and
                  Michael D. Thomure and
                  Houmehr Aghabozorgi and
                  Leon Barrett and
                  Rory Douglas and
                  Dion Whitehead and
                  Peter D{\"{u}}rr and
                  Peter Stone and
                  Michael Spranger and
                  Hiroaki Kitano},
  title        = {Outracing champion {G}ran {T}urismo drivers with deep reinforcement learning},
  journal      = {Nat.},
  volume       = {602},
  number       = {7896},
  pages        = {223--228},
  year         = {2022}
}

@inproceedings{DBLP:journals/corr/LillicrapHPHETS15,
  author       = {Timothy P. Lillicrap and
                  Jonathan J. Hunt and
                  Alexander Pritzel and
                  Nicolas Heess and
                  Tom Erez and
                  Yuval Tassa and
                  David Silver and
                  Daan Wierstra},
  title        = {Continuous control with deep reinforcement learning},
  booktitle    = {{ICLR} (Poster)},
  year         = {2016}
}

@book{DBLP:books/daglib/0014221,
  author       = {Sebastian Thrun and
                  Wolfram Burgard and
                  Dieter Fox},
  title        = "Probabilistic Robotics",
  series       = "Intelligent Robotics and Autonomous Agents",
  publisher    = {{MIT} Press},
  year         = {2005}
}

@article{DBLP:journals/arcras/SchwartingAR18,
  author       = {Wilko Schwarting and
                  Javier Alonso{-}Mora and
                  Daniela Rus},
  title        = {Planning and Decision-Making for Autonomous Vehicles},
  journal      = {Annu. Rev. Control. Robotics Auton. Syst.},
  volume       = {1},
  pages        = {187--210},
  year         = {2018}
}

@article{DBLP:journals/cacm/KonighoferBJJP25,
  author       = {Bettina K{\"{o}}nighofer and
                  Roderick Bloem and
                  Nils Jansen and
                  Sebastian Junges and
                  Stefan Pranger},
  title        = {Shields for Safe Reinforcement Learning},
  journal      = {Commun. {ACM}},
  volume       = {68},
  number       = {11},
  pages        = {80--90},
  year         = {2025}
}

@article{DBLP:journals/trob/HanoverLBRPSCKS24,
  author       = {Drew Hanover and
                  Antonio Loquercio and
                  Leonard Bauersfeld and
                  Angel Romero and
                  Robert Penicka and
                  Yunlong Song and
                  Giovanni Cioffi and
                  Elia Kaufmann and
                  Davide Scaramuzza},
  title        = {Autonomous Drone Racing: {A} Survey},
  journal      = {{IEEE} Trans. Robotics},
  volume       = {40},
  pages        = {3044--3067},
  year         = {2024}
}

@inproceedings{DBLP:conf/iccps/MajumdarMSSZ21,
  author       = {Rupak Majumdar and
                  Kaushik Mallik and
                  Mahmoud Salamati and
                  Sadegh Soudjani and
                  Mehrdad Zareian},
  title        = {Symbolic reach-avoid control of multi-agent systems},
  booktitle    = {{ICCPS}},
  pages        = {209--220},
  publisher    = {{ACM}},
  year         = {2021}
}

@inproceedings{DBLP:conf/aaai/AlshiekhBEKNT18,
  author       = {Mohammed Alshiekh and
                  Roderick Bloem and
                  R{\"{u}}diger Ehlers and
                  Bettina K{\"{o}}nighofer and
                  Scott Niekum and
                  Ufuk Topcu},
  title        = {Safe Reinforcement Learning via Shielding},
  booktitle    = {{AAAI}},
  pages        = {2669--2678},
  publisher    = {{AAAI} Press},
  year         = {2018}
}

@inproceedings{DBLP:conf/aaai/VinzentHH26,
  author       = {Marcel Vinzent and
                  Holger Hermanns and
                  J{\"{o}}rg Hoffmann},
  title        = {Probabilistic Safety Verification of Neural Policies via Predicate
                  Abstraction},
  booktitle    = {{AAAI}},
  pages        = {36438--36447},
  publisher    = {{AAAI} Press},
  year         = {2026}
}

@inproceedings{DBLP:conf/focs/Pnueli77,
  author       = {Amir Pnueli},
  title        = {The Temporal Logic of Programs},
  booktitle    = {{FOCS}},
  pages        = {46--57},
  publisher    = {{IEEE} Computer Society},
  year         = {1977}
}

@article{DBLP:journals/corr/abs-1801-08099,
  author       = {Mohammadhosein Hasanbeig and
                  Alessandro Abate and
                  Daniel Kroening},
  title        = {Logically-Constrained Reinforcement Learning},
  journal      = {CoRR},
  volume       = {abs/1801.08099},
  year         = {2018}
}

@article{DBLP:journals/jair/IcarteKVM22,
  author       = {{Toro Icarte}, Rodrigo and
                  Toryn Q. Klassen and
                  Richard Anthony Valenzano and
                  Sheila A. McIlraith},
  title        = {Reward Machines: Exploiting Reward Function Structure in Reinforcement
                  Learning},
  journal      = {J. Artif. Intell. Res.},
  volume       = {73},
  pages        = {173--208},
  year         = {2022}
}

@misc{jax2018github,
    author = "Bradbury, James and Frostig, Roy and Hawkins, Peter and Johnson, Matthew James and Leary, Chris and Maclaurin, Dougal and Necula, George and Paszke, Adam and Vander{P}las, Jake and Wanderman-{M}ilne, Skye and Zhang, Qiao",
    title = "{JAX}: {C}omposable transformations of {P}ython+{N}um{P}y programs",
    url = "http://github.com/google/jax",
    version = "0.3.13",
    year = "2018"
}

@inproceedings{DBLP:conf/nips/TowersKBCDGKKKP25,
  author       = {Mark Towers and
                  Ariel Kwiatkowski and
                  John U. Balis and
                  Gianluca De Cola and
                  Tristan Deleu and
                  Manuel Goul{\~{a}}o and
                  Andreas Kallinteris and
                  Markus Krimmel and
                  Arjun KG and
                  Rodrigo Perez{-}Vicente and
                  J. K. Terry and
                  Andrea Pierr{\'{e}} and
                  Sander Schulhoff and
                  Jun Jet Tai and
                  Hannah Tan and
                  Omar G. Younis},
  title        = {Gymnasium: {A} Standard Interface for Reinforcement Learning Environments},
  booktitle    = {NeurIPS},
  year         = {2025}
}

@article{gowal2018effectiveness,
    author = "Gowal, Sven and Dvijotham, Krishnamurthy and Stanforth, Robert and Bunel, Rudy and Qin, Chongli and Uesato, Jonathan and Arandjelovic, Relja and Mann, Timothy A. and Kohli, Pushmeet",
    title = "On the Effectiveness of Interval Bound Propagation for Training Verifiably Robust Models",
    journal = "CoRR",
    volume = "abs/1810.12715",
    year = "2018"
}

@article{DBLP:journals/arcras/AlthoffFG21,
  author       = {Matthias Althoff and
                  Goran Frehse and
                  Antoine Girard},
  title        = {Set Propagation Techniques for Reachability Analysis},
  journal      = {Annu. Rev. Control. Robotics Auton. Syst.},
  volume       = {4},
  pages        = {369--395},
  year         = {2021}
}

@article{DBLP:journals/corr/SchulmanWDRK17,
    author = "Schulman, John and Wolski, Filip and Dhariwal, Prafulla and Radford, Alec and Klimov, Oleg",
    title = "Proximal Policy Optimization Algorithms",
    journal = "CoRR",
    volume = "abs/1707.06347",
    year = "2017"
}

@inproceedings{DBLP:conf/icml/HaarnojaZAL18,
  author       = {Tuomas Haarnoja and
                  Aurick Zhou and
                  Pieter Abbeel and
                  Sergey Levine},
  title        = {Soft Actor-Critic: Off-Policy Maximum Entropy Deep Reinforcement Learning
                  with a Stochastic Actor},
  booktitle    = {{ICML}},
  series       = {Proceedings of Machine Learning Research},
  volume       = {80},
  pages        = {1856--1865},
  publisher    = {{PMLR}},
  year         = {2018}
}

@article{DBLP:journals/ijrr/LaValleK01,
  author       = {Steven M. LaValle and
                  Kuffner, Jr., James J.},
  title        = {Randomized Kinodynamic Planning},
  journal      = {Int. J. Robotics Res.},
  volume       = {20},
  number       = {5},
  pages        = {378--400},
  year         = {2001}
}

@inproceedings{DBLP:conf/icra/WebbB13,
  author       = {Dustin J. Webb and
                  Jur van den Berg},
  title        = {Kinodynamic {RRT*}: {A}symptotically optimal motion planning for robots
                  with linear dynamics},
  booktitle    = {{ICRA}},
  pages        = {5054--5061},
  publisher    = {{IEEE}},
  year         = {2013}
}

@techreport{lavalle1998rapidly,
  author      = {LaValle, Steven M.},
  title       = {Rapidly-exploring random trees: {A} new tool for path planning},
  institution = {Computer Science Department, Iowa State University},
  number      = {98-11},
  year        = {1998}
}

@article{DBLP:journals/ijrr/TedrakeMTR10,
  author       = {Russ Tedrake and
                  Ian R. Manchester and
                  Mark M. Tobenkin and
                  John W. Roberts},
  title        = {{LQR}-trees: {F}eedback Motion Planning via Sums-of-Squares Verification},
  journal      = {Int. J. Robotics Res.},
  volume       = {29},
  number       = {8},
  pages        = {1038--1052},
  year         = {2010}
}

@article{DBLP:journals/ijrr/KaramanF11,
  author       = {Sertac Karaman and
                  Emilio Frazzoli},
  title        = {Sampling-based algorithms for optimal motion planning},
  journal      = {Int. J. Robotics Res.},
  volume       = {30},
  number       = {7},
  pages        = {846--894},
  year         = {2011}
}
